\documentclass[prd,twocolumn,amsmath,amssymb, nofootinbib,superscriptaddress]{revtex4-2}
\usepackage{graphicx} % Required for inserting images
\usepackage{amsmath,amssymb}
\usepackage{braket}
\usepackage{bm}
\usepackage{xcolor}
\usepackage{hyperref}
\usepackage{mathtools}
\usepackage{nicefrac}
\usepackage{scalerel}
\usepackage{tabularx}
\usepackage{array}
\usepackage{comment}
\usepackage{orcidlink}

\newcommand{\bg}{\bar{g}}                    % background metric
\newcommand{\eps}{\epsilon}                  % mass ratio

\newcommand{\pw}[2]{^{(#1,#2)}}

\newcommand{\dAl}{\square}                   % d'Alembertian

\newcommand{\Glin}[1]{G^{[1]}_{ab}\!\left[#1\right]}
\newcommand{\Gquad}[2]{G^{[2]}_{ab}\!\left[#1,\,#2\right]}

\newcommand{\fdiff}[2]{\frac{\delta #1}{\delta #2}}

\newcommand{\GSSI}{Gran Sasso Science Institute (GSSI), I-67100 L’Aquila, Italy}
\newcommand{\GranSasso}{INFN, Laboratori Nazionali del Gran Sasso, I-67100 Assergi, Italy}

\begin{document}
\title{
Asymmetric binary modelling beyond vacuum GR: the interplay between scalar cloud and scalar charge}
\date{\today}
\author{Andrea Maselli \orcidlink{0000-0001-8515-8525}}
 \email{andrea.maselli@gssi.it}
\affiliation{\GSSI}
\affiliation{\GranSasso}
\author{Jack Purllant}
\email{Jack.Purllant@nottingham.ac.uk}
\affiliation{Nottingham Centre of Gravity \& School of Mathematical Sciences, University of Nottingham, University Park, Nottingham, NG7 2RD, UK}
\author{Thomas P. Sotiriou \orcidlink{0000-0002-9089-4866}}
\email{Thomas.Sotiriou@nottingham.ac.uk}
\affiliation{Nottingham Centre of Gravity \& School of Mathematical Sciences, University of Nottingham, University Park, Nottingham, NG7 2RD, UK}
\affiliation{  School of Physics and Astronomy, University of Nottingham, University Park, Nottingham, NG7 2RD, UK}

% ====================================================
\begin{abstract}
Asymmetric binaries, such as extreme-mass-ratio 
inspirals, provide natural laboratories to probe 
both deviations from vacuum General Relativity 
and the astrophysical environments in which such 
binaries reside. We study the interplay between 
a scalar charge endowing the secondary body and 
an environmental scalar cloud surrounding the
primary, motivated respectively by extensions 
of General Relativity and by ultra-light
bosonic clouds that could form via superradiance.
Working within a fully relativistic perturbative 
formalism, we develop both a single-field scenario, 
in which one light and potentially self-interacting 
scalar sources both effects, and a two-field scenario, 
in which different scalars provide the secondary's 
charge and the primary's cloud respectively. We 
show that the two-field scenario reduces to the 
single field one at low perturbative order. 
Using our formalism, we compute the dissipative 
fluxes and gravitational-wave dephasing induced 
by each effect, and assess their statistical 
measurability and mutual systematic biases. We 
find that conservative corrections from the cloud's 
backreaction on the background geometry can dominate 
the dephasing at small couplings, and provide a 
physical interpretation, in terms of the cloud's 
structure, for the accompanying
suppression of the dissipative flux.
\end{abstract}
% ====================================================

\maketitle

% ====================================================
\section{Introduction}
% ====================================================

Black hole binaries with a large mass asymmetry
between their components -- extreme and intermediate
mass-ratio inspirals (EMRIs and IMRIs) -- share
intrinsic properties that make them natural
laboratories for precision tests of fundamental
physics. The lighter, secondary body traces out a
long and intricate inspiral around its massive
companion, following trajectories that can be highly
eccentric and inclined. This evolution unfolds on a
timescale $T\sim M/\epsilon$, where
$\epsilon=m/M\ll1$ is the binary's mass ratio, and
accumulates $\mathcal{O}(\epsilon^{-1})$ orbits
before the final plunge. For the mass ratios typical
of these systems, $\epsilon\sim10^{-5}$, LISA could
observe an EMRI for months to years, following the
phase of its gravitational-wave signal across
$\mathcal{O}(10^5)$ cycles \cite{Babak:2017tow}.
It is this wealth of accumulated phase, together with
the rich and intricate orbital dynamics, that endows
asymmetric binaries with the potential to constrain
their source parameters to extraordinary precision
\cite{Chapman-Bird:2025xtd,Speri:2026ade}.

Historically, this has raised the tantalizing
possibility of using such binaries to identify
signatures that could hint at deviations from General
Relativity, at the existence of new fundamental
fields coupled to gravity, or at the presence of
exotic matter capable of forming objects as compact
as black holes
\cite{Cardenas-Avendano:2024mqp,Barack:2018yly,Barausse:2020rsu,Barausse:2016eii,Blazquez-Salcedo:2016enn,Glampedakis:2005cf,Barack:2006pq,Cardoso:2018zhm,Datta:2019epe,Pani:2019cyc,Maggio:2021uge,Destounis:2020kss,Piovano:2020ooe,Sago:2021iku,Piovano:2022ojl,Collodel:2021jwi,Sopuerta:2009iy,Babak:2017tow,Fransen:2022jtw,Raposo:2018xkf,Bena:2020see,Bianchi:2020bxa,Loutrel:2022ant,Datta:2019euh,Pani:2010em,Macedo:2013qea,Destounis:2023khj,Liu:2020ghq,Burke:2020vvk,Rahman:2021eay,Miller:2024rca,Zi:2024dpi,Zi:2023qfk,Chua:2018yng,Gair:2011ym,Cardoso:2011xi,Yunes:2011aa,Pani:2011xj,Canizares:2012is,Maselli:2020zgv,Barsanti:2022ana,Maselli:2021men,DellaRocca:2024pnm,Barsanti:2022vvl,Liang:2022gdk,Zhang:2023vok,Zi:2022hcc,Lestingi:2023ovn,Fell:2023mtf,Babak:2006uv,Destounis:2021mqv,Destounis:2022obl}.
At the same time, asymmetric
binaries also spend their evolutionary history
immersed in rich astrophysical environments -- and
this, in turn, has opened the possibility of using
EMRIs and IMRIs as dynamical probes of the matter
that surrounds them \cite{Hannuksela:2019vip,
Yunes:2011ws,Speri:2022upm,Kavanagh:2020cfn,Eda:2013gg,
Eda:2014kra,Speeney:2022ryg,Coogan:2021uqv,Cole:2022yzw,
Cardoso:2021wlq,Cardoso:2022whc,Figueiredo:2023gas,Baumann:2021fkf,
Duque:2024mfw,Vicente:2025gsg,Speeney:2026mve,Coogan:2021uqv,Wade:2025rkk,
Fantoccoli:2026idl,Duque:2025yfm,Hannuksela:2018izj,Brito:2023pyl,
Duque:2023seg,Vicente:2022ivh,Traykova:2021dua,
Boskovic:2018rub,Annulli:2020lyc,Xu:2026aic,
Xu:2026cky,Keijzer:2026vul,Li:2026foy,Li:2025ffh,Dyson:2025dlj,Brito:2023pyl}.
Accretion disks and the dark
matter halos enveloping galactic centers offer
perhaps the clearest, most directly observed examples
of such environments. Particle-physics scenarios,
meanwhile, predict the existence of ultra-light
fields that may condense into clouds around massive
black holes, interacting directly with the secondary
component of the binary.

Modelling beyond-GR and environmental effects
requires extending the current vacuum self-force 
(SF) methods
\cite{Warburton:2021kwk,Barack:2018yvs,Wardell:2021fyy,Pound:2019lzj} 
that represent the most accurate framework available
to describe the dynamics of asymmetric binaries. 
The sheer complexity of such calculations has, so 
far, restricted the development of models to those 
endowed with intrinsic properties that permit 
drastic simplification. 
Reference~\cite{Maselli:2020zgv} 
showed for the first time that, for extensions of GR, 
the problem can become tractable. Working within an 
effective field theory (EFT) framework in which 
scalar fields are non-minimally coupled to gravity, 
the decoupling of scales induced by the large mass 
asymmetry considerably simplifies the treatment of 
the binary dynamics within a genuine SF 
approach. At 
leading order in the mass ratio, deviations from 
the Kerr geometry of the primary can be neglected, 
with the scalar charge of the secondary controlling 
departures from 
GR~\cite{Zhang:2022rfr,DellaRocca:2024pnm,Roy:2025kra,Warburton:2010eq,Warburton:2011hp,Warburton:2014bya,Nasipak:2019hxh,Guo:2026tmq}. 
Notably, the effects of the scalar charge can be 
incorporated as a modular addition on top of a GR 
baseline model~\cite{Maselli:2020zgv,Spiers:2023cva,Lestingi:2026inprep}. 

This perturbative framework has been used to produce the first forecast for LISA ability to measure the charge of the secondary \cite{Maselli:2021men,Speri:2024qak,Gliorio:2026hou}. It allows for a natural extension to massive scalar fields \cite{Barsanti:2022vvl}, 
and has also been adopted to model ultra-light scalar 
clouds surrounding massive BHs and to describe 
dark-matter-inspired 
environments~\cite{Xu:2026aic,Xu:2026cky,Keijzer:2026vul,Li:2025ffh,Dyson:2025dlj,Brito:2023pyl}. 
Embedded within a relativistic perturbative framework, 
in which the environment is a small perturbation 
of the vacuum background~\cite{Dyson:2025dlj,Brito:2023pyl}, 
such models have been used to explore the rich 
dynamical behaviour of asymmetric binaries 
immersed in scalar clouds formed via superradiance.

Progress on such beyond-GR and beyond-vacuum models
has proceeded in parallel, at a steady pace, with
adiabatic waveforms on generic orbits now close to
being deployed within LISA data-analysis pipelines
\cite{Gliorio:2026yvh}. This, in turn, has motivated
phenomenological studies aimed to investigate the
capability of next-generation detectors to constrain
either beyond-vacuum or beyond-GR contributions
\textit{individually}
\cite{Maselli:2021men,Speri:2024qak,Khalvati:2024tzz},
and to assess possible systematics
\cite{Barsanti:2026ulr} due to waveform mismodeling.
However, recent analyses have started challenging
such single-effect results, highlighting the
importance of considering more realistic setups that
build upon the simultaneous inference of multiple
such effects
\cite{Kejriwal:2023djc,Kejriwal:2025jao}.
Parameters carrying the imprint of GR deviations and
astrophysical environments could be significantly
correlated with each other, \textit{and} with the
vacuum source parameters. Such degeneracies could
spoil or degrade parameter estimation, leading to a
misleading interpretation of the results.
Developing models that capture the
\textit{simultaneous} imprint of beyond vacuum-GR
effects within the binary dynamics poses an even
greater challenge still, with the vast majority of
analyses carried out so far resorting to
phenomenological approaches that encode both 
families of signatures using post-Newtonian-inspired
parameterizations.

In this paper we pursue a different path, and 
develop a framework that models both environmental 
and GR modifications for asymmetric binaries in a 
fully relativistic manner. Working within a 
perturbative scheme that combines the EFT approach 
developed in \cite{Spiers:2023cva} and the small-field 
expansion of \cite{Brito:2023pyl}, we derive the 
dynamical equations, at leading order in the mass 
ratio, that describe the interplay of beyond vacuum-GR 
effects in the evolution of EMRIs and IMRIs.

We proceed to build a twofold framework based on
scalar field extensions of vacuum GR. We first
consider a single-field scenario, in which both the
environmental background distribution dressing the
primary BH, and the secondary charge are sourced by a
massive, self-interacting scalar, which is non-minimally coupled to gravity. In
the second case, we consider two independent scalars,
a massive component endowing the primary with a
cloud, and a massless scalar sourcing the scalar
charge of the secondary. In both cases we
systematically expand the fields' equations in terms
of the mass ratio and of the fields' amplitudes,
isolating their contributions order by order from the
vacuum baseline models.

We numerically solve the equations in the two-field
scenario, computing the dissipative gravitational and
scalar fluxes, and determining their interplay and
impact on the orbital evolution of prototype EMRIs
targeted by LISA observations. We explore the model's
parameter space to investigate the projected
constraints on the cloud amplitude and secondary
charge. Moreover, we study the systematic errors
introduced by neglecting either of the two effects,
as well as the possibility of \textit{false
interpretation} -- misinterpreting environmental
signatures as genuine beyond-GR deviations, or vice
versa. We also assess, for the first time, the
relevance of the conservative effects on the orbital
dynamics, due to the backreaction of the scalar cloud
on the primary geometry. 
We find that, for environmental fields with lighter masses,
conservative contributions account for most of the
accumulated dephasing and, in some cases, act to
balance out the dissipative contributions entirely.

The remainder of the paper is organized as follows.
In Sec.~\ref{sec:singlefield} we develop the
perturbative formulation for the case in which a
single field sources both the external environment
around the primary, and the scalar charge of the
secondary. In Sec.~\ref{sec:twofield} we contrast
this scenario with the complementary case in which
two independent fields are instead responsible for
one effect each, with the environment sourced by a
separate, minimally coupled massive scalar field.
We compare the two approaches in Sec.~\ref{sec:comparison}, 
and qualitatively assess the relevance of 
beyond vacuum GR corrections in Sec.~\ref{sec:regimes}. 
Building on the two-field formulation, in
Sec.~\ref{sec:EMRIdecoupling} we derive the master
wave equations sourced by each effect, together with
the conservative corrections induced by the
environmental cloud on the orbital dynamics. In
Sec.~\ref{sec:results} we present our numerical
results: we quantify the gravitational-wave dephasing
induced by each effect, and assess their statistical
measurability and mutual systematic biases. Hereafter
we use geometric units, such that $G=c=1$.

% ====================================================
\section{Single-Field
Framework}\label{sec:singlefield}
% ====================================================

We consider the action of a single real,
non-minimally coupled, massive scalar field
\(\varphi\):
\begin{equation}
        \label{eq: General 1 Field Action}
        S[g_{ab}, \varphi, \Psi] = S_0[g_{ab},\varphi] + \alpha S_c[g_{ab},\varphi] + S_m[g_{ab},\varphi, \Psi],
\end{equation}
where \(S_0\) contains the Einstein-Hilbert action
and the canonical kinetic term of the scalar,
\begin{gather}
    \label{eq: Minimally Coupled S0}
    S_0 = \int d^4 x \sqrt{-g}\,\bigg[\frac{R}{\kappa} - \frac{1}{2}\partial_a\varphi\partial^a\varphi - V(\varphi) \bigg]\ ,
\end{gather}
\(R\) is the Ricci Scalar, \(\kappa = 16\pi\), \(g =
\text{det}(g_{ab})\). We consider a general form
of the potential $V(\varphi)$, allowing the field to
have polynomial self-interactions, i.e. covering a
broad spectrum of scalar field models
and such that
\begin{gather}
    \label{eq: Single Field Potential}
    V(\varphi) = \frac{1}{2}\mu^2\varphi^2 + \sum_{n=3}^\infty \frac{1}{n!}\lambda_n \varphi^n\ .
\end{gather}
The matter action $S_m[g,\varphi,\Psi]$ describes the
secondary body, which could couple directly to $\varphi$,
with $\Psi$ denoting non-environmental matter fields. 

The action $S_c$ encodes the non-minimal coupling
between $\varphi$ and gravity, including derivative (self-) interactions.  $\alpha$ is used to collectively denote the coupling constants that control  the terms included in $S_c$. It has dimensions $[\alpha] = [\mathrm{mass}^n]$,
$n \geq 2$, in geometric units. This choice
encompasses several scalar-tensor theories of current
interest \cite{Barack:2018yly}, including
Bergmann--Wagoner theories (for which $\alpha = 0$),
and all shift-symmetric Horndeski theories admitting
Minkowski space with constant scalar as a
solution~\cite{Saravani:2019xwx}.

Varying the action \eqref{eq: General 1 Field Action}
with respect to the field content, we obtain the
coupled set of field equations:
\begin{align}
    \label{eq: General G FE}
    &  G_{ab} = \,\kappa T^{\varphi}_{ab} 
               - \frac{\kappa}{\sqrt{-g}}
                 \left[\alpha\,\fdiff{S_c}{g^{ab}}
                      + \fdiff{S_m}{g^{ab}}\right]\,,
     \\
    \label{eq: General Sca FE}
    &(\Box-\mu^2)\varphi = \Sigma^m + \alpha \Sigma^c + \sum_{n=2}^\infty \frac{1}{n!}\lambda_{\scaleto{n+1}{4.5pt}} \varphi^{n}\ ,
\end{align}
where the stress energy tensor associated to the
scalar field reads:
\begin{align}
    &T^\varphi_{ab} = \frac{1}{2}\partial_a\varphi\partial_b\varphi - \frac{1}{2}g_{ab}\left[V(\varphi) + \frac{1}{2}\partial_c\varphi\partial^c\varphi\right], \\
    &
    \Sigma^i = -\frac{1}{\sqrt{-g}}\frac{\delta S^i}{\delta \varphi}\ ,
\end{align}
and \(i \in (c,m)\).

Solving the coupled system~\eqref{eq: General G
FE}--\eqref{eq: General Sca FE} is in general a
complex task. As we will discuss in the
next section however, the hierarchy of scales intrinsic to
asymmetric binaries introduces natural
simplifications that render the problem tractable,
effectively decoupling the equations at leading order
in the relevant small parameters.

We consider binaries in which both the primary and
the secondary are black holes, with masses $M$ and
$m_p \ll M$. 
The mass ratio $\epsilon = m_p/M \ll 1$ is
a natural perturbative parameter of the dynamics and,
in this limit, the secondary --- with characteristic
length scale $\sim m_p$ --- moves through the
exterior spacetime of the primary, whose
characteristic scale is $\sim M$. This separation of
scales motivates an EFT (or ``skeletonized'')
approach~\cite{Eardley:1975fgi,Damour:1992we,Julie:2017ucp},
in which the matter action is replaced by the
point-particle action
\begin{equation}
    S_{p} = -\int_\gamma m(\varphi)
    \sqrt{-g_{ab}\dot{y}^{a}_{p}\dot{y}^{b}_{p}}\,d\tau\,,
    \label{eq:partac}
\end{equation}
where $\gamma\colon\tau\mapsto y^{a}_{p}(\tau)$ is
the worldline of the secondary and dots denote
derivatives with respect to proper time $\tau$. The
function $m(\varphi)$ encodes the sensitivity of the
secondary's internal structure to the local value of
the scalar $\varphi$.
The action \eqref{eq:partac} does not include 
the spin or higher multipoles of the secondary. However, they do not contribute to leading order 
in the mass ratio, which will be our focus here.
We refer the reader to \cite{Lestingi:2026inprep} for a treatment of spinning particles in scalar tensor theories of gravity.

% ====================================================
\subsection{Perturbative
Parameters}\label{sec:perturbativeexpansion}
% ====================================================

The standard perturbative treatment of asymmetric
binaries in vacuum GR proceeds as a single-parameter
expansion in the mass ratio $\eps$, expanding the
metric around its background value
$g_{ab} = \bg_{ab} + h_{ab}$, where $\bg_{ab}$
satisfies $G_{ab}[\bar{g}_{cd}] = 0$, which is taken 
to be either the Schwarzschild or the Kerr metric. 
New parameters become relevant in beyond GR scenarios and one needs to suitably incorporate them in the perturbative treatment.

For the classes of theories we consider here, the coupling constants collectively denoted by
$\alpha$ appear to be new parameters. These can be rendered dimensionless and re-expressed in terms of the mass ratio in the following way \cite{Maselli:2020zgv}:
\begin{equation}
\label{eq:zetapar}
    \zeta = \frac{\alpha}{M^n}
    = \eps^n\,\frac{\alpha}{m_{\rm p}^n}\,.
\end{equation}
Astrophysical observations in both gravitational-wave
and electromagnetic spectra for stellar-mass sources
have already constrained
$\alpha/m_{\rm p}^n \lesssim \mathcal{O}(1)$~\cite{Nair:2019iur,Silva:2020acr,
Saffer:2021gak,Lyu:2022gdr,Gao:2024rel,Sanger:2024axs}. One can then take $\alpha/m^n_{\rm p}\sim \mathcal{O}(1)$ without loss of generality, consider $\eps$ as the only perturbative parameter, and assign an order in $\eps$ to the various interaction terms contained in $S_c$. At the same time, when $\alpha = 0$, the equations that the scalar $\varphi$ satisfies are covered by no-hair theorems~\cite{Chase:1970omy,Hawking:1972qk,
Bekenstein:1995un,Sotiriou:2011dz}, which imply that
$\varphi=\bar{\varphi} = \mathrm{const}$ and the exterior spacetime is  described by the Kerr metric. Using the above and assuming continuity in the $\alpha\to 0$ limit, and for $V=0$, it was shown in Ref.~\cite{Maselli:2020zgv} that the problem of modelling an EMRI to ${\cal O}(\eps)$ reduces to modelling the motion and  associated gravitational wave emission of a point mass, carrying a point charge, in a Kerr background. The only new parameter with respect to GR is the charge per unit mass $d$, which implicitly depends on the couplings $\alpha$. This formulation has been extended to ${\cal O}(\eps^2)$ in Ref.~\cite{Spiers:2023cva}, but here we will limit ourselves to  ${\cal O}(\eps)$.

Including a mass term for the scalar field is straightforward if one assumes that the background remains Kerr with constant scalar \cite{Barsanti:2022vvl}. However, the introduction of a mass (and of a potential) opens up another possibility: that the homogeneous part of Eq.~\eqref{eq: General Sca FE} can have a non-trivial solution. While stationary configurations are excluded by the no-hair theorem of Ref.~ \cite{Sotiriou:2011dz}, long-lived transients that are astrophysically relevant are known to form through, for example, superradiant growth \cite{Arvanitaki:2010sy}. If the primary carries a scalar cloud --- of any origin --- then its size is not controlled by $\alpha$ or $\eps$.
Assuming it can be treated perturbatively within our setup, 
we parametrize its amplitude by the small parameter $\xi$. 
The latter encodes the properties of the cloud, such as its 
total mass and spatial scale. For example, one can define
\begin{equation}
\label{eq:definitionxi}
    \xi^2  
 =   M_{\rm BH}^2\rho_{\rm cloud}
 = \frac{M_{\rm BH}^2M_{\rm cloud}}{L_{\rm cloud}^3}\ ,
\end{equation}
where $M_{\rm cloud}$ is the mass of the cloud, 
$L_{\rm cloud}$ is its size, and $\rho_{\rm cloud}$ 
is its average density, and we have used the 
right power of the BH mass, $M_{\rm BH}$, to 
create a dimensionless parameter (in geometric 
units). Note $M_{\rm BH}$ is the only available 
scale in the problem and that $\xi$ is naturally 
small, provided $M_{\rm cloud}<M_{\rm BH}$ and 
$L_{\rm cloud}>M_{\rm BH}$. This definition of 
$\xi$ agrees with that of \cite{Dyson:2025dlj}.

Complex scalars are commonly considered in 
the context of scalar clouds, because their 
stationary bound states can be exactly 
time-independent through a rotating phase 
\cite{Brito:2015oca}. A cloud attributed to 
a minimally coupled real scalar sources a 
genuinely time-dependent stress-energy tensor, 
and therefore slowly emits gravitational 
radiation even for an isolated black hole. 
This emission, however, proceeds on a timescale 
longer than the binary inspiral timescale
\cite{Brito:2014wla}, so that the cloud can 
be safely treated as stationary throughout 
the observation. We will make use of this 
simplification and restrict ourselves to a 
real $\varphi$ in this Section, and we will 
consider a complex field in the next Section. 
We can then proceed introducing a two-parameter
expansion for the scalar field and metric:
\begin{align}
    \label{eq: Phi Expansion}
    & \varphi = \bar{\varphi} + \xi \varphi^{(1,0)} + \epsilon\varphi^{(0,1)} + \xi \epsilon\varphi^{(1,1)} + \cdots,  \\
    \label{eq: g Expansion}
    & g_{ab} =\bar{g}_{ab} + \xi h^{(1,0)}_{ab}+ \epsilon h^{(0,1)}_{ab} + \xi\epsilon h^{(1,1)}_{ab} + \xi^2 h^{(2,0)}_{ab}  + \cdots\, .
\end{align}
As we will show in the next section, cloud 
corrections to the metric enter at order 
$\mathcal{O}(\xi^2)$ as the scalar stress 
energy tensor sourcing Einstein equations 
is quadratic in $\varphi$. The relevance of 
$\mathcal{O}(\xi^2)$ contributions with 
respect to terms of order 
$\mathcal{O}(\epsilon)$, $\mathcal{O}(\xi\epsilon)$ 
and $\mathcal{O}(\xi^2\epsilon)$ is discussed 
qualitatively in Sec.~\eqref{sec:regimes}. 
We assess their impact on the EMRI dynamics 
and on the reconstruction of the binary 
parameters in Sec.\ref{sec:results}.

Substituting into the field equations~\eqref{eq:
General G FE}--\eqref{eq: General Sca FE} 
yields, at each order in $(\xi,\eps)$, a 
set of linear differential equations for 
$h^{(n_\xi,n_\eps)}_{ab}$ and $\varphi^{(n_\xi,n_\eps)}$, 
sourced by products of lower-order perturbations. 
The mass function $m(\varphi)$ must also 
be expanded around the background value
\begin{equation}
    \label{eq: m(phi) Expansion}
    m(\varphi) = m_{[0]} + m_{[1]}\varphi  + m_{[2]}\varphi^2 +\cdots.
\end{equation}
where we define
\begin{gather}
    m_{[i]} = \frac{1}{i!}\frac{d^{i}m}{d\varphi^i} \bigg|_{\bar{\varphi}},
\end{gather}
where $\bar{\varphi}$ is the background value 
of the field, which vanishes by the no-hair 
theorems.

To isolate the various contributions at orders 
$\eps$ and $\xi$ we expand the nonlinear Einstein 
tensor about the background metric $\bar{g}_{ab}$,
\begin{align}
\label{eq:G_expansion}
G_{ab}[\bar{g}_{cd} + h_{cd}] = G_{ab}[\bar{g}_{cd}]
&+G^{[1]}_{ab}[h_{cd}]\nonumber\\
&+G^{[2]}_{ab}[h_{cd},h_{cd}]
+\cdots\,,
\end{align}
where we truncate at second order since we work to
$\mathcal{O}(\xi^2\eps)$, and the $n$-th variation
of the Einstein tensor is defined as
\begin{equation}
\label{eq:Gn}
    G^{[n]}_{ab}\!\left[h_{cd}\right]
    = \frac{1}{n!}\,
    \frac{d^{n}}{d\lambda^n}
    \,G_{ab}\!\left[\bar{g}_{cd} + \lambda h_{cd}\right]
    \big\vert_{\lambda=0}\,.
\end{equation}
For the scalar operator $\mathcal{D}_\varphi$ in
Eq.~\eqref{eq: General Sca FE} we similarly write
\begin{align}
\mathcal{D}_{\varphi}[\bar{\varphi}+\delta\varphi,
\bar{g}_{cd} + h_{cd}]=&
\mathcal{D}_{\varphi}[\bar{\varphi},\bar{g}_{cd}]
+\mathcal{D}_\varphi^{[1,0]}[\delta\varphi,\bar{g}_{cd}]
\nonumber\\
&+\mathcal{D}_\varphi^{[1,1]}[\delta\varphi,h_{cd}]
+\cdots\,,\label{eq:Dphiexpansion}
\end{align}
where the superscript $[i,j]$ counts the order in
$\delta\varphi$ and $h_{cd}$ respectively,
\begin{equation}
\mathcal{D}_\varphi^{[i,j]}[\delta\varphi,h_{cd}]
=\frac{1}{i!j!}\frac{d^{i+j}}{d s^id \lambda^j}
\mathcal{D}_\varphi[\bar{\varphi}+s\delta\varphi,
\bar{g}_{cd}+\lambda h_{cd}]\big\vert_{s=0,\lambda=0}\ .
\end{equation}

% ====================================================
\subsection{$\mathcal{O}(\xi,
\epsilon )$ expansion}\label{sec:singlefieldfirstorder}
% ====================================================

At linear order in $\xi$ and $\epsilon$, metric and
scalar perturbations decouple. The scalar sector
provides the following  equations:
\begin{align}
     \label{eq: O(e) Cloud FE}
    &(\Box_{\bar{g}} -\mu^2)\varphi^{(1,0)} = 0\ ,\\
     \label{eq: O(q) Secondary FE}
    &(\Box_{\bar{g}} -\mu^2)\varphi^{(0,1)} = m_{[1]}\int \frac{\delta^4(x^c-y^c(\tau))}{\sqrt{-g}}d\tau\ ,
\end{align}
where \(\Box_{\bar{g}}\) is the wave operator
evaluated over the background metric,
\(\bar{g}_{ab}\), of the primary.

Equation \eqref{eq: O(e) Cloud FE} admits bound-state
scalar solutions which can be obtained by separation
of variables. Within the non-relativistic regime,
these states are analogous to that of the Hydrogen
atom, with quantum numbers $n,\ell,m$ and
gravitational fine structure constant
$\alpha_c=\mu M$. This behaviour persists in the
fully relativistic treatment, valid for any
$\alpha_c$, with the radial profile being
exponentially suppressed far from the primary, while,
at the horizon, satisfying a purely ingoing boundary
condition.
The structure of the solution follows from the wave
equation operator, and does not presuppose any
particular mechanism populating the bound states --
our framework remains agnostic to the specific
process at play.

A well-studied example of such a mechanism is
superradiance, in which bound states grow in
amplitude at the expense of the black hole mass and
spin, until their frequency $\omega$ satisfies the
superradiant condition
$\omega = m\Omega_\text{BH}$, with
$\Omega_\text{BH}=a/(2M r_+)$ the angular frequency
of the black hole and $a$, $r_+$ its rotation rate
and outer horizon~\cite{Brito:2014wla}.

Turning to the metric, the linearised
Einstein equations at first order split as
\begin{equation}
\label{eq:G1_firstorder}
    \Glin{h_{cd}}
    = \eps\,\Glin{h_{cd}\pw{0}{1}}
    + \xi\,\Glin{h_{cd}\pw{1}{0}}\,,
\end{equation}
where the linearised operator acting on $h_{ab}$ is
\begin{align}
\label{eq:Lichnerowicz}
    \Glin{h_{cd}} = \frac{1}{2}\Big\{
      &g_{ab}\!\left[\dAl h
      - \nabla^{e}\nabla^{f}h_{ef}\right]
      - \dAl h_{ab} \notag\\
      &- \nabla_{a}\nabla_{b}h
      + 2\nabla^{e}\nabla_{(a}h_{b)e}
    \Big\}\,.
\end{align}

At leading order in \(\xi\) and \(\epsilon\) the
Einstein equations take the form
\begin{align}
    \Glin{h_{cd}\pw{1}{0}} =&\, 0\,,    \label{eq:metric_Ofg} \\
    \Glin{h_{cd}\pw{0}{1}}
    =&\, 8\pi m_{[0]} \int\frac{\delta^4(x-y(\tau))}{\sqrt{-\bar{g}}} \dot{y}_a \dot{y}_b d\tau\,,\label{eq:metric_Oeps}
\end{align}
Equation~\eqref{eq:metric_Oeps} reduces to the
standard GR component sourced by the point-particle
stress-energy tensor of the secondary. From
Eq.~\eqref{eq:metric_Ofg} we set
$h_{ab}\pw{1}{0} = 0$, since we are interested only
in metric perturbations sourced by the scalar cloud
or by the secondary.

Though the metric perturbations at \(\mathcal{O}(\xi)\) are trivial, we note that the equations of motion at first order are given by \cite{Spiers:2023cva}
\begin{gather}
    \tilde{a}^a = - \frac{m'(\tilde \varphi)}{m(\tilde \varphi) }(\tilde{g}^{ab}+\tilde{u}^a\tilde{u}^b)\partial_b\tilde{\varphi} + \cdots
\end{gather}
where the effective metric \(\tilde{g}^{ab}\), and field \(\tilde{\varphi}\) are the sums of the regular parts of each perturbation \(h^{(i,j)}, \, \varphi^{(i,j)}\) and tildes represent the associated quantities with respect to these. Given that \(m_{[0]} \sim m_{[1]} \sim \mathcal{O}(\eps)\), an acceleration on the secondary due to the cloud of order \(\mathcal{O}(\xi)\),
\begin{gather}
    \tilde{a}^a_{(1,0)} = - \frac{m_{[1]}}{m_{[0]}} (\tilde{g}^{ab}+\tilde{u}^a\tilde{u}^b)\partial_b\varphi^{(1,0)}
\end{gather}
is present, resulting in a deviation from the secondary's geodesic with respect to the background metric. As a result, we represent the geodesic with respect to this effective solution using \(\tilde{y}^\mu(\tau)\).

Finally, we note that Eq.~\eqref{eq: O(q) Secondary
FE} is equivalent to that studied in
\cite{Barsanti:2022vvl}, in the case of asymmetric
binaries in which the primary was assumed to be a
Kerr black hole without an environment. Following
\cite{Barsanti:2022vvl}, we can fix the value of the
linear coefficient of the mass function expansion, by
matching the solutions to the field equations
obtained in the inner zone of the particle with those
obtained, for the metric and the field, in the outer
zone. In particular, in a world tube centered on the
particle worldline, solving the inner problem at
$\tilde{r}\gg m_p$ yields
\begin{gather}
    \varphi = e^{-\mu \tilde{r}}\bigg[ \frac{m_p d_0}{\tilde{r}} + \mathcal{O}\bigg(\frac{m_p^2}{\tilde{r}^2}\bigg)\bigg]\ ,
\end{gather}
where \(\tilde{r}\) is the radial coordinate in a
frame centered on the secondary, and \(d_0\)
represents the scalar charge of the secondary per
unit mass. Replacing the former into
Eq.~\eqref{eq:metric_Oeps} and \eqref{eq: O(q)
Secondary FE}, and matching with the outer problem
fixes the leading term of the mass expansion to the
secondary bare mass, \(m_{[0]}= m_p\) and
\begin{gather}\label{eq:m1charge}
    m_{[1]} = -4\pi m_p d_0\ .
\end{gather}

We conclude by highlighting a consequence specific to
the superradiant formation scenario. In this setup,
the scalar flux radiated to infinity by the
secondary's charge is only active for harmonics whose
frequency exceeds the scalar field
mass~\cite{Barsanti:2022vvl}. For binaries on
circular orbits, for example, this constraint reads
$m\Omega_p>\mu$, where $\Omega_p=M^{1/2}r_p^{-3/2}$
is the orbital frequency. This condition can be
recast as a bound on the orbital radius: writing
$r_p=\beta M$, we obtain
$\beta<(m/\alpha_c)^{2/3}$, which, for
$\beta=\mathcal{O}(1)$, reduces to
$\alpha_c\lesssim m^{2/3}$.  This drastically limits the
contribution of the low-$m$ modes, which carry the
bulk of the scalar emission.

% ====================================================
\subsection{$\mathcal{O}(
\xi^2, \xi \epsilon )$ expansion}
% ====================================================

At second order in the multi-parameter expansion, the
self-interaction terms of the scalar potential start
to contribute. For the purely environmental,
$\mathcal{O}(\xi^2)$ sector, the scalar field
equation reads
\begin{equation}
    \label{eq: Sca FE O(e2)}
    (\Box_{\bar{g}} - \mu^2)\varphi^{(2,0)} = \frac{1}{2}\lambda_3 \varphi^{(1,0)} \varphi^{(1,0)}\ .
\end{equation}
This self-interaction term allows multiple bound
states to coexist, and transitions between them
provide additional emission channels for the cloud.
A cubic interaction,  however, only provides a single such channel, and, without specific tuning, the
resulting emission is very limited compared to the
quartic case~\cite{Baryakhtar:2020gao}. For the
metric at $\mathcal{O}(\xi^2)$, using
$h_{ab}\pw{1}{0} = 0$ sets the quadratic term
$G_{ab}^{[2]}[h_{cd}\pw{1}{0}, h_{cd}\pw{1}{0}]$ to
zero, and the Einstein equations reduce to
\begin{align}\label{eq: Single FIeld EE O(xi2)}
    \Glin{h^{(2,0)}_{cd}}=&\,\kappa\left\{\frac{1}{2}\partial_a \varphi^{(1,0)}\partial_b\varphi^{(1,0)}  - \frac{1}{4} \bar{g}_{ab} \left[\mu^2 \varphi_{(1,0)}^2\right.\right.\nonumber\\
    & \left.\left. + \bar{g}^{cd} \partial_c\varphi^{(1,0)}\partial_d\varphi^{(1,0)}\right] \right\} .
\end{align}
so that the \(h^{(2,0)}_{ab}\) perturbation 
is entirely sourced by the background ambient field.

Beyond this purely environmental piece, the second
order in the expansion is also where the environment
and the secondary first interact directly. This
mixed, $\mathcal{O}(\xi\epsilon)$ contribution is
determined by
\begin{align}
        \label{eq: O(eq) Scalar FE}
        (\Box_{\bar{g}} -& \mu^2)\varphi^{(1,1)} = h_{(0,1)}^{ab} \nabla_a\nabla_b \varphi^{(1,0)}+ \lambda_3 \varphi^{(1,0)}\varphi^{(0,1)}\nonumber \\
        &+ 2 m_{[2]} \int \varphi^{(1,0)} \frac{\delta^4(x^c-\tilde{y}^c(\tau))}{\sqrt{-\bar{g}}} d\tau\ ,
\end{align}
where we have adopted the Lorenz gauge,
$\nabla_a \bar{h}^{ab} = 0$ (see
Appendix~\ref{app:waveopexpansion} for the full
expansion of the wave operator). The three terms on
the right-hand side reflect the two distinct ways in
which the secondary and the environment can influence
one another at this order: the first two terms encode
an indirect coupling, through the vacuum metric and
scalar perturbations sourced by the secondary alone,
$h^{(0,1)}_{ab}$ and $\varphi^{(0,1)}$, evaluated
against the cloud profile $\varphi^{(1,0)}$; the last
term instead encodes a direct coupling, through the
background cloud field evaluated on the particle
worldline itself. The strength of this direct
coupling is set by the mass-function coefficient
$m_{[2]}$, which can be thought of as a
`charge-coupling' term: it quantifies the amount of
scalar charge induced on the secondary by the ambient
field, as opposed to the charge $d_0$ intrinsic to
the particle itself. The precise form of this
coupling, and the matching procedure required to fix
it, are left for future work. 

Finally, at \(\mathcal{O}(\xi\epsilon)\), the
quadratic term
$G^{[2]}_{ab}\!\left[h_{cd}\pw{1}{0}, h_{cd}\pw{0}{1}\right]$
remains zero as a result of $h_{ab}\pw{1}{0} = 0$.
Despite this, the source for the linear Einstein
operator acting on $h_{cd}^{(1,1)}$ contains several
terms:
\begin{align}
    \label{eq:O11singlemetric}
    &\Glin{h_{cd}^{(1,1)}}= \kappa\left\{ \partial_{(a} \varphi^{(1,0)}\partial_{b)}\varphi^{(0,1)} - \frac{1}{2} \bar{g}_{ab} \left[\mu^2 \varphi^{(1,0)}\varphi^{(0,1)} \right.\right.\nonumber\\
    &\quad\left .\left. + \bar{g}^{cd} \partial_{c}\varphi^{(1,0)}\partial_{d}\varphi^{(0,1)}\right]\right\} \nonumber\\ 
    &\quad+ 8\pi m_{[1]} \int \varphi^{(1,0)}\frac{\delta^4(x-\tilde{y}(\tau))}{\sqrt{-\bar{g}}} \dot{y}_a \dot{y}_b d\tau\ .
\end{align}
%

% ====================================================
\subsection{$\mathcal{O}(\xi^2
\epsilon )$ expansion}
% ====================================================

At this order, the interaction between the
environment and the secondary displays a variety of
new features. The scalar field equation reads
\begin{gather}
    \begin{split}
        \label{eq: O(e2q) Scalar FE}
        &(\Box_{\bar{g}} - \mu^2)\varphi^{(2,1)} = h^{ab}_{(2,0)}\nabla_a \nabla_b\varphi^{(0,1)} + h^{ab}_{(0,1)}\nabla_a \nabla_b\varphi^{(2,0)} \\
        & + h^{ab}_{(1,1)}\nabla_a \nabla_b\varphi^{(1,0)}  + \lambda_3 \bigg[\varphi^{(2,0)}\varphi^{(0,1)} + \varphi^{(1,1)}\varphi^{(1,0)}\bigg] \\
        &+ \frac{1}{2}\lambda_4 \big[\varphi^{(1,0)}\big]^2\varphi^{(0,1)}
        + \int \bigg[ 3 m_{[3]}(\varphi^{(1,0)})^2 \\
        &\quad+ 2m_{[2]}\varphi^{(2,0)} \bigg] \frac{\delta^4(x-\tilde{y}(\tau))}{\sqrt{-g}} d\tau.
    \end{split}
\end{gather}
The source term now combines several distinct
contributions. The first two terms couple the metric
perturbation sourced by one object -- the cloud or
the secondary -- to the scalar field configuration of
the other, producing the same kind of `wake' effect
already encountered at order
$\mathcal{O}(\xi\epsilon)$. Alongside these, the
scalar potential's self-interactions now enter
through both cubic and quartic terms. Finally, the
worldline source receives two further contributions
to the secondary's effective charge: one proportional
to $\varphi^{(2,0)}$, through the same coupling
$m_{[2]}$ introduced at the previous order, and a new
one proportional to $(\varphi^{(1,0)})^2$, through
the next mass-function coefficient, $m_{[3]}$.

Finally, at this order the metric perturbation is
sourced by quadratic pieces coupling $h_{cd}^{(2,0)}$
and $h_{cd}^{(0,1)}$, and by a source component
involving products of $h\pw{0}{1}$ and
$\varphi\pw{i}{j}$ where \(i\leq 2, j \leq 1\),
namely:
\begin{equation}
   \label{eq:O21singlemetric}
   \Glin{h_{cd}^{(2,1)}}=- \Gquad{h_{cd}^{(2,0)}}{h_{cd}^{(0,1)}} + \mathcal{S}_{ab}^{(2,1)}\ .
\end{equation}
We provide the explicit form of the right-hand side
of Eq.~\eqref{eq:O21singlemetric},
$\mathcal{S}_{ab}^{(2,1)}$, in the Mathematica
supplementary material.

% ====================================================
\section{Two-Field Framework}\label{sec:twofield}
% ====================================================

We now consider a different theoretical scenario with an environmental massive complex scalar $\psi$ 
minimally coupled to gravity and matter, 
describing deviations from vacuum due to the 
surrounding astrophysical environment, and a
beyond-GR real massless scalar $\varphi$, encoding modifications to
GR through a non-minimal coupling to gravity. Taking $\psi$ to be
complex  allows its bound states to be exactly
stationary, as discussed earlier. We develop the formalism in this two-field scenario and compare it with the single-field scenario of the previous Section,  highlighting
differences and similarities between the two
constructions.

The full action governing the system reads
\begin{equation}
    \begin{split}
        \label{eq: General 2 Field Action}
        S[g_{ab}, \varphi, \psi,\Psi] = S_0[g_{ab},\varphi,\psi] + \alpha S_c[g_{ab},\varphi] \\ \quad+ S_m[g_{ab},\varphi,\psi, \Psi]\ ,
    \end{split}
\end{equation}
where 
\begin{gather}
\begin{split}
    S_0[g_{ab},\varphi,\psi] = \int& d^4x \sqrt{-g}\bigg[\frac{R}{\kappa} -\frac{1}{2\kappa}\,\partial_{a}\varphi\,\partial^a\varphi\,\\ &- \partial_{a}\psi\,\partial^{a}\psi^{*} - \mu^{2}|\psi|^{2}\bigg]\ ,
\end{split}
\end{gather}
with all quantities defined as in Eq.~\eqref{eq:
General 1 Field Action}, and $S_c$ given by 
the non-minimal coupling introduced in
Sec.~\ref{sec:singlefield}. As discussed 
there, this choice encompasses several 
scalar-tensor theories of current interest. 
The matter action $S_m[g,\varphi,\psi,\Psi]$ 
describes the secondary body: it couples 
directly to both $\varphi$ as well as the 
environmental field $\psi$.

Varying the action~\eqref{eq: General 2 Field Action}
with respect to $\psi^{*}$ and $\varphi$ yields 
the scalar field equations 
\begin{align}
    \label{eq:EOM_Psi}
    &\Box\psi - \mu^{2}\psi = -\frac{1}{\sqrt{-g}}\frac{\delta S_m}{\delta\psi^\star}  \,,
    \\
    \label{eq:EOM_phi}
    & \Box\varphi =
    -\frac{\kappa}{\sqrt{-g}}
    \left(\alpha\,\fdiff{S_c}{\varphi} + \fdiff{S_m}{\varphi}\right)\,,
\end{align}
while variation with respect to $g^{ab}$ yields the
Einstein equations
\begin{align}
\label{eq:Einstein}
    G_{ab} &= \, T^{\varphi}_{ab} + \kappa T^{\psi}_{ab}
               - \frac{\kappa}{\sqrt{-g}}
                 \left[\alpha\,\fdiff{S_c}{g^{ab}}
                      + \fdiff{S_m}{g^{ab}}\right]\,,
\end{align}
where the stress-energy tensor of the two scalar
fields is
\begin{align}
    T^{\varphi}_{ab} &= \frac{1}{2}\partial_{a}\varphi\,
    \partial_{b}\varphi - \frac{1}{4}\,g_{ab} \partial_{c}\varphi\partial^{c}\varphi, \\
    T^\psi_{ab} &=\partial_{(a}\psi\,\partial_{b)}\psi^{*}
         - \frac{1}{2}\,g_{ab}
         \left(\partial_{c}\psi\,\partial^{c}\psi^{*}
         + \mu^2|\psi|^2\right)\,.
\end{align}

We consider the same asymmetric binary systems
discussed in Sec.~\ref{sec:singlefield}. We have taken $\psi$ to be minimally coupled to gravity, which means that no-hair theorems \cite{Sotiriou:2011dz} would not allow it to introduce a permanent charge onto the primary. Moreover, we want to consider a physical scenario where the primary carries a cloud generated by superradiance, which requires $\mu M\lesssim 1$. For values of $\mu$ that satisfy this requirement, the secondary does not support 
any bound state, as its formation timescale 
would grow by a factor $\sim \epsilon^{-(4\ell+4)}$ 
compared to that of the primary. Hence, although we have allowed $\psi$ to enter the matter action in Eq.~\eqref{eq: General 2 Field Action}, it is justified to take the skeletonized action that describes the secondary to be independent of $\psi$: 
\begin{gather}
    S_{p} = -\int_\gamma m(\varphi)
    \sqrt{-g_{ab}\dot{y}^{a}\dot{y}^{b}}\,d\tau\,
    \label{eq:partac2}
\end{gather}
As before, $y^{a}(\tau)$ is the worldline of
the secondary and dots denote derivatives with
respect to proper time $\tau$. The primary's cloud can generate the induced secondary charge discussed in \cite{Wong:2019yoc}. Although this would require an extension of the point-particle action, the corresponding terms would be at least order \(\mathcal{O}(\eps^2)\), which goes beyond the adiabatic approach we consider.

For the sake of clarity, we introduce here again the
perturbative framework in which we expand the metric
and the two scalar fields:
\begin{align}
    \label{eq: Phi Expansion Dupe}
    & \varphi = \bar{\varphi}+\xi \varphi^{(1,0)} + \epsilon \varphi^{(0,1)} + \xi \epsilon \varphi^{(1,1)} + \cdots,\\
    \label{eq: psi Expansion}
    & \psi = \xi \psi^{(1,0)} + \epsilon \psi^{(0,1)} + \xi \epsilon \psi^{(1,1)} + \cdots, \\
    & g_{ab} = \bar{g}_{ab} + \epsilon h^{(0,1)}_{ab} + \xi^2 h^{(2,0)}_{ab} + \xi^2 \epsilon h^{(2,1)}_{ab} + \cdots.
\end{align}
where the mass ratio $\epsilon$, the coupling
constant $\alpha$ and the amplitude of the
environmental field $\xi$ appear as three potential
expansion amplitudes in our multi-parameter
expansion.

As already discussed in Sec.~\ref{sec:singlefield},
the coupling $\alpha$ plays no more independent a
role here: any correction it sources depends on the
dimensionless combination
$\zeta=\alpha/M^n=\epsilon^n\,\alpha/m_{\rm p}^n$,
and current constraints on
$\alpha/m_{\rm p}^n\sim\mathcal{O}(1)$ bound
$\zeta\lesssim\epsilon^n$, so that corrections
induced by $\alpha$ can be neglected at the
$\mathcal{O}(\epsilon)$ order we work to.

The two-field problem thus reduces, just as the
single-field one did, to a genuine two-parameter
expansion in $\epsilon$ and $\xi$. Similarly, the
expansion of the mass function is equivalent to the single field case,
\begin{gather}
    \label{eq: m(phi) Expansion 2}
        m(\varphi) = m_{[0]} + m_{[1]}\varphi + m_{[2]}\varphi^2 + \cdots
\end{gather}
where,
\begin{gather}
    m_{[i]} = \frac{1}{i!} \frac{d^{i}m}{d^i\varphi}\bigg|_{
    \bar{\varphi}}
\end{gather}
and, as for the single-field case, each coefficient
is at least of order $\mathcal{O}(\epsilon)$.

% ====================================================
\subsection{$\mathcal{O}(\xi,\epsilon )$ expansion}
% ====================================================

We begin by studying the solution to the field
equations for the two scalars and the metric at order
$\mathcal{O}(\xi,\eps)$.

At leading order in \(\xi\), the beyond-GR scalar 
satisfies \(\Box\varphi^{(1,0)} = 0\). 
Although the solution to this equation can 
represent a time-dependent perturbation on \(\bar{\varphi}\), 
there is no reason to consider this perturbation physical 
in an EMRI context. The equation has no source, at 
this order $\varphi$ is entirely decoupled from the 
enviromental field $\psi$, and $\xi$ book-keeps an 
expansion in the amplitude of $\psi$. Hence, it is 
reasonable to set \(\varphi^{(1,0)} = 0\) on physical 
grounds.

For the environmental field $\psi$ we have
\begin{align}
    \label{eq: Psi 2FE O(e)}
    &(\Box_{\bar{g}} - \mu^2)\psi^{(1,0)} = 0\ ,
\end{align}
where the companion $\psi^*$ equation is omitted 
for brevity. Eq.~\eqref{eq: Psi 2FE O(e)} admits 
bound-state solutions that describe the scalar 
cloud around the primary. We discuss their properties  
in Sec.~\ref{sec:EMRIdecoupling}.

At leading order in $\epsilon$ the scalar field
equations for $\varphi$ and $\psi$, respectively, 
are then
\begin{align}
    \label{eq: Phi FE O(q)}
    &\Box_{\bar{g}} \varphi^{(0,1)} = \kappa m_{[1]}\int \frac{\delta^4(x^c -y^c(\tau))}{\sqrt{-g}}d\tau\ , \\
    \label{eq: Psi FE O(q)}
    &(\Box_{\bar{g}} - \mu^2)\psi^{(0,1)} =  0\ ,
\end{align}
where the latter is a homogeneous copy of the 
$\mathcal{O}(\xi)$ equation \eqref{eq: Psi 2FE O(e)}, 
and here one can set \(\psi^{(0,1)} =0\) without 
loss of generality.

Turning to the metric sector, the linearised Einstein
equations split, in complete analogy with the
single-field case in 
Eqns.~\eqref{eq:metric_Oeps}-\eqref{eq:metric_Ofg}, 
into an $\mathcal{O}(\xi)$ homogeneous piece
and an $\mathcal{O}(\epsilon)$ contribution 
sourced solely by the secondary. The former 
admits only the trivial solution, $h^{(1,0)}_{ab}=0$, 
while the latter reduces to the standard GR 
Teukolsky equation for a point-particle orbiting 
around a Kerr black hole.

The mass constant $m_{[1]}$ in Eq.~\eqref{eq: Phi FE O(q)} 
can be fixed matching the inner and outer zone 
solutions for $\varphi^{(0,1)}$ and $h_{ab}^{(0,1)}$, 
as discussed in Sec.~\ref{sec:singlefieldfirstorder}. 
The matching leads to  
$m_{[1]}=-m_p d_0/4$ and $m_{[0]}=m_p$. However, 
we note that, since $\varphi$ is now massless, the 
inner-zone solution used in the matching no longer 
carries the Yukawa suppression of the single-field 
case, and reduces simply to
$\varphi^{(0,1)}=m_p d_0/\tilde{r} + \mathcal{O}(m_p^2/\tilde{r}^2)$,
the ordinary Coulomb-like profile of a massless
field.

% ====================================================
\subsection{$\mathcal{O}(\xi^2,\xi
\epsilon )$ expansion}
% ====================================================

The environmental scalar at $\mathcal{O}(\xi^2)$
satisfies
\begin{equation}
\label{eq:Psi_20}
    \left(\dAl - \mu^{2}\right)\psi\pw{2}{0} = 0\,.
\end{equation}
This is again a homogeneous copy of the first-order
cloud equation; we set $\psi\pw{2}{0} = 0$, absorbing
it into $\psi\pw{1}{0}$. Similarly, the beyond-GR
scalar satisfies $\dAl\varphi\pw{2}{0} = 0$ at this
order and we set $\varphi\pw{2}{0} = 0$.

As for the single-field scenario, Einstein's
equations are sourced by the primary cloud, such that
the corrections to the BH metric are given by
\begin{align}
    \label{eq: Two Field EE O(xi2)}
    \Glin{h^{(2,0)}_{cd}}=& \,\kappa \left\{\partial_{(a}\psi^{(1,0)}\partial_{b)}\psi^*_{(1,0)} - \frac{1}{2}\bar{g}_{ab}\left[\mu^2 |\psi^{(1,0)}|^2\right.\right.\nonumber\\
    &\left.\left. +\, \partial_c \psi^{(1,0)}\partial^c \psi^*_{(1,0)} \right]\right\} .
\end{align}

The first interaction order, $\mathcal{O}(\xi\epsilon)$, 
exposes the first difference between the single- and 
two-field models. One has \(\Box \varphi^{(1,1)} = 0\) and, similarly to $\varphi^{(1,0)}$, $\varphi^{(1,1)}$ satisfies an unsourced wave equation, and is not directly coupled to the environmental field $\psi$. So, there is nothing that excites $\varphi^{(1,1)}$ (other than non-vanishing initial conditions) and it is reasonable to set it to zero in an EMRI context.

The mass function's lack of dependence on \(\psi\) 
generates a similar result at this order for the 
equation of the complex field, however a source term 
remains due to the metric perturbation, \(h_{ab}^{(0,1)}\),
\begin{align}
    \label{eq: Psi 2FE O(eq)}
        (\Box_{\bar{g}}-\mu^2) &\psi^{(1,1)} = \, \,h^{ab}_{(0,1)}\nabla_a\nabla_b \psi^{(1,0)}\ ,   
\end{align}
where we have chosen the Lorenz gauge in a similar 
manner to the single field case. 

Lastly, as a consequence of $\psi^{(0,1)} = \varphi^{(1,0)} = 0$, 
the Einstein equations at \(\mathcal{O}(\xi\eps)\) are
trivial, and we set $h^{(1,1)}_{ab}=0$.

% ====================================================
\subsection{$\mathcal{O}(\xi^2
\epsilon )$ expansion}
% ====================================================

Finally, at order \(\mathcal{O}(\xi^2 \epsilon )\),
the field equation for \(\varphi\) is given by

\begin{equation}
    \label{eq: Phi FE O(e2q)}
    \Box_{\bar{g}} \varphi^{(2,1)} 
    = h^{ab}_{(2,0)}\nabla_a \nabla_b\varphi^{(0,1)}\ ,
\end{equation}
where we have used lower order results to 
significantly simplify the source term. 
Equation~\eqref{eq: Phi FE O(e2q)} shows that 
the first, indirect interaction between the 
two fields, mediated through the backreaction of 
the cloud on the metric, appears at order 
$\mathcal{O}(\xi^2\epsilon)$.

Applying lower order results reduces the field 
equation of \(\psi\) at this order to the homogenous 
Klein-Gordon equation allowing \(\psi^{(2,1)}\) 
to be set to zero. Once again, we see a drastic 
reduction in complexity relative to the single 
field case, with no additional induced charges,
non-linear effects nor interactions via the metric. 

At this order the Einstein Equations have a similar
form to that of the single field of
Eq.~\eqref{eq:O21singlemetric}:
\begin{equation}
   \label{eq:O21twofieldmetric}
   \Glin{h_{cd}^{(2,1)}}=- \Gquad{h_{cd}^{(2,0)}}{h_{cd}^{(0,1)}} + \tilde{\mathcal{S}}_{ab}^{(2,1)}\ ,
\end{equation}
with the source terms $\tilde{\mathcal{S}}_{ab}^{(2,1)}$ 
now involving products of
$h\pw{0}{1}$, $\psi\pw{1}{0}$ and $\psi\pw{1}{1}$ 
(alongside the conjugates). As before, the full
structure of these equations is shown in the 
supplementary material.

% ====================================================
\section{Single vs two-field framework}
\label{sec:comparison}
% ====================================================

Although conceptually distinct, the single-field 
and two-field frameworks share several features 
in the perturbative expansion, which we highlight 
here.

At leading order in the mass ratio, the two frameworks 
yield the same perturbation equations. In both cases, 
the linearised Einstein equations for $h_{ab}^{(0,1)}$ 
take the same form as in vacuum GR. The equations 
governing the scalar contribution beyond GR also 
have the same form, as seen by comparing 
Eq.~\eqref{eq: O(q) Secondary FE} in the single-field
framework with Eq.~\eqref{eq: Phi FE O(q)} in the 
two-field framework.

At $\mathcal{O}(\xi)$, the massive Klein--Gordon 
equations \eqref{eq: O(e) Cloud FE} and \eqref{eq: Psi 2FE O(e)} 
admit bound-state solutions that describe the scalar 
cloud around the primary. As discussed in 
Sec.~\ref{sec:perturbativeexpansion}, the two 
descriptions of the cloud differ at this 
order only in the nature of the scalar field, 
which is real in the single-field framework 
and complex in the two-field framework. The 
metric perturbation vanishes in both cases 
($h_{ab}^{(1,0)}=0$).

At $\mathcal{O}(\xi^2)$, the only nontrivial 
correction to vacuum GR arises from the 
backreaction of the cloud on the black hole 
geometry. The modified Einstein equations 
\eqref{eq: Single FIeld EE O(xi2)} and
\eqref{eq: Two Field EE O(xi2)} determine 
this correction in the single-field and 
two-field frameworks, respectively.

The perturbation equations first differ at 
the mixed order $\mathcal{O}(\epsilon\xi)$. 
The scalar equation \eqref{eq: O(eq) Scalar FE} 
in the single-field framework is qualitatively 
similar to the master equation for $\psi^{(1,1)}$ 
in the two-field framework, Eq.~\eqref{eq: Psi 2FE O(eq)}. 
In both equations, the Klein--Gordon source 
contains a term that couples the $\mathcal{O}(\epsilon)$ 
metric perturbation to spatial gradients of
the cloud profile. In the single-field framework, 
the source also contains a term given by an 
integral over the secondary's worldline,
whose overall amplitude is set by the mass 
term $m_{[2]}$. We interpret this additional 
source as arising from a scalar charge
induced on the secondary by the cloud 
background. The metric perturbation 
$h_{ab}^{(1,1)}$ vanishes in the two-field 
framework, while in the single-field framework 
it is determined by the Einstein equations \eqref{eq:O11singlemetric}. 

Finally, at order $\mathcal{O}(\xi^2\epsilon)$, 
the two approaches are structurally different. 
Compared with its counterpart in the two-field
setup, the scalar equation for $\varphi^{(1,1)}$ 
in the single-field case is sourced by the metric 
components $h_{ab}^{(2,1)}$ as well as by a new 
contribution from the secondary proportional to the 
mass moment $m_{[3]}$.

Tables~\ref{tab: Comparison Table}-\ref{tab: EE Comparison Table} 
summarise the  contributions to the scalar and the gravitational 
equations at each perturbative order in 
both frameworks.

% ====================================================
\section{The relevance of beyond-vacuum GR 
corrections}
\label{sec:regimes}
% ====================================================

Having derived the perturbative field equations 
at each order in $(\xi,\eps)$, we can now 
assess the relative importance of the 
environmental corrections by comparing 
the magnitude of the $\xi$-dependent 
terms against the $\eps^2$ contributions 
neglected throughout. This provides a 
qualitative estimate of the relevance 
of non-vacuum corrections relative to 
the dissipative post-adiabatic
contributions to the inspiral. We 
identify three physically distinct 
regimes.

For $\xi \leq \eps$ (Regime~I), $h\pw{2}{0}\sim\eps^2$,
$h\pw{1}{1}\sim\eps^2$, and $h\pw{2}{1}\sim\eps^3$, so
all cloud-sourced metric perturbations are of the same
order as, or smaller than, the terms discarded in the
multi-parameter expansion. The environment does not
backreact on the metric, and the binary dynamics reduces
to the standard EMRI problem in vacuum augmented by a
decoupled scalar. In the single-field scenario 
the vacuum GR baseline is supplemented by 
Eq.~\eqref{eq: O(q) Secondary FE}, while in 
the two-field case the relevant extra 
equation to solve is given by 
Eq.~\eqref{eq: Phi FE O(q)}.

In Regime~II, $\eps < \xi \leq \sqrt{\eps}$,
$h\pw{2}{0}\sim\xi^2 > \eps\xi$ and
$h\pw{1}{1}\sim\xi\eps > \eps^2$, so the cloud
backreacts on the metric. However,
$h\pw{2}{1}\sim\xi^2\eps < \eps^2$ remains subleading
and can be consistently dropped. In addition 
to the contributions of Regime I, the 
problem requires solving 
Eqns.~\eqref{eq: Single FIeld EE O(xi2)}-\eqref{eq: O(eq) Scalar FE} and \eqref{eq: Psi FE O(q)} and 
\eqref{eq: Two Field EE O(xi2)}-\eqref{eq: Psi 2FE O(eq)}, 
for the single and two-field frameworks, respectively.
 
Finally, for $\xi > \sqrt{\eps}$ (Regime~III), all
three cloud-sourced perturbations satisfy
$h\pw{2}{0}\sim\xi^2>\eps$,
$h\pw{1}{1}\sim\xi\eps>\eps^{3/2}$, and
$h\pw{2}{1}\sim\xi^2\eps>\eps^2$. The environmental
backreaction exceeds the $\mathcal{O}(\eps^2)$
corrections at every order we consider.
The binary dynamics further require
solving Eqns.~\eqref{eq: O(e2q) Scalar FE}-\eqref{eq:O21singlemetric} 
and Eqns.\eqref{eq: Phi FE O(e2q)}-\eqref{eq:O21twofieldmetric}, 
for the single and two-field 
case. In Regime III the polar gravitational-wave flux 
receives corrections from the metric perturbation
$h\pw{2}{1}$ at the same order as the scalar radiation
and the conservative orbital corrections. 
A first computation of these polar corrections 
was recently presented in 
\cite{Keijzer:2026vul,Li:2026foy} for 
the cloud-only case, 
showing that they can dominate the 
dissipative cloud signature across a 
significant portion of the parameter 
space.

% ====================================================
\subsection{Astrophysical parameter space}
\label{sec:quantify}
% ====================================================

The regime in which a given EMRI system falls is 
determined by the amplitude $\xi$ of the environmental 
scalar, which depends on the physical properties of 
the cloud. As a concrete example, we consider 
$\xi$ defined in Eq.~\eqref{eq:definitionxi}.

For a scalar cloud with Bohr radius 
$L_{\rm cloud} = (\mu\alpha_c)^{-1}$, 
where $\alpha_c = \mu M_{\rm BH}$ is 
the gravitational coupling constant, 
then
\begin{equation}
\label{eq:xi_result}
    \xi = \alpha_c^3\sqrt{\frac{M_{\rm cloud}}{M_{\rm BH}}}\,.
\end{equation}
To evaluate $\xi$ concretely, we estimate the cloud mass 
$M_{\rm cloud}$ for a cloud formed by superradiant 
instability. For small $\alpha_c$, the bound-state 
frequency $\omega$ is well approximated by the hydrogen 
formula~\cite{Dolan:2007mj},
\begin{equation}
\label{eq:omega_hydrogen}
    \omega \approx \mu\left(1 - \frac{\alpha_c^2}{2\tilde{n}^2}\right)\,,
\end{equation}
where $\tilde{n} = n+ \ell + 1$ is the principal 
quantum number of the mode. The final spin $\chi_f$ 
at which cloud growth saturates is determined by 
the superradiant condition $\omega = m\Omega_{\rm H}$, 
which using Eq.~\eqref{eq:omega_hydrogen} reads
\begin{equation}
\label{eq:saturation}
    \alpha_c\left(1 - \frac{\alpha_c^2}{2\tilde{n}^2}\right)
    = \frac{m\chi_f}{2\left[1 + \sqrt{1-\chi_f^2}\right]}\,,
\end{equation}
implicitly defining $\chi_f$ as a function of $\alpha_c$ 
for a given mode $(n, m, \ell)$. The maximum 
mass transferred from the black hole into 
the cloud is then
\begin{equation}
\label{eq:Mcloud}
    \frac{M_{\rm cloud}}{M} = E_{\rm rot}(\chi_i) - E_{\rm rot}(\chi_f)\,,
\end{equation}
where
\begin{equation}
\label{eq:Erot}
    E_{\rm rot}(\chi) = 1 - \sqrt{\frac{1 + \sqrt{1-\chi^2}}{2}}
\end{equation}
is the Kerr rotational energy and $\chi_i$ is the initial 
spin of the black hole prior to cloud formation.

\begin{figure*}[hbpt!]
\centering
\includegraphics[scale=0.45]{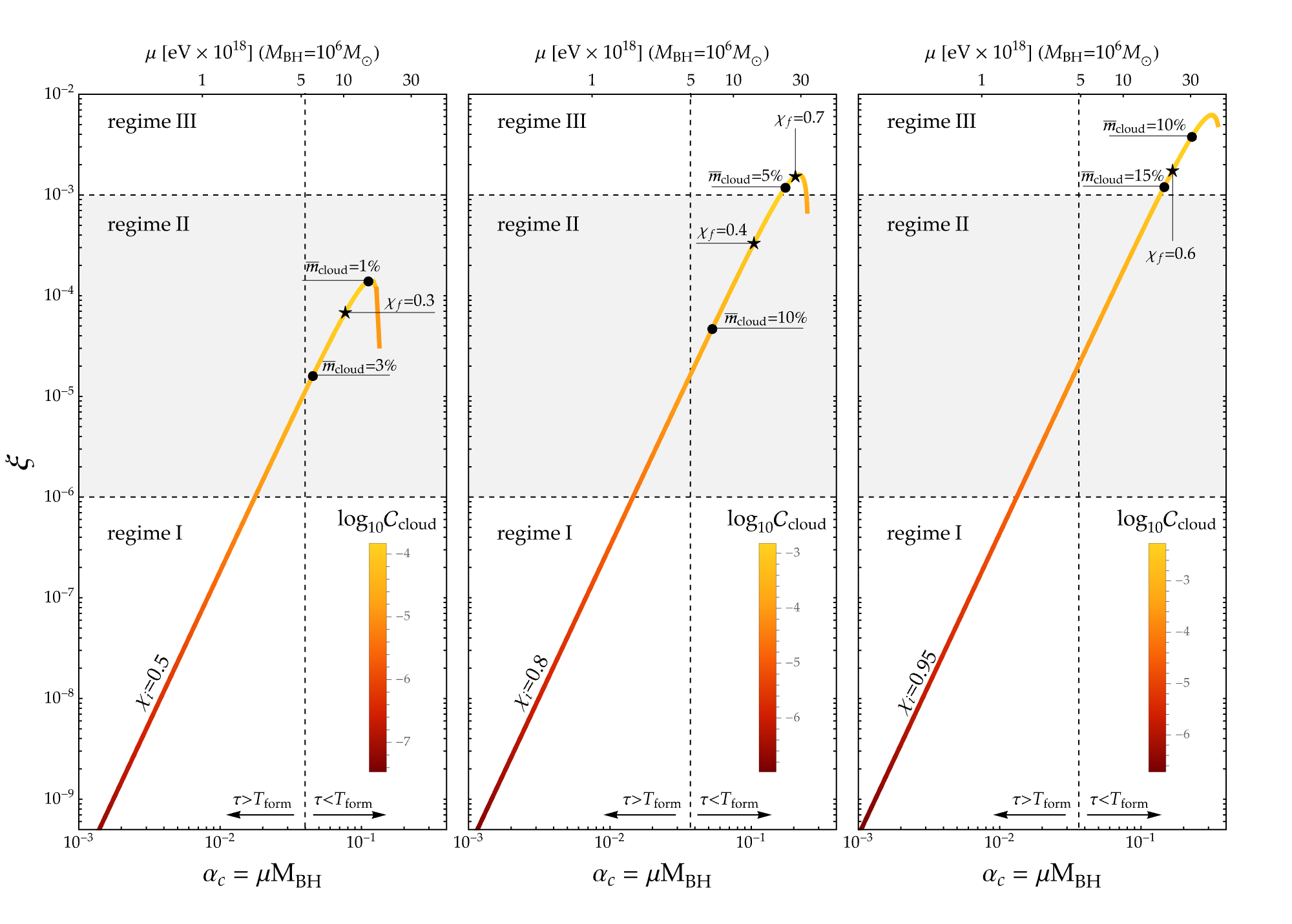}
\caption{Regime map for environmental scalar clouds 
around a $10^6\,M_\odot$ black hole, shown for three 
values of the initial spin parameter: 
$\chi_i = 0.5$, $0.8$, and $0.95$ (left, centre, 
and right panels). The solid curve shows the 
environmental amplitude $\xi = \alpha_c^3\sqrt{M_{\rm cloud}/M_{\rm BH}}$ 
as a function of the gravitational coupling 
$\alpha_c = \mu M_{\rm BH}$, computed from rotational 
energy extraction at superradiant saturation via 
Eqs.~\eqref{eq:xi_result}--\eqref{eq:Mcloud}. The 
upper horizontal axis gives the scalar field mass 
$\mu$ in units of $10^{-18}\,\mathrm{eV}$ for 
$M_{\rm BH} = 10^6\,M_\odot$. Horizontal dashed 
lines mark the perturbative thresholds for a 
fiducial mass ratio $\eps = 10^{-6}$: 
Regime~I ($\xi \leq \eps$), 
Regime~II ($\eps < \xi \leq \sqrt{\eps}$), 
and Regime~III ($\xi > \sqrt{\eps}$). 
In Regime~I the environmental corrections are 
negligible at leading adiabatic order. In Regime~II 
the cloud sources a conservative metric deformation 
at $\mathcal{O}(\xi^2)$ and contributes to scalar 
dissipation at $\mathcal{O}(\xi\eps)$, while 
higher-order mixed terms remain subleading. 
Regime~III indicates that environmental 
backreaction is comparable to or exceeds the EMRI 
perturbation, and the full coupled system of 
equations must be solved. The vertical dashed line 
marks the formation boundary defined by the 
superradiant growth timescale: 
to its right, clouds can form within astrophysical 
timescales ($\tau < T_{\rm form}=10^8\,\mathrm{yr}$). Filled circles 
and stars indicate representative configurations 
with cloud mass fractions $\bar{m}_{\rm cloud} = M_{\rm cloud}/M_{\rm BH}$ and final spins $\chi_f$ as labelled. The colour 
scale encodes the logarithm of the cloud 
compactness $\log_{10}\mathcal{C}_{\rm cloud}$.}
\label{fig:regimes}
\end{figure*}

Figure~\ref{fig:regimes} shows the resulting parameter 
space in the $(\xi, \alpha_c)$ plane for three values of 
$\chi_i$ and a primary black hole of mass 
$M_{\rm BH} = 10^6\,M_\odot$. We consider clouds formed 
through the superradiant instability of the 
$n=0$, $\ell=m=1$ mode. Horizontal dashed lines 
identify the regime thresholds for a fiducial mass ratio 
$\eps = 10^{-6}$: Regime~I ($\xi \leq \eps$), 
Regime~II ($\eps < \xi \leq \sqrt{\eps}$), and 
Regime~III ($\xi > \sqrt{\eps}$). The colour scale 
encodes the cloud compactness 
$\mathcal{C}_{\rm cloud} = M_{\rm cloud}/L_{\rm cloud}$, 
and markers identify representative configurations 
with given values of $M_{\rm cloud}/M_{\rm BH}$ and 
$\chi_f$.

%%%%%%%%%%%%%
%%%%%%%%%%%%%

% ====================================================
\section{EMRI evolution}
\label{sec:EMRIdecoupling}
% ====================================================

We now turn to the explicit computation of the EMRI
orbital evolution in the two-field scenario, where
the environmental and beyond-GR scalar sectors
contribute independently to the inspiral at leading
adiabatic order. We assume a non-spinning primary, so
that the background $\bar{g}_{ab}$ is given by the
Schwarzschild metric, with coordinates
$x^a=(t,r,\theta,\phi)$. In this setup, the leading
environmental contribution $\psi\pw{1}{0}$, which
solves Eq.~\eqref{eq: Psi 2FE O(e)}, describes
quasi-bound state solutions of the massive
Klein--Gordon equation, which we take to be populated
through superradiant growth, as discussed in
Sec.~\ref{sec:singlefield}.
Given the spherical symmetry
of the background, the scalar field admits a mode
decomposition of the form
\begin{equation}
\psi\pw{1}{0}(x^a)=\sum_{n_i,\ell_i,m_i}
R_{n_i \ell_i}(r)\,Y_{\ell_i m_i}(\theta,\phi)\,
e^{-i\omega_{i} t}\ ,\label{eq:cloudR}
\end{equation}
where $Y_{\ell_i m_i}$ are the scalar spherical
harmonics, $\omega_i=\omega_{n_i \ell_i m_i}$, and
the triplet $(n_i,\ell_i,m_i)$ labels each cloud
state in direct analogy with the hydrogen atom. We
determine the radial functions $R_{n_i \ell_i}$ and
the eigenfrequencies $\omega_{n_i \ell_i m_i}$ using
the continued-fraction method of
Dolan~\cite{Dolan:2007mj}, retaining $100$
coefficients for numerical accuracy. Following
\cite{Brito:2023pyl} we focus on the
$n_i=\ell_i=m_i=0$ monopole mode, and we treat the
cloud as stationary throughout the EMRI evolution,
i.e.\ we set $\Im(\omega_{n_i \ell_i m_i})=0$. 
This approximation is  justified, following \cite{Brito:2023pyl}, 
by comparing the superradiant instability 
timescale $\tau_{i}=1/|\Im(\omega_{i})|$ 
with the typical orbital period of the secondary 
$T_{\rm orb}=2\pi/\sqrt{M/{r_p^3}}$. 
For $\tau_i \gg T_{\rm orb}$
the cloud can be treated as stationary when 
computing the fluxes at a given orbital radius. 
This condition holds for the configurations we 
consider, except for $\alpha_c \gtrsim 0.18$ and 
$M = 10^5 M_\odot$, for which the initial orbital 
radius exceeds the radius at which $\tau_i = T_{\rm orb}$. 

Requiring the cloud decay to be slower across 
all the inspiral, i.e. $\tau_i\gg \tau_{\rm insp}$ 
would impose a stricter requirement on $\alpha_c$. 
We briefly comment the validity of this 
approximation in App.~\ref{app:timescales}.

For the remainder of the paper, we restrict the
explicit numerical evaluation and determine the 
orbital evolution of binaries taking into account 
terms of order $\mathcal{O}(\epsilon,\xi,\epsilon\xi,\xi^2)$ 
in the multi-parameter expansion. The inclusion 
of $\mathcal{O}(\epsilon \xi^2)$ corrections is 
left for future work.

% ====================================================
\subsection{Dissipative dynamics: tensor and scalar perturbations}
% ====================================================

The binary evolution is driven by energy loss through
three distinct channels: GW emission sourced by
$h_{ab}\pw{0}{1}$, scalar radiation of the
non-minimally coupled field from $\varphi\pw{0}{1}$,
and environmental scalar radiation carried by
$\psi\pw{1}{1}$. We briefly summarise here the steps
needed to determine the relevant metric and scalar
perturbations and the associated energy fluxes.

By virtue of the spherical symmetry of the
Schwarzschild background, all perturbations can be
expanded in tensor and scalar spherical harmonics.
Metric perturbations decompose into axial and polar
sectors according to their behaviour under parity:
axial modes transform as $(-1)^{\ell+1}$ and polar
modes as $(-1)^{\ell}$
\cite{Regge:1957td,Zerilli:1970wzz,Zerilli:1970se}.
In the frequency domain,
\begin{align}
h_{ab}^{(0,1)}(x^c)=\sum_{\ell, m}
\int_{-\infty}^{\infty}e^{-i\sigma t}\,d\sigma
\bigl[h_{ab}^{\ell m,{\rm ax}}(\sigma,r,\theta,\phi)
\nonumber\\
+\,h_{ab}^{\ell m,{\rm pol}}(\sigma,r,\theta,\phi)
\bigr]\ ,
\end{align}
with $\ell=0,\ldots,\infty$ and $-\ell\le m\le\ell$.
For $\ell\ge 2$, the angular dependence can be
separated out in each parity sector, reducing the
problem to a pair of radial equations. The two
sectors are then each governed by a single
gauge-invariant master variable --- the
Regge--Wheeler function $h^{\rm RW}_{\ell
m}(\sigma,r)$ for the axial sector and the Zerilli
function $h^{Z}_{\ell m}(\sigma,r)$ for the polar
sector --- each depending only on the GW frequency
$\sigma$ and the radial coordinate. These functions
satisfy a Schr\"{o}dinger-like equation,
\begin{equation}\label{eq:RWZmaster}
\left[\frac{d^2}{dr^2_\star}+\sigma^2
-f\,V_{\ell}^{\rm RW,Z}(r)\right]
h_{\ell m}^{\rm RW,Z}(r)=S_{\ell m}^{\rm RW,Z}\ ,
\end{equation}
where $f=1-2M/r$ and $r_\star=r+2M\ln(r/2M-1)$ is the
Schwarzschild tortoise coordinate. The scattering
potentials are
\begin{align}
V_{\ell}^{\rm RW}&=
\frac{\ell(\ell+1)}{r^2}-\frac{6M}{r^3}\ ,
\label{eq:Vrw}\\
V_{\ell}^{\rm Z}&=
\frac{2\lambda^2(\lambda+1)r^3
+6\lambda^2 M r^2
+18\lambda M^2 r+18M^3}
{r^3(\lambda r+3M)^2}\ ,
\label{eq:Vz}
\end{align}
with $\lambda=(\ell-1)(\ell+2)/2$. The source terms
$S_{\ell m}$ are given explicitly in
App.~\ref{app:sources}.

The $\ell=0$ and $\ell=1$ modes are non-radiative and
do not contribute to the gravitational-wave flux;
however, their solutions enter as sources for the
mixed perturbation $\psi\pw{1}{1}$ at order
$\mathcal{O}(\xi\epsilon)$. In particular, for a
spherical background cloud the $\ell=1$ polar sector
is needed, and we compute it in the singular gauge of
\cite{Detweiler:2003ci}, where a closed-form solution
is available; this is given explicitly in
App.~\ref{app:dipolarmetric}.

The non-minimally coupled scalar $\varphi\pw{0}{1}$
is treated in the same Regge--Wheeler gauge.
Expanding the perturbation in spherical harmonics we
have
\begin{equation}
\varphi^{(0,1)}(x^a)=\sum_{\ell\ge 1,\,m}
\int_{-\infty}^{\infty}d\sigma\,
\frac{\varphi_{\ell m}(r)}{r}\,
Y_{\ell m}(\theta,\phi)\,e^{-i\sigma t}\ ,
\end{equation}
with each radial mode satisfying
\begin{equation}
\left[\frac{d^2}{dr^2_\star}+\sigma^2
-f\,V_{\ell}^{\varphi}(r)\right]
\varphi_{\ell m}(r)=S_{\ell m}^{\varphi}\ ,
\label{eq:varphieq}
\end{equation}
where
\begin{equation}
V_{\ell}^{\varphi}=
\frac{\ell(\ell+1)}{r^2}+\frac{2M}{r^3}
\label{eq:Vphi}
\end{equation}
is the standard massless scalar potential on a
Schwarzschild background, and the source $S_{\ell
m}^{\varphi}$ is given in App.~\ref{app:sources}.

The perturbation of the environmental scalar cloud at
order $\mathcal{O}(\xi\epsilon)$ is sourced jointly
by the background cloud profile $\psi\pw{1}{0}$ and
the metric perturbation $h_{ab}\pw{0}{1}$ induced by
the secondary. Following \cite{Brito:2023pyl}, we
decompose $\psi\pw{1}{1}$ in the frequency domain as
\begin{align}
\psi\pw{1}{1}(x^a) =& \frac{1}{2r}
\sum_{\ell_j, m_j}
\int d\sigma
\Bigl[
Z^+_{\ell_j m_j}(r)\,Y_{\ell_j m_j}(\theta,\phi)\,
e^{-i\omega_+t}\nonumber\\
&+\bigl(Z^-_{\ell_j m_j}(r)\bigr)^*\,
Y^*_{\ell_j m_j}(\theta,\phi)\,
e^{-i\omega_-t}
\Bigr]\ ,
\label{eq:psi11decomp}
\end{align}
where $\omega_\pm = \omega_c \pm \sigma$ and
$\omega_c \equiv \omega_{000}$ is the real frequency
of the background monopole cloud. The radial
functions $Z^\pm_{\ell_j m_j}$ each satisfy a
Schr\"{o}dinger-like equation with a shifted
frequency,
\begin{equation}
\left[
\frac{d^2}{dr^2_\star}
+ \omega_\pm^2
- f\,V_{\ell_j}^{\psi}(r)
\right]
Z^\pm_{\ell_j m_j}(r)
= \tilde{S}^{\pm}_{\ell_j m_j}(r)\ ,
\label{eq:Zpm}
\end{equation}
with the effective potential
\begin{equation}
V^{\psi}_{\ell_j}(r)
= 
\mu^2
+ \frac{\ell_j(\ell_j+1)}{r^2}
+ \frac{2M}{r^3}
\ .
\label{eq:Vpsi}
\end{equation}
The structure of this equation mirrors that of the
background massive Klein--Gordon
equation~\eqref{eq: Psi 2FE O(e)}, but with the orbital
frequency $\sigma$ shifted by the cloud frequency
$\omega_c$, reflecting the coupling between the
orbital and cloud degrees of freedom. Depending on
the sign of $\omega_\pm^2-\mu^2$, the solutions at
spatial infinity are either propagating waves (if
$\omega_\pm^2>\mu^2$) or exponentially decaying bound
modes (if $\omega_\pm^2<\mu^2$), the latter
contributing only to the near-zone dynamics.

For a spherically symmetric background cloud with
$\ell_i=m_i=0$, the angular selection rules that
govern the source terms of Eq.~\eqref{eq:Zpm}
simplify considerably \cite{Brito:2023pyl}. The axial
metric perturbations decouple entirely from the
source, and the latter reduces to
\begin{equation}
\tilde{S}^{+}_{\ell_j m_j}(r)
= \frac{1}{\sqrt{4\pi}}\,{\cal P}_{\ell_j m_j}(r)\ ,
\label{eq:sourceZ+}
\end{equation}
where ${\cal P}_{\ell_j m_j}(r)$ is a radial function
built from the polar vacuum metric perturbations and
the background cloud profile $R_{00}(r)$, whose
explicit form is given in App.~\ref{app:sources}. The
source for $Z^-$ follows from $Z^+$ by the
replacement
$\{R_{00},\omega_c\}\to\{R^*_{00},-\omega_c\}$, and
the symmetry $Z^-_{\ell_j m_j}(\sigma,r)^* =
(-1)^{m_j}Z^+_{\ell_j,-m_j}(-\sigma,r)$ implies that
only $Z^+$ needs to be computed in practice. For
circular orbits the source is proportional to
$\delta(\sigma-m_j\Omega_p)$, so the radial functions
factorise as $Z^\pm_{\ell_j m_j} =
\tilde{Z}^\pm_{\ell_j m_j}\,
\delta(\sigma-\Omega_{m_j})$, with
$\Omega_{m_j}=m_j\Omega_p$.

% ====================================================
\subsubsection{Energy fluxes}
% ====================================================

In this work we assume that binaries evolve along
circular equatorial orbits. Under the adiabatic
approximation, and by conservation of the system's
total energy, the inspiral is driven by the rate of
change of the orbital energy
\begin{align}
\frac{dE}{dt}=-\epsilon^2\sum_{i={\rm H},\infty}
\bigg[\sum_{\ell=2,m}^{\infty}
&{\cal E}^{i,\rm GW}_{\ell m}
+d^2\sum_{\ell=1,m}^{\infty}
{\cal E}^{i,\varphi}_{\ell m}
\nonumber\\
&+\xi^2\sum_{\ell_j=1,m_j}^{\infty}
{\cal E}_{\ell_j m_j}^{i,\psi}
\bigg]\ ,
\label{eq:totalflux}
\end{align}
where ${\cal E}_{\ell m}^{i,\rm GW}$, ${\cal E}_{\ell
m}^{i,\varphi}$ and ${\cal E}_{\ell_j m_j}^{i,\psi}$
denote the multipolar energy fluxes carried by the
gravitational, non-minimally coupled scalar, and
cloud perturbations, evaluated at the horizon
($i={\rm H}$) and at infinity ($i=\infty$). For
clarity, we have factored out the scalar charge
$d^2$, the cloud amplitude $\xi^2$, and the overall
mass-ratio scaling $\epsilon^2$.
Note that we neglect accretion of the scalar 
field onto the secondary~\cite{Baumann:2021fkf}, 
which would modify the rate of change of the 
mass and angular momentum of the cloud, and 
hence the scalar fluxes. Following 
Ref.~\cite{Brito:2023pyl,Baumann:2021fkf}, we 
expect this effect to be subdominant for 
very small mass ratios.

The three contributions in Eq.~\eqref{eq:totalflux}
are determined by the gravitational and scalar
perturbations described in the previous section. For
circular orbits the sources of the gravitational and
scalar perturbations are proportional to
$\delta(\sigma-\Omega_m)$ and
$\delta(\sigma-\Omega_{m_j})$ respectively, such that
the solutions factorise as
\begin{align}
h^{\rm RW,Z}_{\ell m} = \tilde{h}^{\rm RW,Z}_{\ell m}\,
\delta(\sigma - \Omega_m)&\ ,\quad
\varphi_{\ell m} = \tilde{\varphi}_{\ell m}\,
\delta(\sigma - \Omega_m)\ ,
\\
Z^\pm_{\ell_j m_j} = \tilde{Z}^\pm_{\ell_j m_j}&\,
\delta(\sigma - \Omega_{m_j})\ ,
\end{align}
where $\Omega_m = m\Omega_p$, $\Omega_{m_j} =
m_j\Omega_p$, and $\Omega_p = \sqrt{M/r_p^3}$ is the
Keplerian orbital frequency of the secondary in
vacuum GR. The gravitational and non-minimally
coupled scalar fluxes are then given by
\cite{Martel:2005ir,Blazquez-Salcedo:2016enn,
Maselli:2020zgv}
\begin{equation}
{\cal E}_{\ell m}^{i,\rm GW} =
\frac{1}{64\pi}
\frac{(\ell+2)!}{(\ell-2)!}\sigma^2
\big|\tilde{h}^{\rm RW,Z}_{\ell m}\big|^2
_{r\to 2M,\,\infty}\ ,
\label{eq:EGW}
\end{equation}
and
\begin{equation}
{\cal E}_{\ell m}^{i,\varphi} =
\frac{1}{16\pi}\sigma^2
\big|\tilde{\varphi}_{\ell m}\big|^2_{r\to 2M,\,\infty}\ .
\label{eq:Ephi}
\end{equation}

The cloud flux ${\cal E}^{i,\psi}_{\ell_j m_j}$ is
determined by two distinct contributions
\cite{Brito:2023pyl}: the energy carried away as
scalar radiation, and the energy associated with the
depletion of the cloud mass $M_b$. The latter is
encoded in the rate of change of its Noether charge
$\dot{Q}$, given the relation $M_b = \omega_c Q$. For
a given mode $\{\ell_j, m_j\}$ the overall cloud
contribution reads \cite{Brito:2023pyl}
\begin{align}
{\cal E}^{\infty,\psi}_{\ell_j m_j} &=
\tilde{{\cal E}}^{\infty,\psi}_{\ell_j m_j}
+ \omega_c\dot{Q}^{\infty}
\nonumber\\
&=s_+\Omega_{m_j}
\mathrm{Re}\!\sqrt{(\Omega_{m_j}+\omega_c)^2-\mu^2}
\;\big|\tilde{Z}^+_{\ell_j m_j}
\big|^2_{r\to\infty}
\nonumber\\
&\phantom{=}
-s_-\Omega_{m_j}
\mathrm{Re}\!\sqrt{(\Omega_{m_j}-\omega_c)^2-\mu^2}
\;\big|\tilde{Z}^-_{\ell_j m_j}
\big|^2_{r\to\infty}\ ,
\label{eq:Epsiinf}\\
{\cal E}^{{\rm H},\psi}_{\ell_j m_j} &=
\tilde{{\cal E}}^{{\rm H},\psi}_{\ell_j m_j}
+ \omega_c\dot{Q}^{{\rm H}}
\nonumber\\
&=\Omega_{m_j}(\omega_c+\Omega_{m_j})
\big|\tilde{Z}^+_{\ell_j m_j}
\big|^2_{r\to 2M}
\nonumber\\
&\phantom{=}
-\Omega_{m_j}(\omega_c-\Omega_{m_j})
\big|\tilde{Z}^-_{\ell_j m_j}
\big|^2_{r\to 2M}\ .
\label{eq:EpsiH}
\end{align}
where $s_\pm={\rm sign}(\omega_c\pm \Omega_{m_j})$.

% ====================================================
\subsubsection{Numerical procedure}
\label{sec:numerics}
% ====================================================

The set of equations for $h^{\rm RW}_{\ell m}$,
$h^{\rm Z}_{\ell m}$, $\varphi_{\ell m}$ and
$Z^+_{\ell_j m_j}$ are solved using the same Green's
function approach. For each master equation of the
schematic form%
\footnote{For brevity we drop the multipolar 
indices throughout this subsection.}
\begin{equation}
\left[\frac{d^2}{dr_\star^2} + \omega_{\rm eff}^2
- V(r)\right] X(r) = S(r)\ ,
\end{equation}
one first constructs two independent homogeneous
solutions $X^{\rm in}$ and $X^{\rm up}$ satisfying
ingoing and outgoing boundary conditions at the
horizon and at infinity, respectively. The full
inhomogeneous solution is then
\begin{align}
X(r) =
\frac{X^{\rm up}(r)}{W}
&\int_{2M}^{r}
\frac{X^{\rm in}(r')\,S(r')}{f(r')}\,dr'
\nonumber\\
+\,&
\frac{X^{\rm in}(r)}{W}
\int_{r}^{\infty}
\frac{X^{\rm up}(r')\,S(r')}{f(r')}\,dr'\ ,
\label{eq:greens}
\end{align}
where $W$ is the constant Wronskian of the two
homogeneous solutions. For circular orbits the source
is proportional to $\delta(r - r_p)$, so the
integrals reduce to a single evaluation at the
particle location and the solution can be recast as
\begin{align}
X(r) =& \frac{1}{W}\bigg[
X^{\rm up}(r)\,\Theta(r - r_p)
\int_{2M}^{\infty}
\frac{X^{\rm in}(r')\,S(r')}{f(r')}\,dr'
\nonumber\\
+\,&X^{\rm in}(r)\,\Theta(r_p - r)
\int_{2M}^{\infty}
\frac{X^{\rm up}(r')\,S(r')}{f(r')}\,dr'
\bigg]\ ,
\label{eq:greenscircular}
\end{align}
with $\Theta$ the Heaviside step function.

The boundary conditions on the homogeneous solutions
differ between sectors. At the horizon, all
perturbations satisfy a purely ingoing wave
condition. To reduce numerical extrapolation errors
we initialise the integration via a power-series
expansion,
\begin{equation}
X^{\rm in}(r\to 2M) =
e^{-i\omega_{\rm eff} r_\star}
\sum_{i=0}^{N_h} X^{\rm in}_i\,(r-2M)^i\ ,
\end{equation}
where the coefficients $X^{\rm in}_i$ are determined
by inserting this ansatz into the master equation and
solving order by order. At infinity, for the
gravitational and non-minimally coupled scalar
perturbations we impose purely outgoing modes,
\begin{equation}
X^{\rm up}(r\to\infty) =
e^{+i\omega_{\rm eff} r_\star}
\sum_{i=0}^{N_\infty}
\frac{X^{\rm up}_i}{r^{i}}\ .
\end{equation}
For the cloud perturbations $Z^+$, the asymptotic
behaviour at infinity depends on whether the mode is
radiative or bound. Defining $\omega_+ = \omega_c +
\sigma$, one has
\begin{equation}
Z^{+\,\rm up}(r\to\infty) =
r^{-\nu_+}\,e^{ik_+ r_\star}
\sum_{i=0}^{N_\infty}
\frac{Z^{+\,\rm up}_i}{r^{i}}\ ,
\end{equation}
where
\begin{equation}
k_+ =
\begin{cases}
{\rm sgn}(\omega_+)\sqrt{\omega_+^2 - \mu^2}\ ,
& \omega_+^2 > \mu^2\ ,\\[4pt]
i\sqrt{\mu^2 - \omega_+^2}\ ,
& \omega_+^2 < \mu^2\ ,
\end{cases}
\end{equation}
and $\nu_+ = -iM\mu^2/k_+$. We set $N_h = N_\infty =
20$ throughout.

The numerical integration is started at $r_h =
2M(1+\delta)$ with $\delta = 10^{-4}$ and carried
outward to a numerical infinity $r_\infty$, chosen as
follows: for the gravitational and non-minimally
coupled scalar modes $r_\infty = 3000/|\sigma|$; for
the cloud perturbation $Z^+$ we set $r_\infty =
3000/|\omega_+|$ for radiative modes and $r_\infty =
100/|k_+|$ for bound-state modes. The source
integrals involving the background cloud profile are
truncated at $r_{\rm cld} = 30\,r_{\rm Bohr}$, where
$r_{\rm Bohr} = (M\mu^2)^{-1}$ is the characteristic
Bohr radius of the cloud; we have verified that this
truncation is sufficient for all values of $\alpha_c$
considered here.

We have developed our own integrator to compute the
amplitudes of the polar modes $h_{\ell m}^{\rm Z}$,
which are needed to determine the source term for
$Z_{\ell_j m_j}$ in Eq.~\eqref{eq:Zpm}. The resulting
cloud flux corrections $\mathcal{E}^{i}_{\ell_j
m_j}$, which depend on both the orbital radius $r_p$
and the gravitational coupling $\alpha_c = M\mu$, are
tabulated on a $26\times 77$ rectangular grid, with
$\alpha_c \in [0.05, 0.20]$ and $r_p/M \in [6.001,
34.88]$. The conservative corrections $\delta
E(r_p,\alpha_c)$ and $\delta\Omega(r_p,\alpha_c)$ 
discussed in the next Section are
tabulated on the same grid. These tables are
interpolated with a tensor-product cubic spline in
$(\alpha_c, r_p)$, implemented in \textsc{Python} and
directly incorporated into the binary trajectory
evolution described in Sec.~\ref{sec:setup}. We
validate the accuracy of this interpolation scheme by
comparing its output against direct evaluations of
the underlying Mathematica implementation at a set of
test points spanning the full range of $\alpha_c$ and
$r_p$, finding relative errors below $10^{-2}\%$
throughout for both the fluxes and the conservative
corrections.

% ---------------------------------------------------
\subsection{Conservative corrections to the
orbital dynamics}
\label{sec:conservative}
% ---------------------------------------------------

Beyond the dissipative fluxes computed above, the
presence of the scalar cloud induces conservative
corrections to the orbital dynamics at order
$\mathcal{O}(\xi^2)$, through the backreaction of the
cloud on the background geometry, arising from the
solution to Eq.~\eqref{eq: Two Field EE O(xi2)}. 
As we show in Sec.\ref{sec:dephasing} these 
corrections contribute as the dissipative cloud fluxes 
and must therefore be included for a consistent 
treatment of the orbital evolution, as also recently 
shown in \cite{Keijzer:2026vul,Li:2026foy}.

Following \cite{Brito:2023pyl}, we compute such
corrections to the Schwarzschild metric in ingoing
Eddington--Finkelstein coordinates, in which the
perturbed line element takes the form
\begin{equation}
ds^2 = -F(r)\,e^{2\xi^2\delta\lambda(r)}\,dv^2
+ 2e^{\xi^2\delta\lambda(r)}\,dv\,dr
+ r^2\,d\Omega^2\ ,
\label{eq:pertmetric}
\end{equation}
where $F(r) = f(r) - 2\xi^2\delta M(r)/r$. The two
metric perturbation functions $\delta M(r)$ and
$\delta\lambda(r)$ satisfy the radial equations
\begin{align}
\partial_r \delta M &=
r^2\!\left[
f(r)\,|\partial_r\tilde{R}_{00}|^2
+ \mu^2|\tilde{R}_{00}|^2
\right]\ ,
\label{eq:deltaMeq}\\
\partial_r \delta\lambda &=
2r\,|\partial_r\tilde{R}_{00}(r)|^2\ ,
\label{eq:deltalambdaeq}
\end{align}
where $\tilde{R}_{00}(r) = e^{i\omega_c r_\star}
R_{00}(r)$ is the radial profile of the background
monopole cloud in Eddington--Finkelstein coordinates.
These equations are integrated from $r_h$ to
$r_\infty$ with boundary conditions $\delta M(r_h) =
0$ and $\delta\lambda(r_\infty) = 0$, the latter
ensuring asymptotic flatness. The function
$\xi^2\delta M(r)$ gives the mass enclosed in the
cloud within radius $r$, with the total cloud mass
defined as $M_b = \xi^2\delta M(r_\infty)$.

A point particle moving on circular geodesics of the
spacetime \eqref{eq:pertmetric} acquires corrections
to its orbital energy and frequency. At leading order
in $\xi^2$ these read \cite{Brito:2023pyl}
\begin{align}
E(r_p) &= E_{\rm vac}(r_p)
+ \xi^2\,\delta E(r_p)\ ,
\label{eq:Ecorr}\\
\Omega(r_p) &= \Omega_{p}(r_p)
+ \xi^2\,\delta\Omega(r_p)\ ,
\label{eq:Omegacorr}
\end{align}
where $E_{\rm vac}$ is the particle energy in the
Schwarzschild spacetime
\begin{equation}
E_{\rm vac}=m_p\frac{r_p-2M}{\sqrt{r_p(r_p-3M)}}\ .
\end{equation}
The corrections are given by \cite{Brito:2023pyl}
\begin{align}
{\cal K}\,\delta E(r_p) =\;&
(r_p-6M)\delta M
+(r_p-2M)\bigl[
(6M-2r_p)\delta\lambda
\nonumber\\
&+r_p(2M-r_p)\delta\lambda'
+r_p\delta M'\bigr]\ ,
\label{eq:deltaE}\\[4pt]
\delta\Omega(r_p) =\;&
\frac{r_p(r_p-2M)\delta\lambda'
+2M\delta\lambda
-r_p\delta M'
+\delta M}
{2\sqrt{Mr_p^3}}\ ,
\label{eq:deltaOmega}
\end{align}
where ${\cal K} = 2(3M-r_p)\sqrt{r_p(r_p-3M)}$, all
metric functions are evaluated at $r = r_p$, and
primes denote radial derivatives. As we show in
Sec.~\ref{sec:dephasing}, these corrections can
dominate over the dissipative cloud contribution to
the gravitational-wave dephasing in the
small-$\alpha_c$ regime.

% ====================================================
\section{Numerical evolution}\label{sec:results}
% ====================================================

Having determined the values of the perturbations
controlling the adiabatic inspiral, we can now assess
the impact of the scalar charge and environmental
cloud on the EMRI dynamics, and its detectability
with LISA. In particular, we use two figures of merit
to quantify deviations from vacuum GR: the
gravitational-wave \emph{dephasing}, i.e. the
accumulated phase difference between the perturbed
inspiral and a reference vacuum GR waveform, and a
Fisher matrix analysis, discussed in
Sec.~\ref{sec:fisher}.

% ====================================================
\subsection{Binary configurations and parameter
choices}
\label{sec:setup}
% ====================================================

Throughout this section we consider three
representative EMRI systems spanning the range of
mass ratios and total masses targeted by LISA:
$(10^6$--$10)\,M_\odot$, $(10^6$--$50)\,M_\odot$, and
$(10^5$--$10)\,M_\odot$. For each system the
observation time is fixed to $T_{\rm obs} = 1\,{\rm
yr}$, with the inspiral ending at $r_{\rm fin} = 6M +
0.01M$ above the innermost stable circular orbit. The
starting radius $r_0$ is determined by integrating
the respective trajectory backward from $r_{\rm fin}$
over $T_{\rm obs}$.

We make use of the waveform model implemented in the
recent release of FastEMRIWaveforms (FEW)
\cite{Chua:2020stf,Katz:2021yft,Chapman-Bird:2025xtd},
augmented by the scalar fluxes for the beyond-GR
field, obtained through the recently developed
\texttt{STORM} package \cite{Gliorio:2026yvh}. The
environmental scalar-cloud contributions to the
dissipative and conservative sectors are incorporated
into FEW through a dedicated module we developed,
which allows the trajectory to be evolved including
either the dissipative flux alone or the combined
dissipative and conservative corrections.

The orbital phase evolution is obtained by
integrating the adiabatic equations
\begin{equation}
\frac{dr_p}{dt}=
\frac{dE/dt}{dE/dr_p}\ ,\qquad
\frac{d\Phi}{dt} = \Omega(r_p)\ ,
\label{eq:phidot}
\end{equation}
where $dE/dt$ is given by Eq.~\eqref{eq:totalflux}
and $E(r_p)$ is the orbital energy of
Eq.~\eqref{eq:Ecorr}. In computing the total fluxes
we sum over multipoles 
$\ell_j = 1, 2, 3$ and $\vert m_j\vert=\ell_j$ for the
cloud perturbations $Z^+$, while for the
gravitational and non-minimally coupled scalar field
we adopt the standard FEW setup, including amplitudes
down to a threshold of
$10^{-5}$~\cite{Chapman-Bird:2025xtd}. The
accumulated GW dephasing is then
\begin{equation}
\delta\Phi =
\frac{\Phi_{\rm vac} - \Phi_{\rm pert}}{\pi}\ ,
\label{eq:dephasing}
\end{equation}
measured in gravitational-wave cycles, where
$\Phi_{\rm vac}$ and $\Phi_{\rm pert}$ are the phases
accumulated over $T_{\rm obs}$ by the vacuum and
perturbed inspirals, respectively. As a rule of
thumb, a signal is considered detectable in a
matched-filtering search when $\delta\Phi \gtrsim 1$
cycle~\cite{Cutler:1994ys,Barack:2003fp}.

The inspiral waveforms are generated in the time
domain with a sampling interval of $dt = 5\,{\rm s}$,
and projected onto the LISA detector using the
\texttt{fastlisaresponse} package, producing
second-generation time-delay interferometry (TDI) $A$
and $E$ channels.

Each binary is characterised by three additional
parameters beyond the standard vacuum ones: the
scalar charge $d$, the gravitational coupling
$\alpha_c = \mu M$, and the cloud amplitude $\xi$. We
investigate the dependence of the dephasing on these
parameters by varying the charge within
$d \in [0.05, 0.2]$ and the coupling within
$\alpha_c \in [0.05, 0.2]$, for two representative
values of the cloud amplitude, $\xi = 1.27\cdot 10^{-3}$ and
$\xi = 10^{-2}$. Since our numerical calculations
assume a Schwarzschild primary with a monopole
$\ell_i=m_i=0$ cloud, which does not form through
superradiance, $\xi$ is treated here as a free
parameter. For $\xi =1.27\cdot 10^{-3}$, the cloud mass
satisfies $\bar{M}_b = M_b/M \lesssim 0.1$ across
the full range of $\alpha_c$ considered, and the
results agree with numerical predictions for
superradiantly formed clouds~\cite{Brito:2015oca}.
For $\xi = 10^{-2}$, however, the heavier
$(10^6$--$10)\,M_\odot$ and $(10^6$--$50)\,M_\odot$
systems may also require the polar gravitational-wave
flux corrections sourced by the $(2,1)$ field
equations, recently computed
in~\cite{Keijzer:2026vul,Li:2026foy} for the cloud case.
We therefore treat this value as an illustrative
upper limit, restricting $\alpha_c$ such that
$\bar{M}_b \lesssim 0.1$.

We further perform a full parameter-estimation
analysis based on the Fisher matrix formalism, which
allows us to estimate the statistical uncertainties
on the parameter set
\begin{equation}\label{eq:paramsfisher}
\boldsymbol{\theta} = \{M,\, m_p,\, \Lambda,\, \xi^2,\,
d_L,\, \theta_s,\, \phi_s,\, \theta_k,\, \phi_k,\,
p_0,\, \phi_0\}\ ,
\end{equation}
where $M$ and $m_p$ are the primary and secondary
masses, $\Lambda = d^2$, and $(d_L$, $\theta_s$,
$\phi_s$, $\theta_k$, $\phi_k$, $p_0$, $\phi_0)$ are
the luminosity distance, sky-position angles,
orbital angular momentum-orientation angles, initial orbital radius, and
initial phase, respectively. We sample directly on
$\Lambda$ and $\xi^2$, rather than on $d$ and $\xi$,
since the beyond-GR and environmental fluxes enter
the equations of motion linearly in these quantities;
the corresponding uncertainties on $d$ and $\xi$ are
then obtained by standard error propagation. 
For this analysis we fix the gravitational 
coupling $\alpha_c$ rather than treating it 
as an additional parameter, adopting a simplified 
setup in which the cloud is characterised by 
its amplitude $\xi$ alone. Note that this 
setup can be considered generic within a 
linear description of the cloud, for which 
$\alpha_c$ is fixed by the BH angular momentum 
through the superradiant saturation condition, 
as shown in Sec.~\ref{sec:regimes}. We relax 
this assumption in Sec.~\ref{sec:alphacsampling}, 
where we perform a more general analysis in 
which $\alpha_c$ is treated as a free parameter, together with those defined in 
Eq.~\eqref{eq:paramsfisher}.

The Fisher information matrix is defined as
\begin{equation}
\Gamma_{ij} = \left(
\frac{\partial h}{\partial\theta^i}
\Bigg|\,
\frac{\partial h}{\partial\theta^j}
\right)\ ,
\label{eq:fisher}
\end{equation}
where the inner product is weighted by the LISA noise
power spectral density $S_n(f)$,
\begin{equation}
(a|b) = 4\,\mathrm{Re}
\int_0^\infty
\frac{\tilde{a}(f)\,\tilde{b}^*(f)}{S_n(f)}\,df\ ,
\label{eq:innerproduct}
\end{equation}
and $\tilde{h}(f)$ denotes the Fourier transform of
the gravitational waveform. The $1\sigma$
marginalised uncertainty on parameter $\theta^i$ is
then $\Delta\theta^i = \sqrt{(\Gamma^{-1})_{ii}}$.
The Fisher matrix elements are computed with the
\texttt{StableEMRIFisher}
package~\cite{Kejriwal_StableEMRIFisher_2026}.
We adopt a second-order finite-difference stencil
throughout. For the configurations in which the
comparison was numerically feasible, we have verified
that using a fourth-order stencil instead changes the
statistical uncertainties $\lesssim 2\%$.

Given the size of the parameter space, we restrict
the Fisher analysis to a representative subset of the
configurations considered above: the two binaries
$(10^6$--$10)\,M_\odot$ and $(10^5$--$10)\,M_\odot$,
observed for $T_{\rm obs}=1\,{\rm yr}$, with fixed
scalar charge $d=0.1$ and $\alpha_c \in
\{0.05,0.10,0.15\}$. For each value of $\alpha_c$ the
cloud amplitude $\xi$ is fixed by requiring
$\bar{M}_b = M_b/M = 0.1$. For each configuration we
perform the Fisher analysis including only the
dissipative cloud contribution, and including both
the dissipative and conservative corrections, in
order to isolate the impact of the latter on the
recovered uncertainties. Finally, for each binary we
compute the signal-to-noise ratio, $\mathrm{SNR}^2 =
(h|h)$. Since the SNR varies slightly across the
different injected configurations, we rescale all
statistical uncertainties to a common reference value
of $\mathrm{SNR}=50$.

In addition to the statistical uncertainties from the
Fisher matrix, we assess the systematic bias incurred
when the recovery template does not fully capture the injected signal, e.g. when the environmental cloud 
is neglected. Following Cutler and
Vallisneri~\cite{Cutler:2007mi}, if the true signal
$h_{\rm true}$ differs from the recovery template
$h_{\rm rec}$ by a small mismodelled contribution
$\Delta h = h_{\rm true}-h_{\rm rec}$, the
leading-order bias on the recovered parameters
$\theta^i_{\rm rec}$ is
\begin{equation}
\Delta\theta^i =
\left(\Gamma_{\rm rec}^{-1}\right)^{ij}
\left(
\frac{\partial h_{\rm rec}}{\partial\theta^j}
\Bigg|\, \Delta h
\right)\ ,
\label{eq:cvbias}
\end{equation}
where $\Gamma_{\rm rec}$ is the Fisher matrix 
of the recovery template. Both $h_{\rm true}$ 
and $h_{\rm rec}$ are generated using their 
own self-consistent initial radius $p_0$,
obtained by backward-integrating each respective
model from $r_{\rm fin}$ over $T_{\rm obs}$. We 
refer the reader to App.~\ref{app:CV} for further 
details on the Cutler-Vallisneri formalism 
applied to the science cases discussed in Sec.~\ref{sec:fisher}. The estimates of the 
systematic shifts rely on the linear-signal 
approximation. Given the high sensitivity of 
EMRIs to even tiny deviations, shifts 
should be considered as indicative. A rigorous 
assessment requires a full Bayesian 
analysis, which we leave for future work.

% ====================================================
\subsection{Gravitational-wave dephasing}
\label{sec:dephasing}
% ====================================================

To disentangle individual signatures and assess
possible degeneracies, we first compute the dephasing
induced by each sector separately. We then consider
the full parameter space $(\alpha_c, d)$ with both
sectors simultaneously active, and characterise the
resulting dephasing contours.

%%%%%%%%%%%%%
\begin{figure}[hbpt!]
\centering
\includegraphics[scale=0.52]{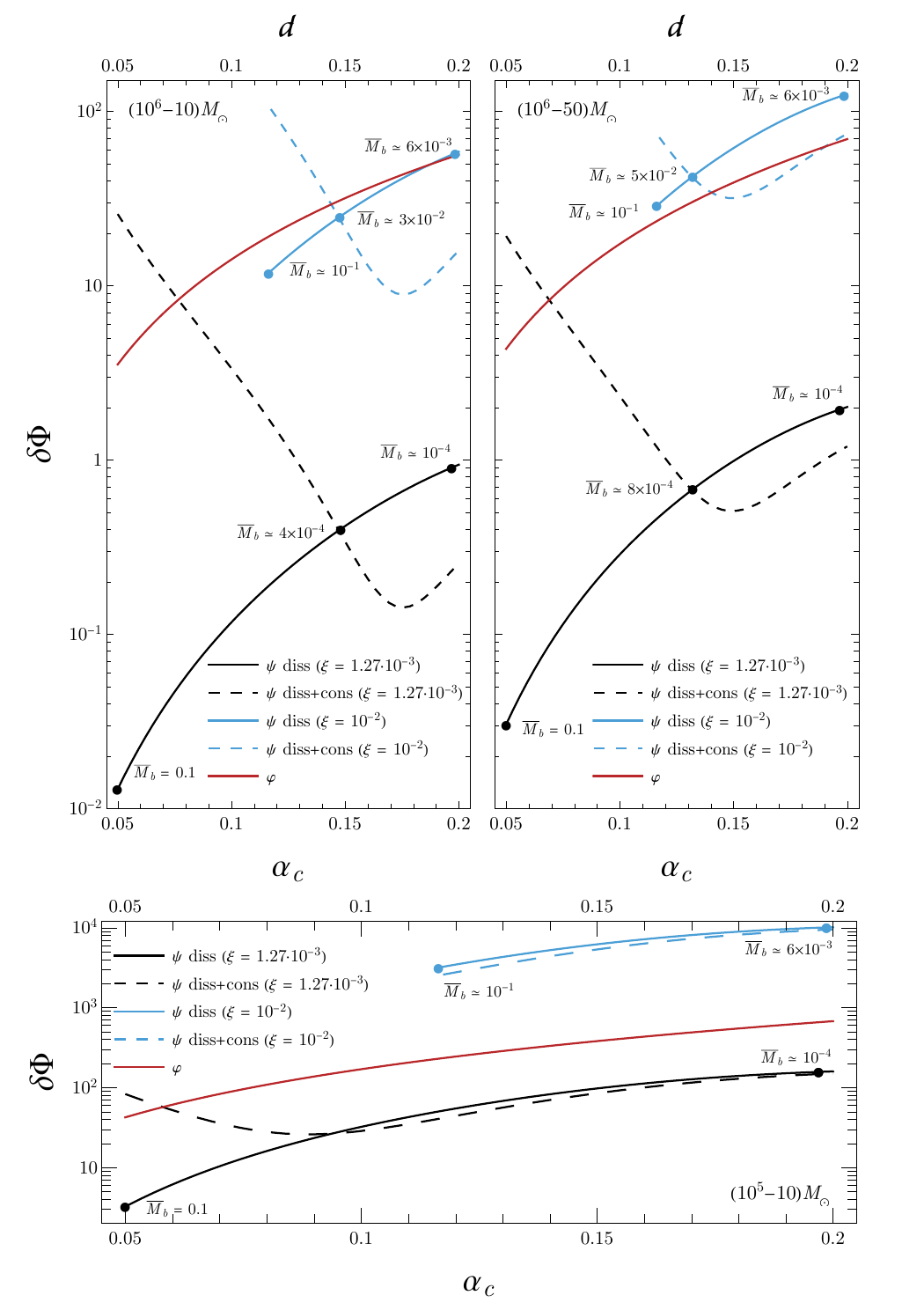}
\caption{
Dephasing $\delta\Phi$ (in GW cycles) accumulated
over a one-year observation for three EMRI systems,
computed as single-effect contributions from the
environmental scalar cloud $\psi$ (black and blue)
and the non-minimally coupled scalar $\varphi$ (red),
independently. Solid curves (\textit{diss}) include
only the additional scalar flux carried by $\psi$;
dashed curves (\textit{diss+cons}) additionally
include the conservative orbital corrections
$\delta\Omega$ and $\delta E$ arising from the metric
backreaction $h_{ab}^{(2,0)}$ of the cloud. Black
and blue curves correspond to cloud amplitudes
$\xi=1.27\cdot10^{-3}$ and $\xi=10^{-2}$, respectively. Filled
dots indicate the normalised total cloud mass
$\bar{M}_b=M_b/M$ for some reference configurations.
The bottom (top) horizontal axis shows the
gravitational coupling $\alpha_c$ (scalar charge
$d$); the two axes share the same numerical range,
allowing a direct visual comparison of the $\psi$ and
$\varphi$ effects.
}
\label{fig:single_effects}
\end{figure}
%%%%%%%%%%%%%

The three panels of Fig.~\ref{fig:single_effects}
show the dephasing $\delta\Phi$ assuming the cloud
and scalar charge contributions act independently.
For the cloud, solid and dashed curves correspond to
including only dissipative fluxes, and to
additionally including the conservative corrections
to the orbital energy and frequency, respectively. As
expected from previous studies
\cite{Maselli:2020zgv}, the dephasing induced by
$\varphi$ grows monotonically with the scalar charge
and can reach hundreds of cycles for binaries with
large mass ratios (bottom panel of
Fig.~\ref{fig:single_effects}).

When only dissipative terms are included, the cloud
dephasing also increases monotonically with
$\alpha_c$. For $\xi = 1.27\cdot 10^{-3}$ this contribution
remains subdominant with respect to the scalar
charge: for the $(10^6$--$10)\,M_\odot$ and
$(10^6$--$50)\,M_\odot$ systems $\delta\Phi$ stays
well below one cycle across most of the parameter
space, except near $\alpha_c \sim 0.2$. For
$\xi = 10^{-2}$ the cloud dephasing becomes
comparable to that induced by $d$. For the lighter
$(10^5$--$10)\,M_\odot$ system the cloud can
accumulate tens of cycles, exceeding the scalar
charge contribution by up to an order of magnitude at
$\xi = 10^{-2}$.

The picture changes considerably once conservative
corrections are included. At small $\alpha_c$ the
corrections to the background geometry dominate,
driving the dephasing to values up to tens of cycles,
well above the scalar charge contribution. As
$\alpha_c$ increases, the conservative contribution
decreases and, for all three systems, the dashed and
solid curves cross at an intermediate value of
$\alpha_c$, beyond which the dissipative-only
dephasing exceeds the full result. This behaviour
indicates that the conservative and dissipative
corrections enter Eq.~\eqref{eq:phidot} with opposite
signs, partially cancelling during the orbital
evolution. The cancellation is less pronounced for
the $(10^5$--$10)\,M_\odot$ system, for which the
dashed and solid curves remain close throughout,
diverging only at $\alpha_c \lesssim 0.1$.

\begin{figure}[hbpt!]
\centering
\includegraphics[scale=0.58]{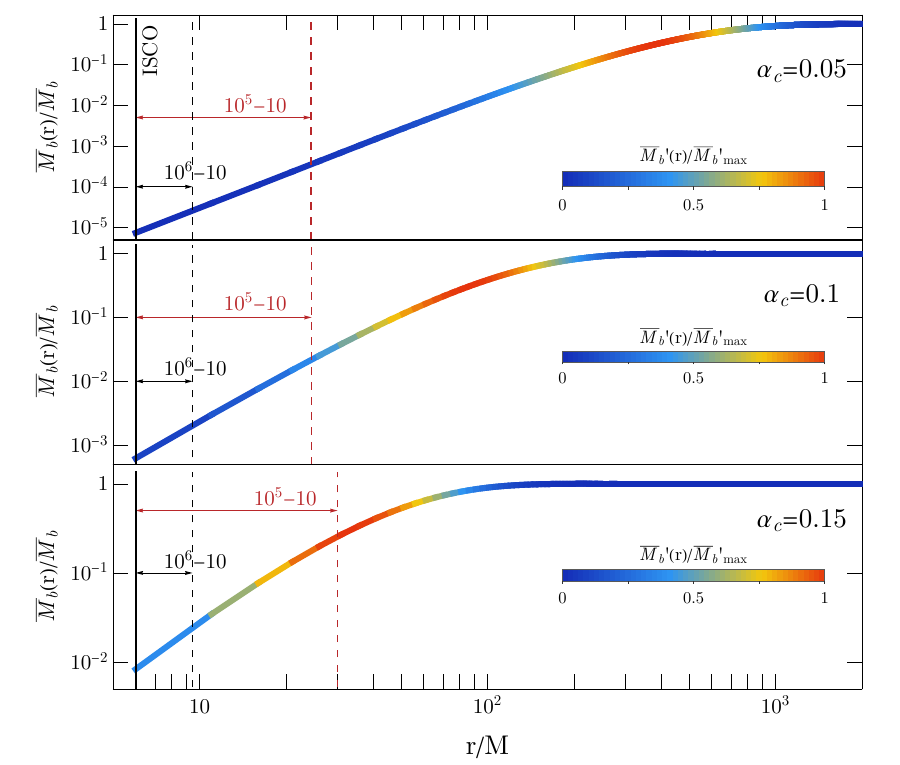}
\caption{
Cumulative cloud mass profile
$\bar{M}_b(r)/\bar{M}_b$, normalised to its
asymptotic value, as a function of $r/M$ for a
monopolar $\ell_i=0$ scalar cloud, shown for three
values of the gravitational coupling: $\alpha_c =
0.05$ (top panel), $\alpha_c = 0.10$ (middle panel)
and $\alpha_c = 0.15$ (bottom panel). The color
gradient encodes the radial mass distribution,
normalised to its maximum value, with red (blue) tones
corresponding to higher (lower) values. Vertical
lines mark the ISCO and the initial orbital
radii $r_0$ of the $(10^6$--$10)\,M_\odot$ (dashed black)
and $(10^5$--$10)\,M_\odot$ (dashed red) systems, for
inspirals lasting $1$~yr before the plunge. 
The initial radii are obtained from
evolutions that include both the dissipative and the
conservative effects of the cloud, with the cloud mass
fixed to $\bar{M}_b=0.1$. The two binaries are the 
same as those considered in Fig.~\ref{fig:single_effects}.
}
\label{fig:mass}
\end{figure}

The interplay between dissipative and conservative
corrections was also noted in \cite{Keijzer:2026vul,Li:2026foy}.
We provide here a physical interpretation in terms of
the position of the secondary's orbit within
the cloud. To this end, Fig.~\ref{fig:mass}
shows the cumulative cloud mass function
$\bar{M}_b(r)/\bar{M}_b$, normalised to its
asymptotic value, for three configurations with
$\alpha_c = 0.05$, $\alpha_c = 0.10$ and
$\alpha_c = 0.15$, corresponding to the filled dots
in Fig.~\ref{fig:single_effects}. The color gradient
along each curve encodes the radial mass distribution,
normalised to its maximum value, with red (blue) tones
corresponding to higher (lower) values. The
vertical lines mark the initial orbital radii $r_0$
of the $(10^6$--$10)\,M_\odot$ and
$(10^5$--$10)\,M_\odot$ systems.

For $\alpha_c = 0.05$ the cloud is extended, with
the bulk of its mass located well outside the initial
orbital radius of both systems. As a result, both
EMRIs evolve entirely within a region that
encloses only a small fraction of the total cloud
mass. In this regime the cloud acts effectively as an
exterior shell, producing two distinct effects: (i)
the cloud mass introduces a nearly constant redshift
correction, a global effect of the extended cloud;
(ii) the dissipative flux, which arises from the local
interaction of the secondary with the cloud, is
suppressed, since very little of the cloud's matter
lies in the region swept by the orbit.
Together, these effects explain why the
conservative sector dominates the dephasing at small
$\alpha_c$. We have tested this picture
quantitatively: rescaling the vacuum phase evolution
by a redshift factor $\sim 1-\bar{M}_b\,\alpha_c^2$
accounts for most of the accumulated dephasing at
small $\alpha_c$, both against the full
dissipative-plus-conservative signal and against the
conservative correction in isolation.

This redshift effect was observed independently in
\cite{Keijzer:2026vul,Li:2026foy,Brito:2023pyl} and, in the
context of dark matter density spikes, in
\cite{Cardoso:2022whc,Gliorio:2025cbh}.
Conversely, for an orbit well outside
the cloud the enclosed mass is the full $M_b$, and
the effect reduces to the mass shift $M\to M+M_b$
discussed in \cite{Keijzer:2026vul}. The redshift
effect has a direct observational consequence: in the
low-$\alpha_c$ regime the cloud signature reduces to
a nearly constant shift in the orbital energy and
frequency. The rich phenomenology of resonances,
sharp features, and dynamical friction encoded in
$\psi^{(1,1)}$ \cite{Baumann:2019ztm,Brito:2023pyl}
is strongly suppressed, and detecting the cloud
through its dynamical effects requires
$\alpha_c \gtrsim 0.1$--$0.2$, where the orbit
encloses a sizeable fraction of the cloud mass
(Fig.~\ref{fig:mass}). We show
in App.~\ref{app:dipole} that this conclusion extends
to the more astrophysically realistic case of a dipolar
$\ell_i=m_i=1$ cloud, for which the extended
structure is even more pronounced at the same
$\alpha_c$.

As $\alpha_c$ increases the cloud becomes more
compact, and the fraction of cloud mass enclosed within
the EMRI orbit grows. This transition is
visible in the middle panel of Fig.~\ref{fig:mass}
for $\alpha_c = 0.10$, where the starting radius of
the heavier system encloses about $0.2\%$ of the total
cloud mass, while that of the lighter system encloses
about $2\%$. For $\alpha_c = 0.15$ these fractions
rise to $\sim2\%$ and $\sim26\%$, respectively. In this regime
neither the conservative nor the dissipative
contribution can be neglected, and their partial
cancellation produces the non-trivial behaviour seen
in Fig.~\ref{fig:single_effects}.

%%%%%%%%%%%%%
%%%%%%%%%%%%%

\begin{figure}[hbpt!]
\centering
\includegraphics[scale=0.55]{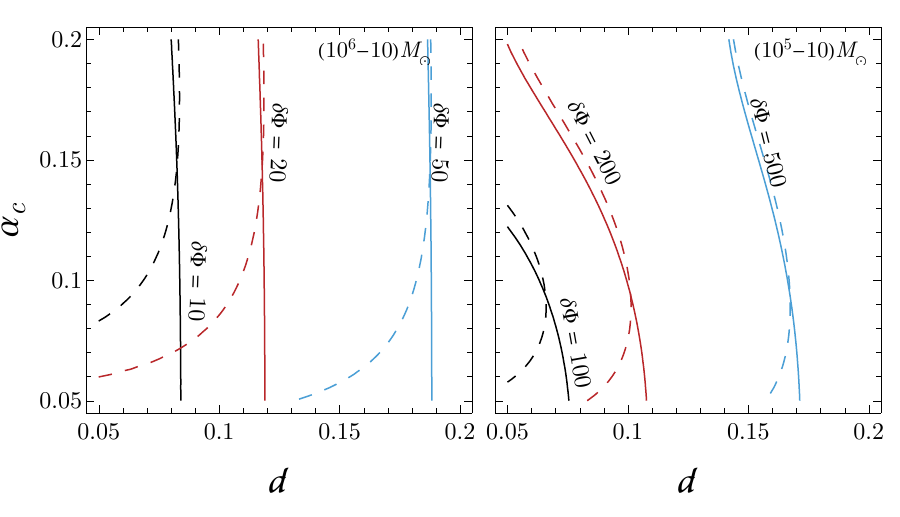}
\caption{
Contours of constant dephasing $\delta\Phi$ (in GW
cycles) in the joint parameter space $(\alpha_c,d)$
for two EMRI systems, $(10^6$--$10)\,M_\odot$ (left)
and $(10^5$--$10)\,M_\odot$ (right), with both the
scalar cloud $\psi$ and the non-minimally coupled
scalar $\varphi$ simultaneously active. The cloud
amplitude is fixed at the value $\xi=1.27\cdot10^{-3}$ for
which $\bar{M}_b=0.1$ at $\alpha_c=0.05$. Solid and
dashed lines assume only dissipative and dissipative
plus conservative contributions from $\psi$. Contours
are shown at $\delta\Phi=10,20,50$ cycles (left
panel) and $\delta\Phi=100,200,500$ cycles (right
panel).
}
\label{fig:joint_contours}
\end{figure}

We can now assess the joint effect of the scalar
charge and the cloud on the EMRI phase evolution.
Fig.~\ref{fig:joint_contours} shows contours of fixed
dephasing in the $(\alpha_c, d)$ plane for the
$(10^6$--$10)\,M_\odot$ and $(10^5$--$10)\,M_\odot$
systems. Solid and dashed curves correspond to
including only dissipative, and dissipative plus
conservative cloud contributions respectively, while
the scalar charge flux is always included.

%%%%%%%%%%%%%
%%%%%%%%%%%%%

The contour structure reflects the interplay between
the two sectors discussed above. At small $\alpha_c$
and $d$, the conservative cloud corrections
dominate and the scalar charge plays only a minor
role.
As $\alpha_c$ increases the contours curve and
the dependence on $d$ becomes more pronounced. In
this regime the gap between solid and dashed curves
narrows, consistent with the partial cancellation
between conservative and dissipative cloud
corrections identified in
Fig.~\ref{fig:single_effects}. Remarkably, the
combined dephasing is well approximated by the sum of
the individual contributions from each sector, with
only subleading differences. This near-additivity
holds across the full parameter space we consider.
For the lighter $(10^5$--$10)\,M_\odot$ system the
overall dephasing is larger by roughly an order of
magnitude, consistent with the single-effect results,
and detectable contours extend to smaller values of
both parameters. The two-dimensional structure of the
contours reveals a mild degeneracy between $\alpha_c$
and $d$, consistent with the degradation in the
statistical precision on $d$ that we find when the
cloud contribution is included in the Fisher matrix
analysis of Sec.~\ref{sec:fisher}.

% ====================================================
\subsection{Parameter estimation} \label{sec:fisher}
% ====================================================

% ====================================================
\subsubsection{Measurement of the scalar charge}
\label{sec:fisher-charge}
% ====================================================

\begin{figure}[hbpt!]
\centering
\includegraphics[scale=0.55]{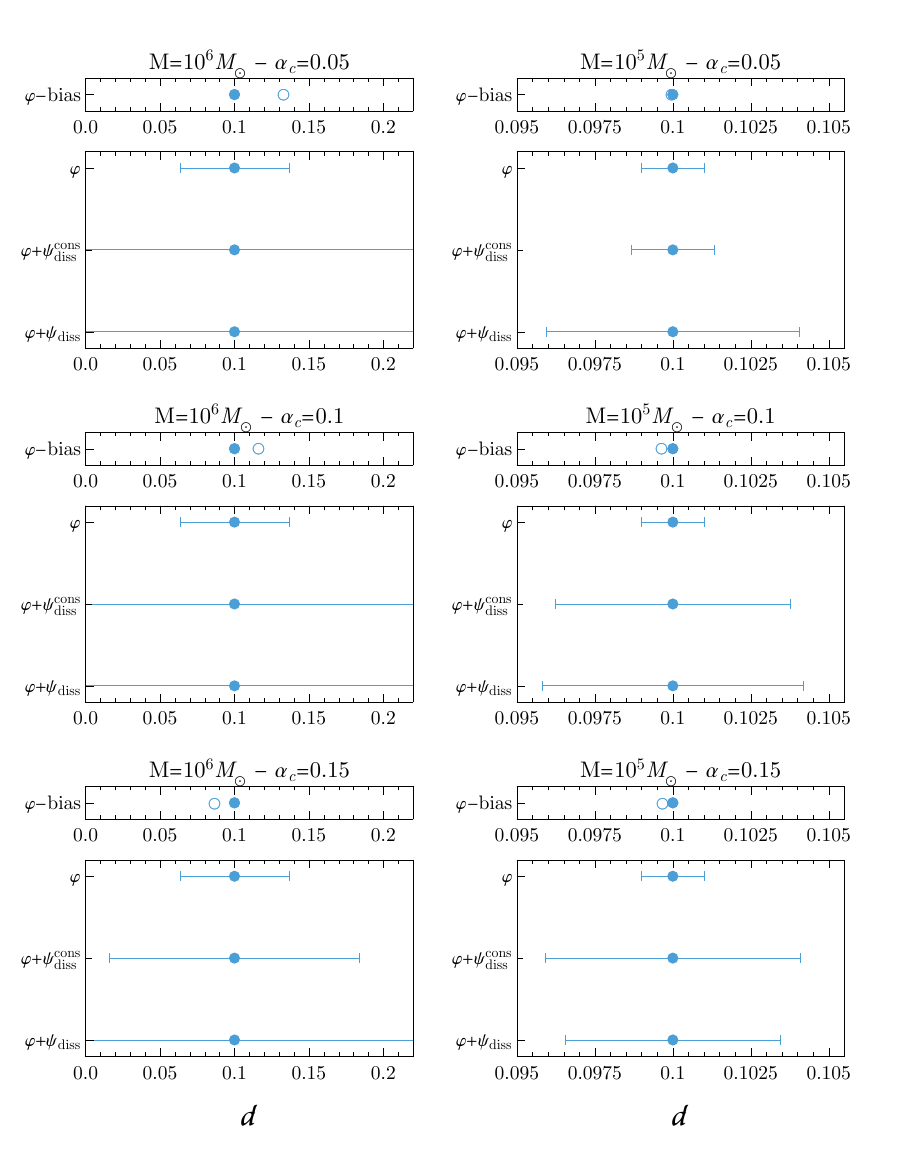}
\caption{
Statistical $95\%$ credible intervals on the
scalar charge $d$ (bottom sub-panels, blue markers)
for the three configurations $\varphi+\psi_{\rm
diss}$, $\varphi+\psi_{\rm diss}^{\rm cons}$, and
$\varphi$ (charge-only recovery, i.e. cloud switched
off), for $(10^6\text{--}10)\,M_\odot$ (left column)
and $(10^5\text{--}10)\,M_\odot$ (right column)
binaries, and for $\alpha_c = 0.05, 0.10, 0.15$, 
at fixed injected charge $d=0.1$ and cloud
mass $\bar{M}_b = 0.1$. The top strip in each panel
("$\varphi$-bias") shows the true injected value of
$d$ (filled marker) and the systematic bias on the
recovered $d$ (open circle) induced by neglecting the
environmental cloud, computed via the
Cutler--Vallisneri formalism of
Eq.~\eqref{eq:cvbias}, with the true signal including
both the dissipative and conservative cloud
corrections. All uncertainties are rescaled to a
common signal-to-noise ratio of $\mathrm{SNR}=50$.
}
\label{fig:errorsd}
\end{figure}

Figure~\ref{fig:errorsd} shows the $95\%$
credible intervals on the scalar charge $d$ computed
through the Fisher matrix, for binaries with
$M=10^6\,M_\odot$ (left column) and $M=10^5\,M_\odot$
(right column), with $d=0.1$. The main sub-panels
show errors for three configurations: (i) only the
scalar charge is present ($\varphi$); (ii) both the
charge and the cloud affect the dynamics, the latter
through dissipative effects only
($\varphi+\psi_{\rm diss}$); (iii) the charge and the
cloud are both active, with the latter modifying both
the dissipative and conservative dynamics
($\varphi+\psi_{\rm diss}^{\rm cons}$). The cloud
mass is fixed to $\bar{M}_b=0.1$, while we vary
$\alpha_c=(0.05,0.10,0.15)$.

For both $M=10^6\,M_\odot$ and $M=10^5\,M_\odot$,
including the cloud contribution degrades the
detectability of the scalar charge. 
This is particularly severe for the more massive 
binaries, for which the measurement of $d$ becomes 
compatible with GR in all cases except the full 
model with $\alpha_c=0.15$, while it is constrained 
to be different from zero at more than $95\%$ 
when the cloud is absent. For systems with 
$M=10^5\,M_\odot$, the error on $d$
can be up to four times larger in the presence of
the cloud; nevertheless, in all the configurations we
considered, the charge remains accurately measured
and $d=0$ is comfortably excluded. We further note 
that including the conservative contribution changes 
the error on $d$, by an amount and in a direction 
that depend on the primary mass and on $\alpha_c$, 
reflecting the partial cancellation between conservative 
and dissipative cloud effects identified in 
Sec.~\ref{sec:dephasing}. For $M=10^5M_\odot$ and 
$\alpha_c=0.15$, for instance, the uncertainty assuming 
only dissipative contributions is slightly smaller 
than for the $\varphi+\psi_{\rm diss}^{\rm cons}$ case, 
whereas for $M=10^6M_\odot$ at the same coupling 
the conservative correction reduces it.

The top strip in each panel shows the systematic
error on the charge computed through the CV approach
assuming that the recovery template neglects the
cloud contribution. The bias is larger for
$M=10^6\,M_\odot$ and leans toward smaller values of
$d$ as $\alpha_c$ increases. The effect becomes
almost negligible for the lighter primary we
consider, with $\Delta d$ almost coincident with the
injected value, for all configurations.

To assess the robustness of these results against the
value of the cloud mass and the scalar charge, we
repeat this analysis for two additional
configurations, shown in App.~\ref{app:errors}.
Figure~\ref{fig:errorsd2} shows the statistical and
systematic errors on the scalar charge for two
further configurations we analysed, with
$(\bar{M}_b=0.01,\,d=0.1)$ and
$(\bar{M}_b=0.1,\,d=0.025)$. In both cases the
behavior of the errors on $d$ is qualitatively
similar to that found for the fiducial configuration
analysed above. We note, however, that for $d=0.025$,
$M=10^6\,M_\odot$ binaries only lead to an upper
bound on the charge, whose posterior is always
compatible with $d=0$. Lighter EMRIs with
$M=10^5\,M_\odot$ lead to meaningful constraints for
all configurations we considered, with a negligible
bias on $d$.

In the case of a lighter cloud with $\bar{M}_b=0.01$,
the charge measurability improves. For
$M=10^6\,M_\odot$ we obtain $d$ to be different
from zero at $95\%$ when both conservative and
dissipative effects are included, and
$\alpha_c=0.15$. As expected, for $M=10^5\,M_\odot$
constraints improve significantly, with small
systematic errors.

%%%%%%%%%%%%%
%%%%%%%%%%%%%

% ====================================================
\subsubsection{Measurement of the environment
parameters} \label{sec:fisher-cloud}
% ====================================================

\begin{figure}[hbpt!]
\centering
\includegraphics[scale=0.55]{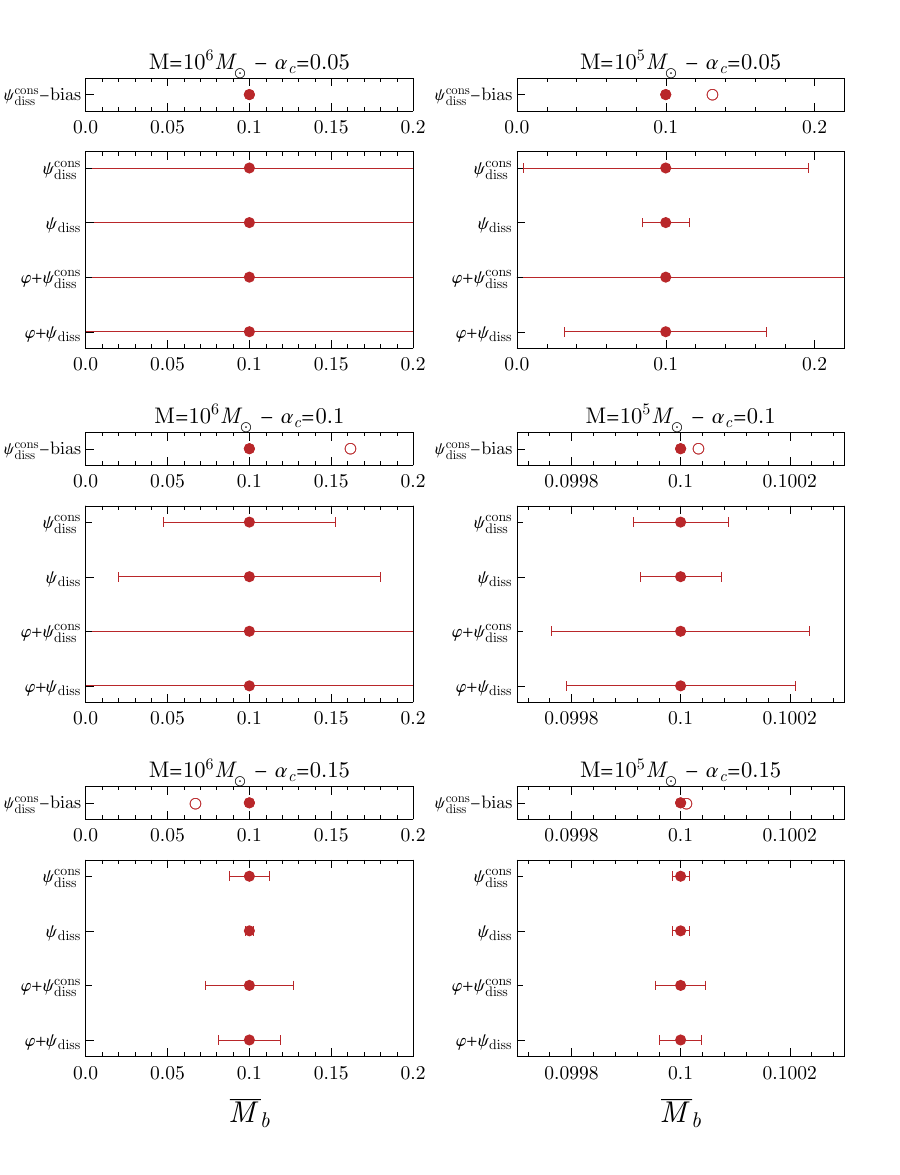}
\caption{
Statistical $95\%$ credible intervals on the
cloud mass $\bar{M}_b = M_b/M$, for the four
configurations $\varphi+\psi_{\rm diss}$,
$\varphi+\psi_{\rm diss}^{\rm cons}$, $\psi_{\rm
diss}$, and $\psi_{\rm diss}^{\rm cons}$ (cloud-only
recovery, i.e. scalar charge switched off), for
$(10^6\text{--}10)\,M_\odot$ (left column) and
$(10^5\text{--}10)\,M_\odot$ (right column) binaries,
and for $\alpha_c = 0.05, 0.10, 0.15$, at fixed
injected charge $d=0.1$ and cloud mass $\bar{M}_b =
0.1$. The top strip in each panel "$\psi_{\rm
diss}^{\rm cons}$-bias" shows the true injected
value of $\bar{M}_b$ (filled marker) and the
systematic bias on the recovered $\bar{M}_b$ (open
circle) induced by neglecting the scalar charge,
computed via the Cutler--Vallisneri formalism of
Eq.~\eqref{eq:cvbias}. All uncertainties are rescaled
to a common signal-to-noise ratio of
$\mathrm{SNR}=50$.
}
\label{fig:biasMb}
\end{figure}

We can now focus on the constraints inferred on the
cloud mass for the same binary configurations
described in Sec.~\ref{sec:fisher-charge}. The large
sub-panels of Fig.~\ref{fig:biasMb} show the
$95\%$ credible intervals on $\bar{M}_b$ for
$d=0.1$. Configurations labelled by
$\varphi+\psi_{\rm diss}$ and
$\varphi+\psi_{\rm diss}^{\rm cons}$ correspond to a
Fisher analysis in which the scalar charge is fixed
to $d=0.1$, while error bars labelled by
$\psi_{\rm diss}$ and $\psi_{\rm diss}^{\rm cons}$
correspond to a Fisher analysis with zero scalar
charge injected. The accuracy of the constraints is
strongly dependent on the gravitational coupling.
When the scalar charge is included among the source
parameters, constraining the cloud to be different
from vacuum for $M=10^6\,M_\odot$ ($M=10^5\,M_\odot$)
requires $\alpha_c\gtrsim 0.15$
($\alpha_c\gtrsim 0.1$). Correlations with the scalar
charge tend, in general, to degrade the measurement
of $\bar{M}_b$, although this effect becomes 
unimportant for $\alpha_c\gtrsim0.1$ 
($\alpha_c\gtrsim0.15$) for $M=10^5M_\odot$ 
($M=10^6M_\odot$). Constraints for 
$M=10^5\,M_\odot$ become particularly stringent.
Note that including only dissipative contributions
leads, in general, to stronger but unphysical
constraints. The top strip in each panel, labelled
"$\psi_{\rm diss}^{\rm cons}$-bias", shows the true
injected value of $\bar{M}_b$ (filled marker) and the
systematic bias on the recovered $\bar{M}_b$ (open
circle) induced by neglecting the scalar charge. The
bias decreases with $\alpha_c$, and, as also seen in
the previous section, it becomes subdominant for
binaries with $M=10^5\,M_\odot$.

To assess the robustness of these results against the
value of the cloud mass and the scalar charge,
Figure~\ref{fig:errorsMb2} (see
App.~\ref{app:errors}) shows the statistical errors
for the other configurations we analysed, with
$(\bar{M}_b=0.01,\,d=0.1)$ and
$(\bar{M}_b=0.1,\,d=0.025)$. 
Reducing the charge changes the statistical errors 
on the cloud mass only slightly, by a few percent 
at most, while it reduces the systematic errors 
when $d$ is not included within the parameter 
estimation. On the contrary, when we fix the 
cloud to be $1\%$ of the BH
mass, constraints in general worsen. When the scalar
charge is included within the parameters, all values
of $\bar{M}_b$ are compatible with vacuum, except for
systems with $M=10^5\,M_\odot$ and
$\alpha_c\gtrsim 0.1$ -- the same threshold
identified above -- for which $\bar{M}_b$ is
constrained to be different from vacuum.

%%%%%%%%%%%%%
%%%%%%%%%%%%%

% ====================================================
\subsubsection{The effect of the cloud conservative
corrections} \label{sec:fisher-cloudconsdiss}
% ====================================================

Given the relevance of conservative corrections for
the environmental sector, we explore here their
impact on the parameter estimation of the cloud
parameters when the recovery template accounts for
dissipative effects only. In particular, using the
Cutler--Vallisneri method, we compute the bias on the
waveform parameters assuming that the injected (true)
signal $h_{\rm true}$ contains both the dissipative
and conservative contributions to the dynamics, while
the recovery template $h_{\rm rec}$ includes only the
dissipative terms. For both the recovery and
injection signals we set the scalar charge of the
secondary to zero, so that any deviation from the
vacuum GR baseline is entirely controlled by the
environment surrounding the primary.

\begin{figure}[hbpt!]
\centering
\includegraphics[scale=0.45]{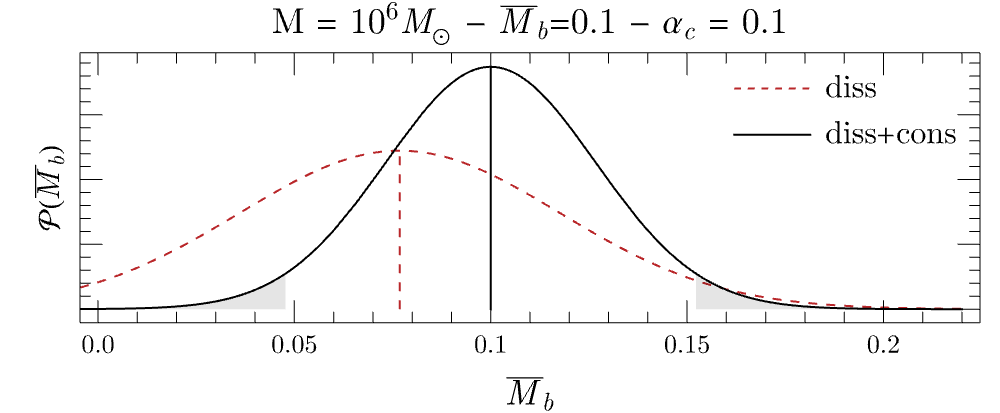}
\includegraphics[scale=0.45]{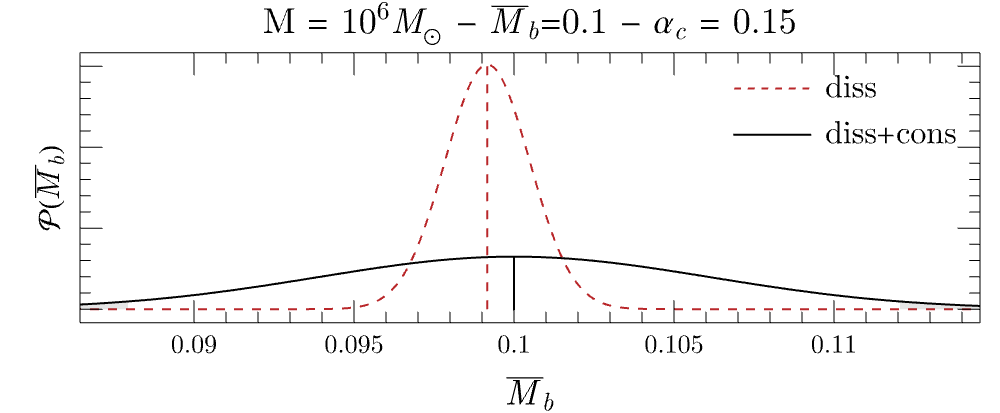}
\includegraphics[scale=0.45]{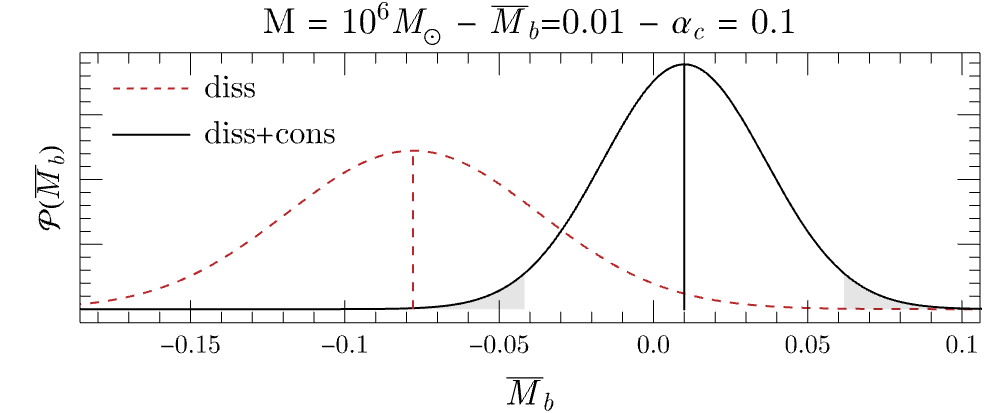}
\includegraphics[scale=0.45]{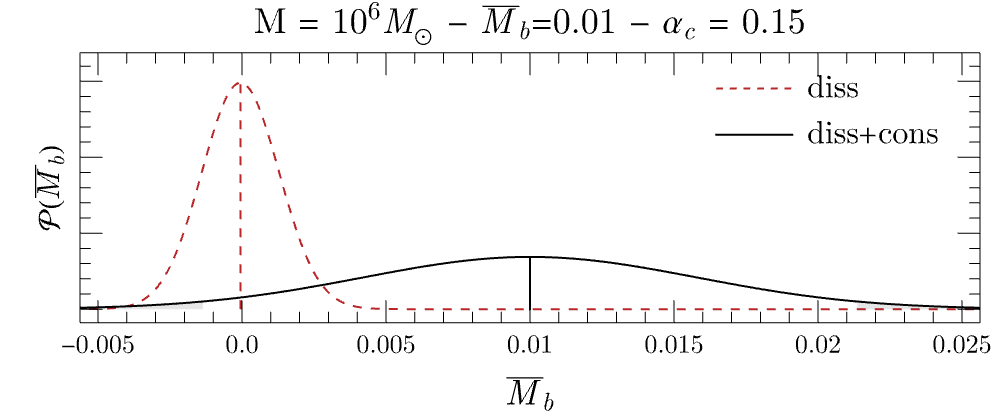}
\includegraphics[scale=0.45]{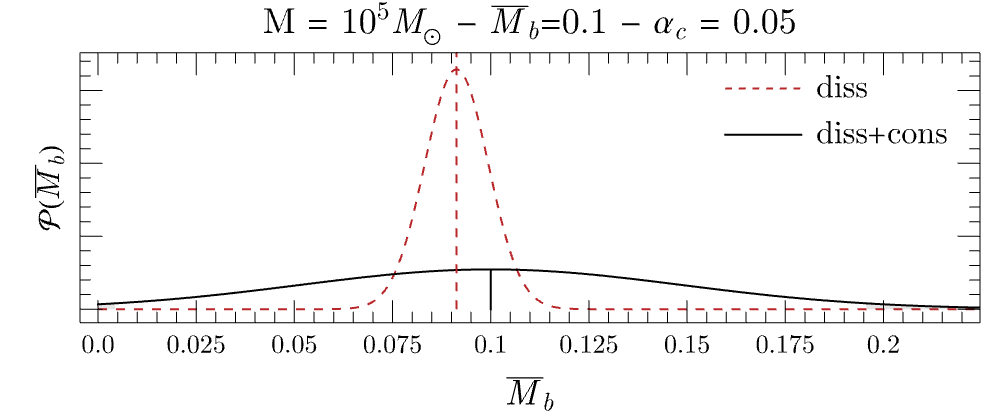}
\caption{
Bias on the cloud mass due to neglecting conservative
effects in the parameter estimation, assuming zero
charge. The solid black curve in each panel shows the
probability distribution of the cloud mass $\bar{M}_b
= M_b/M$, reconstructed via the Fisher matrix
assuming that both dissipative and conservative
corrections affect the binary dynamics. The white
region between the shaded areas corresponds to the
$95\%$ credible interval of $\mathcal{P}(\bar{M}_b)$.
The dashed red curve shows the probability
distribution of $\bar{M}_b$ obtained when recovering
a signal containing both dissipative and conservative
contributions with a template that includes only the
dissipative effect. This distribution peaks at the
biased value indicated by the dashed vertical line,
computed using the Cutler--Vallisneri approach. The
five panels correspond to different binary
configurations, with uncertainties rescaled to a
common signal-to-noise ratio of $\mathrm{SNR}=50$.
}
\label{fig:errorsMb}
\end{figure}

The first four panels of Fig.~\ref{fig:errorsMb} show
the posterior distribution of $\bar{M}_b$ recovered
using the incorrect (dashed red) and correct (solid
black) templates, for the four combinations of
$\bar{M}_b=(0.1,0.01)$ and $\alpha_c=(0.10,0.15)$ at
$M=10^6\,M_\odot$. For this primary mass we do not
show results for $\alpha_c=0.05$, since $\bar{M}_b$
remains unconstrained regardless of the recovery
template used, making the systematic bias irrelevant.
As the cloud mass decreases, the bias becomes more
severe. In all cases shown, neglecting the
conservative correction systematically shifts the
peak of the recovered posterior toward lower values
of $\bar{M}_b$ relative to the correct
dissipative-plus-conservative case. This may reflect
the fact that, in this regime, the dissipative flux
alone produces a comparatively weak imprint on the
phase evolution, so that the recovery template
compensates for the missing (and typically dominant)
conservative contribution by driving the inferred
cloud mass toward smaller values. For
$\bar{M}_b=0.01$ and $\alpha_c=0.15$ in particular,
mismodelling the recovery template yields a posterior
compatible with the vacuum case, whereas correctly
including both the conservative and dissipative
contributions constrains $\bar{M}_b$ to be nonzero at
more than $90\%$.

The last panel of Fig.~\ref{fig:errorsMb} shows the
bias analysis for $M=10^5\,M_\odot$, $\bar{M}_b=0.1$
and $\alpha_c=0.05$. Interestingly, while the bias on
the recovered value of $\bar{M}_b$ is small,
neglecting the conservative correction artificially
narrows the posterior, yielding a misleadingly tight
constraint. As discussed in Sec.~\ref{sec:dephasing},
this is possibly due to a partial cancellation
between the conservative and dissipative effects at
low coupling. For the remaining $M=10^5\,M_\odot$
configurations with $\alpha_c=(0.10,0.15)$, the bias
is negligible regardless of the cloud mass
$\bar{M}_b$ considered, and we do not show them here.
For $\alpha_c=0.05$ and $\bar{M}_b=0.01$, instead,
$\bar{M}_b$ remains unconstrained regardless of the
recovery template used.

%%%%%%%%%%%%%
%%%%%%%%%%%%%

% ====================================================
\subsubsection{False deviations from vacuum-GR}
\label{sec:falsedeviations}
% ====================================================

\begin{figure*}[hbpt!]
\centering
\includegraphics[scale=0.75]{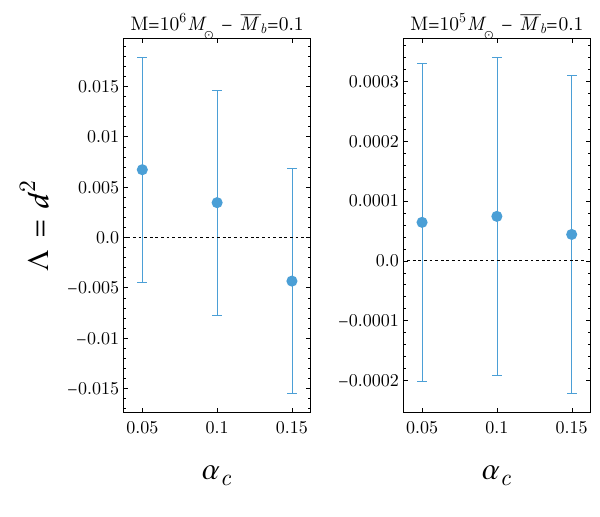}
\includegraphics[scale=0.75]{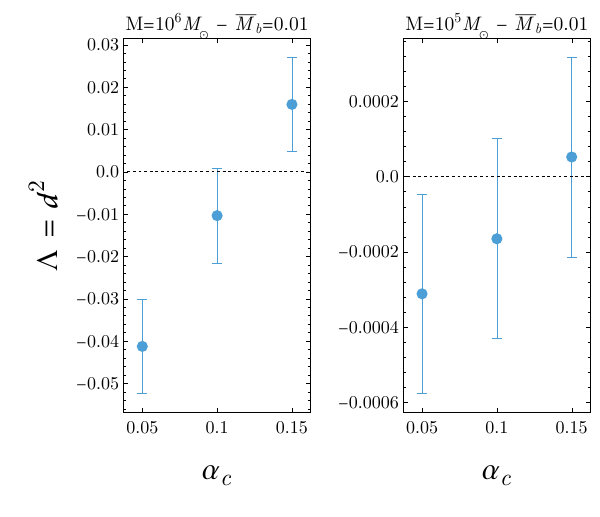}
\includegraphics[scale=0.75]{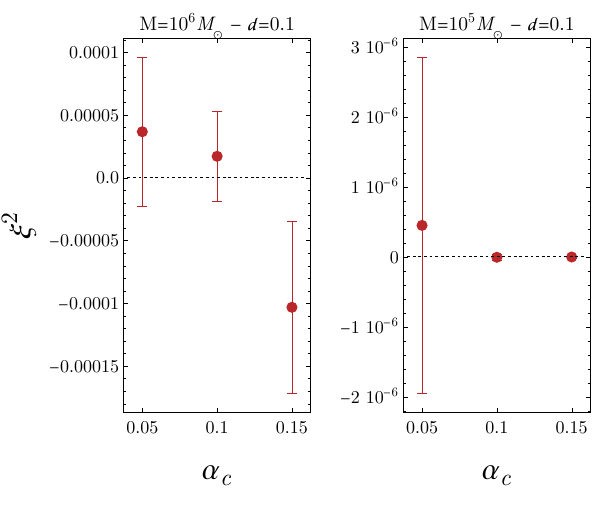}
\includegraphics[scale=0.75]{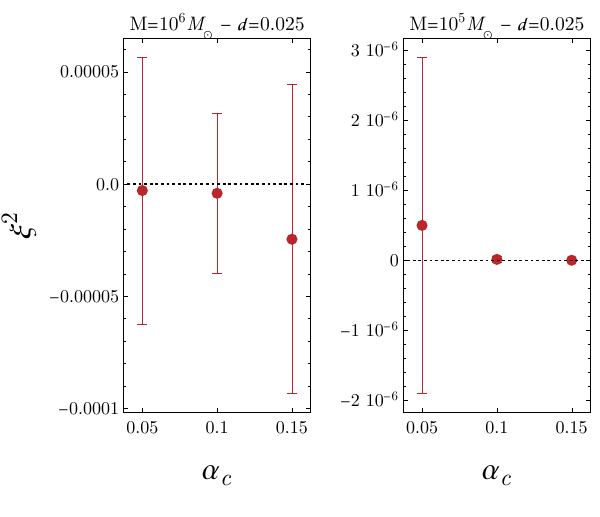}
\caption{
Systematic bias, obtained via the Cutler--Vallisneri
approach, on the scalar-charge amplitude
$\Lambda=d^2$ (top row, case (a)) and on the cloud
amplitude $\xi^2$ (bottom row, case (b)), as a
function of $\alpha_c$. In case (a) the injected
signal contains only the environmental cloud
(dissipative and conservative contributions, with
zero scalar charge), while the recovery template
includes the scalar charge only; in case (b) the
injected signal contains only the scalar charge,
while the recovery template includes the
environmental cloud (dissipative and conservative
contributions). Error bars show the $3\sigma$
statistical uncertainty of the recovery template. 
The dashed horizontal line marks $\Lambda=0$ (top 
row) or $\xi^2=0$ (bottom row), the true injected 
value of the parameter neglected by the recovery 
template in each case. From left to right, the four 
columns of the top row show $(10^6\text{--}10)\,M_\odot$ 
and $(10^5\text{--}10)\,M_\odot$ binaries at
$\bar{M}_b=0.1$, followed by the same two systems 
at $\bar{M}_b=0.01$. The four columns of the bottom 
row show the same two binaries at fixed $d=0.1$, 
followed by $d=0.025$. All uncertainties are rescaled 
to a common signal-to-noise ratio of $\mathrm{SNR}=50$.
}
\label{fig:falsedev}
\end{figure*}

As a final part of our analysis, we study whether
mismodelling of the recovery template could lead to
false deviations from vacuum GR. We consider two
cases: (a) the injected signal contains the scalar
cloud, with both its dissipative and conservative
contributions, while the recovery template includes
the scalar charge only; (b) the complementary
scenario, in which the injected signal contains only
the scalar charge, while the recovery template
includes the environmental cloud.
Figure~\ref{fig:falsedev} shows the results of this
analysis as a function of $\alpha_c$, with the top
and bottom rows corresponding to cases (a) and (b),
respectively. In each panel we show the systematic
bias, obtained from the Cutler--Vallisneri approach,
on $\Lambda=d^2$ (top row) or $\xi^2$ (bottom row),
together with the $3\sigma$ statistical uncertainty. 
A false deviation would require the $3\sigma$
interval of a given point to exclude $\Lambda=0$ (or
$\xi^2=0$), marked by the dashed horizontal line.

We first discuss the results for case (a). For
$\bar{M}_b=0.1$ the recovered $\Lambda$ is consistent
with zero for all configurations, with negligible
bias for binaries with $M=10^5\,M_\odot$. For a less
massive background cloud, $\bar{M}_b=0.01$, the
recovered $\Lambda$ becomes increasingly inconsistent
with zero as $\alpha_c$ decreases; in this regime,
however, $\Lambda$ shifts to a negative, unphysical
value.

We now turn to case (b).\footnote{Unlike case (a),
where the recovery template ($\varphi$) does not
depend on $\alpha_c$ at all, in case (b) the
derivative $\partial h_{\rm rec}/\partial\xi^2$,
evaluated at the correct linearisation point
$\xi^2=0$, still depends on $\alpha_c$ through the
radial profile of the assumed cloud. The
$\alpha_c$-dependence of the bias in this case should
therefore be interpreted as a per-mass hypothesis
test, given that, in our simplified setup, the
gravitational coupling is not treated as a free
parameter.} The bias on the cloud mass leading to a
false deviation from vacuum is quantitatively less
important. For injected signals with scalar charge
$d=0.1$ and $d=0.025$, the recovered value of $\xi^2$
is always consistent with the vacuum case within the
$3\sigma$ interval, except for the configuration with
$M=10^6\,M_\odot$, $d=0.1$, and $\alpha_c=0.15$. As
in case (a), however, this bias shifts to a negative,
unphysical value of $\xi^2$.

Overall, these results indicate that, for 
the parameter values we considered, the 
bias that could signal a false deviation from 
vacuum GR points to a formally unphysical 
region of parameter space ($\Lambda<0$ 
or $\xi^2<0$), except for the EMRI with 
$M=10^6M_\odot$, $\bar{M}_b=0.01$ and 
$\alpha_c=0.15$, for which $\Lambda>0$ at 
$3\sigma$.
A physical prior accounting for the fact that 
both $\Lambda$ and $\xi^2$ are non-negative, 
would push the posterior towards zero, i.e. 
in favour of no-deviation. The cloud around 
the primary and a scalar charge on the secondary 
are therefore unlikely to be mistaken for each 
other.

%%%%%%%%%%%%%
%%%%%%%%%%%%%

% ====================================================
\subsubsection{Direct constrains on $\alpha_c$}
\label{sec:alphacsampling}
% ====================================================

\begin{figure}[hbpt!]
\centering
\includegraphics[scale=0.45]{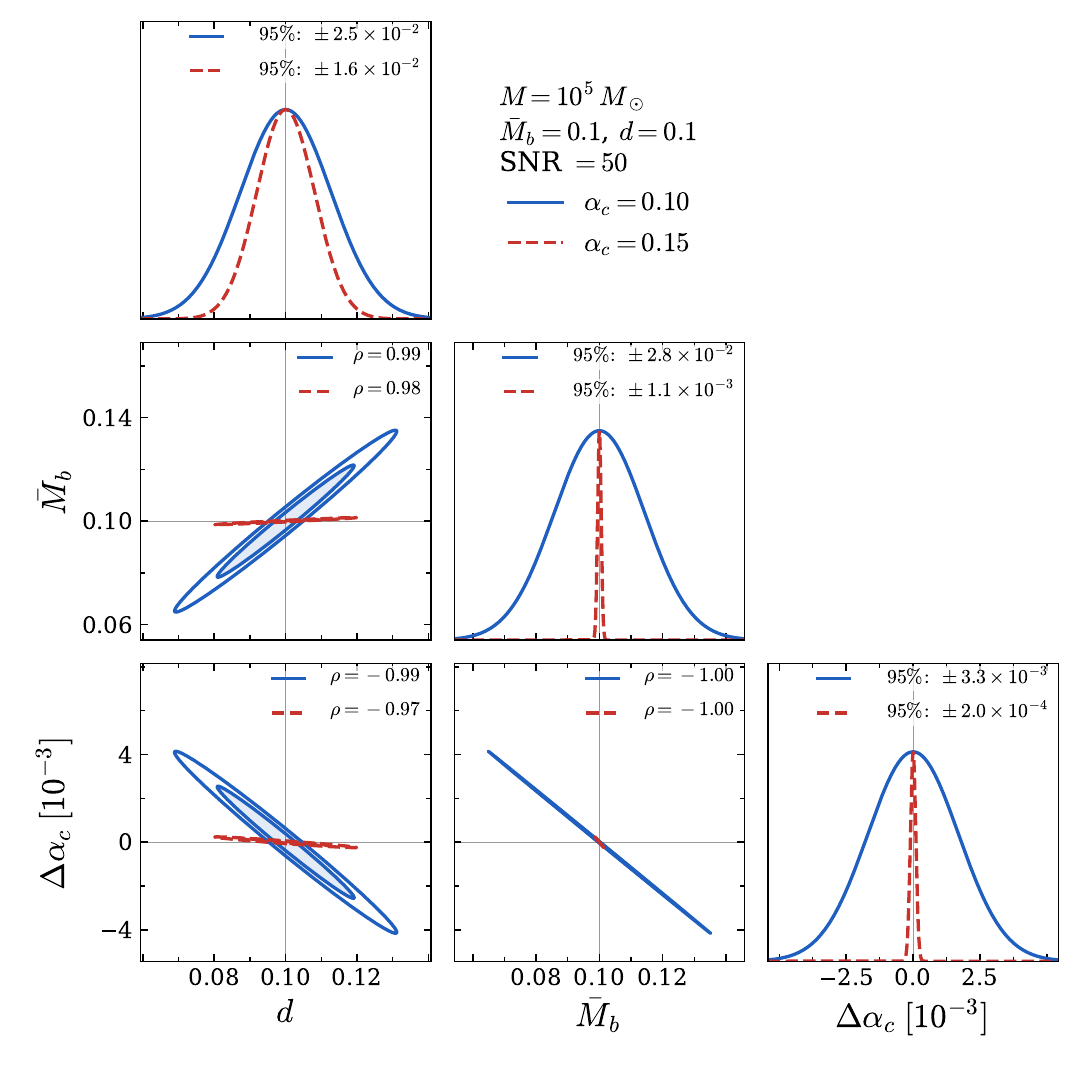}
\includegraphics[scale=0.45]{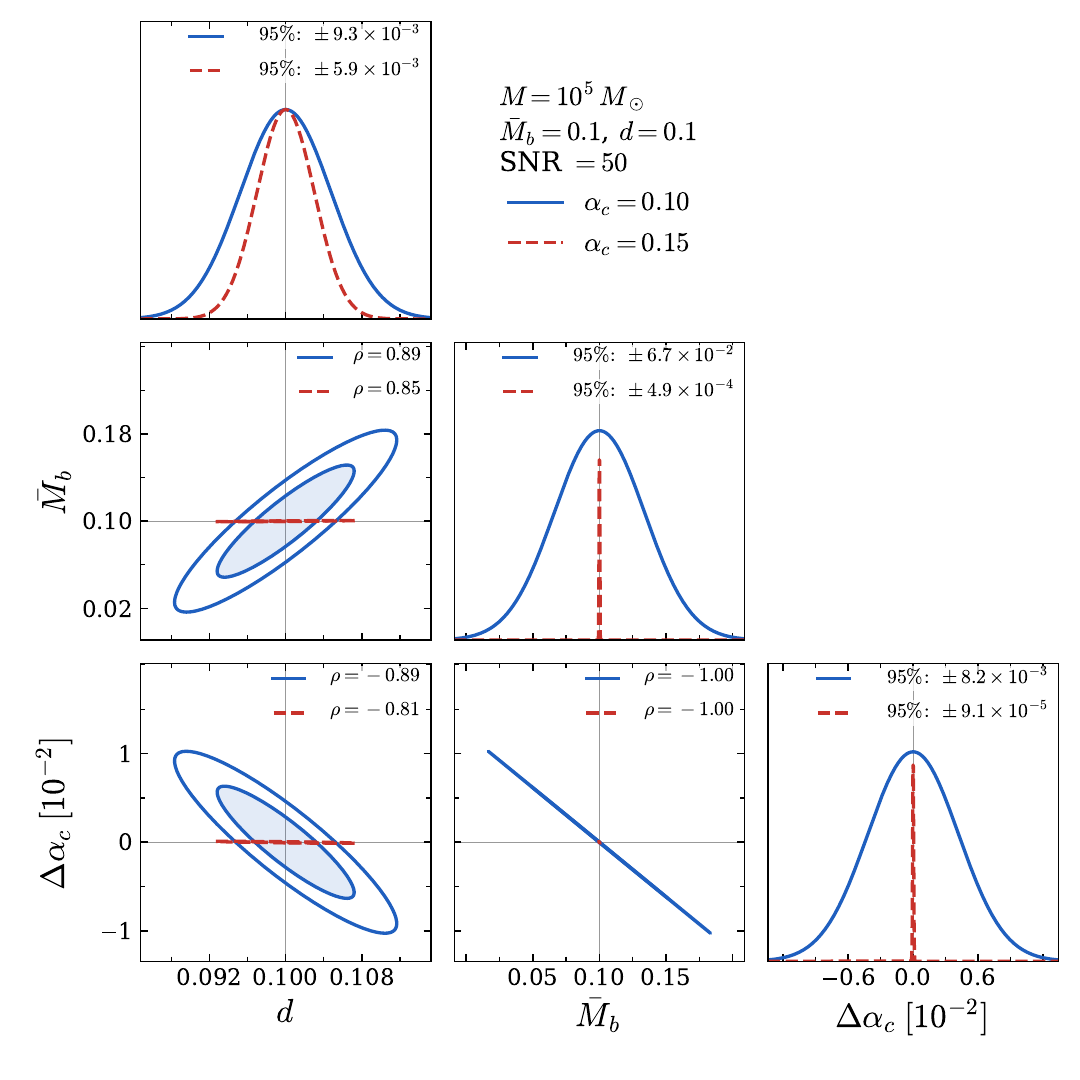}
\caption{Marginal (diagonal) and joint (off-diagonal) 
posterior distributions of $(d,\bar{M}_b,\alpha_c)$, 
forecast for an EMRI with $M=10^5M_\odot$ and 
$m_p=10M_\odot$ observed by LISA for one year 
with an SNR of 50. We assume $\bar{M}_b=0.1$ and 
$d=0.1$; solid blue and dashed red curves 
correspond to $\alpha_c=0.1$ and $\alpha_c=0.15$, 
respectively. In the top-right corner of 
each marginal (joint) panel we show the 
corresponding $95\%$ credible interval 
(correlation coefficient). In the joint panels, 
the shaded region and the outer contour enclose 
$68\%$ and $95\%$ of the probability, respectively. 
The top and bottom corner plots correspond to 
evolutions that include both conservative and 
dissipative cloud corrections, and dissipative 
corrections only, respectively. 
We offset $\alpha_c$ by its injected value for 
visualisation purposes. The marginal distributions 
are normalised to the same 
peak height.}\label{fig:threeparsanalysis}
\end{figure}

Throughout the numerical analysis 
we have kept the gravitational coupling 
$\alpha_c$ fixed, leaving the amplitude 
$\xi$ of the environmental perturbation as 
the only parameter to be determined. 
Constraints on the cloud mass and on the 
scalar charge should therefore be read as 
conditional on this assumption. To 
explore how this assumption affects 
our results, we have performed a few 
selected analyses in which both the 
amplitude $\xi$ and $\alpha_c$ 
are included among the recovered 
parameters \eqref{eq:paramsfisher}. The 
corner plots in Fig.~\ref{fig:threeparsanalysis} 
shows the results for $M=10^{5}M_\odot$, 
$\bar{M}_b=0.1$, $d=0.1$, and $\alpha_c=(0.1,0.15)$. Top and bottom panels 
correspond to EMRI evolution in which 
dissipative and conservative, and only 
dissipative cloud contributions are taken 
into account. Diagonal and off-diagonal 
panels show the marginal and joint 
posterior distributions of $d, \bar{M}_b$ and 
$\Delta\alpha_c=\alpha_c-\alpha_c^{\rm injected}$.

This analysis shows that the cloud mass 
and the scalar charge remain measurable, 
to about $28\%$ ($1\%$) and $25\%$ 
($16\%$) at the $95\%$ credible level for 
$\alpha_c=0.10$ ($0.15$), although $\bar{M}_b$ 
and $\alpha_c$ are almost completely degenerate. 
Compared with the results at fixed $\alpha_c$, 
the uncertainties increase by a factor of about 
$120$ ($25$) for $\bar{M}_b$ and $7$ ($4$) for 
$d$. For $M=10^{6}M_\odot$ (not shown), once 
$\alpha_c$ is free neither the cloud mass nor 
the scalar charge of the secondary can be constrained.

%%%%%%%%%%%%%
%%%%%%%%%%%%%

% ====================================================
\section{Conclusions}
\label{sec:conclusions}
% ====================================================

Probing fundamental physics is one of the core
scientific goals of GW astronomy
\cite{LISA:2024hlh,ET:2025xjr}. The success of this
endeavor rests critically on our ability to construct
models accurate enough to capture genuine departures
from the baseline GR description. At the same time,
measuring such departures and correctly interpreting
them depends on an equally precise characterization
of other effects, such as astrophysical environment 
or systematic errors, which could lead to biased 
parameter estimation and false deviations from GR.

Here we have focused on the interplay between two 
different potential imprints of new fundamental 
physics on asymmetric binaries: a scalar charge 
on the secondary, arising from a non-minimal 
coupling between a scalar and gravity, and the 
presence of a boson cloud around the primary, 
which could be due to an ultralight scalar field 
that potentially accounts for Dark Matter. While 
previous studies have shown that these two different 
types of new physics could be degenerate, 
complicating the inference of waveform parameters, 
a fully relativistic study of how their interplay 
affects the binary dynamics and GW emission has, to 
date, been missing. In this paper, we address this 
gap. We develop an \textit{ab initio}, fully 
relativistic framework that treats beyond-GR and 
beyond-vacuum effects simultaneously, rather than 
through the phenomenological models or single-effect 
treatments adopted so far.

We have developed two complementary constructions: a
single-field scenario, where one massive,
non-minimally coupled scalar sources both the
background environment and the secondary's scalar
charge, and a two-field scenario, where an
independent massive environmental field and a
massless charge-sourcing field act separately.
In each case we systematically constructed a
multi-parameter perturbative expansion in the mass
ratio, $\epsilon$, and the amplitude of the scalar 
cloud that surrounds the primary, $\xi$. We have 
derived the full hierarchy of scalar- and
Einstein-sector master equations up to the leading,
adiabatic order in $\epsilon$.
The two constructions are structurally identical 
to second order in $\xi$. The charge and multipole 
moments induced on the secondary by the background 
field, as well as the fields' self-interactions, 
can render the two constructions distinct.

Building on the two-field scenario, we have subsequently 
constructed a numerical pipeline to simulate the evolution 
of EMRIs in which the primary is a non-rotating BH 
surrounded by a monopolar scalar cloud -- a 
tractable proxy for the clouds expected to form 
via superradiant amplification -- and the secondary 
is endowed with a charge $d$ sourced by the 
massless scalar field. In this setup, we have 
computed the dissipative fluxes and included 
the conservative corrections from the 
cloud's own backreaction on the background 
geometry.

We have assessed the combined cloud-and-charge contribution
using several complementary figures of merit,
beginning with the dephasing accumulated over the
inspiral. The scalar-charge dephasing grows
monotonically with $d$, reaching hundreds of cycles
for large mass ratios, whereas the cloud's
dissipative-only dephasing is typically subdominant,
except for large amplitudes or light primaries. We
also found that the cloud's conservative and
dissipative contributions partially cancel, with the
conservative effect \textit{dominating} at small
$\alpha_c$: in this regime, the cloud's extension
places the secondary's orbit in a low-mass, nearly
vacuum region, where the dissipative flux is
suppressed while the conservative correction
persists. For the systems we considered, detecting
the cloud's rich dynamical phenomenology -- such as
resonances or dynamical friction -- requires
$\alpha_c\gtrsim0.1$--$0.2$; below this threshold,
the signature reduces to a nearly constant
energy/frequency shift.

We have further explored detectability across the parameter
space using a Fisher-matrix approach. The presence of
the cloud degrades the measurability of the scalar charge,
especially for heavier primaries, although $d\neq0$
remains detectable provided the primary is
sufficiently light. In general, confidently distinguishing the
cloud  from vacuum requires
$\alpha_c\gtrsim0.1$--$0.15$, depending on mass -- a
constraint further weakened by its correlation with
the charge. In the absence of  charge, neglecting
conservative corrections of the cloud in the recovery
template produces systematic biases, shifting the
recovered cloud mass toward lower values and
sometimes yielding misleadingly tight constraints.
 
Finally, we have investigated how mismodeling the recovery
template can lead to false deviations from GR or
vacuum. We find that in almost all cases studied,
the bias incurred when one effect is mistaken for the
other drives the recovered parameter into an
unphysical region -- the two effects are
therefore unlikely to be mistaken for each other.

Our work opens several avenues for follow-up studies.
On the theoretical side perhaps the most intriguing extension would be studying the multipole moments that the environmental field induces on the secondary and they effect those have on the binary dynamics. This will require developing a matching procedure for the secondary's skeletonized action that accounts for the additional intrinsic lengthscale associated with a non-uniform ambient field.

When it comes to forecasts and parameter estimation, 
we restricted our calculations
to $\mathcal{O}(\xi\epsilon)$ perturbations around a
Schwarzschild BH, further adopting a monopole cloud
as a tractable numerical proxy. Extending the
framework to include $\mathcal{O}(\xi^2\epsilon)$
terms -- as done for the single-effect cloud case by
\cite{Keijzer:2026vul,Li:2026foy} -- incorporating the effect of
rotation \cite{Dyson:2025dlj,Li:2025ffh}, and
considering realistic dipolar cloud distributions all
represent interesting directions for future work. Within
the two-field scenario, these extensions would pave
the way toward a complete and faithful characterization of the
dynamics and the corresponding waveforms.

% ====================================================
\acknowledgments

We are grateful to Jacopo Lestingi for enlightening discussiona and to Luca Nagni for having shared part of his computational resources at the LNGS.
Computational resources were provided 
by CINECA through allocations granted by 
INFN and by the High Performance 
Computing (HPC) Linux Cluster at the INFN 
Laboratori Nazionali del Gran Sasso (LNGS). 
We acknowledge the use of Claude 
(Anthropic; Fable 5.2 and earlier 
models) for implementing and checking 
some of the data-analysis scripts, and 
for proofreading the draft.
A.M. acknowledges support from 
the INFN TEONGRAV initiative. 
TPS acknowledges partial support from the STFC Consolidated Grant nos. ST/V005596/1, ST/X000672/1, UKRI2492. 
This project has received funding from the European Union’s Horizon Europe research and innovation programme under the Marie 
Skłodowska-Curie Staﬀ Exchanges grant 
agreement No. 101299389 (STRONG). 
% ====================================================

\appendix

% ====================================================
\section{Wave Operator Expansion} \label{app:waveopexpansion}
% ====================================================

By expanding the metric via Equation~\eqref{eq: g Expansion},
the wave operator acting on the scalar 
field $\varphi$ can be written as: 
\begin{gather}
    \Box_\text{g} \varphi = \Box^{(0,0)}\varphi +  \epsilon \Box^{(0,1)}\varphi  + \xi^2 \Box^{(2,0)}\varphi + \cdots\ , \label{eq: Wave Op Exp}
\end{gather}
where the term linear in $\xi$ is absent, 
since the metric's own perturbative 
expansion begins at quadratic order in $\xi$.
The first order expansion can be found,
\begin{align}
    \Box_{(0,1)}\varphi &= (g^{ab}\nabla_a)^{(0,1)}\partial_b \varphi\nonumber \\
    &= -h^{ab}_{(0,1)} \nabla_a^{(0,0)} \partial_b \varphi - g^{ab}_{(0,0)}\Gamma_{ab}^{\rho \, (0,1)} \partial_\rho \varphi\nonumber\\
    &=-h^{ab}_{(0,1)} \nabla_a^{(0,0)} \partial_b \varphi - \frac{1}{2}g^{ab}_{(0,0)}  g^{\rho\sigma}_{(0,0)} \big[\nabla_a h_{b\sigma}^{(0,1)} \nonumber\\ 
    &\phantom{=}+\nabla_b h_{a\sigma}^{(0,1)} - \nabla_\sigma h_{ab}^{(0,1)} \big] \partial_\rho \varphi\nonumber\\
    &=-h^{ab}_{(0,1)} \nabla_a^{(0,0)} \partial_b \varphi -\left[\nabla_a h^{a\rho}_{(0,1)} - \frac{1}{2}\nabla^{\rho}h_{(0,1)}\right]\partial_\rho \varphi
    \nonumber\\
    &=-h^{ab}_{(0,1)} \nabla_a^{(0,0)} \partial_b \varphi\ ,
\end{align}
where the last equality is given in the 
Lorenz Gauge \(\nabla_a \bar{h}^{ab}_{(n,m)} = \nabla_a\big(h^{ab}_{(n,m)} - \frac{1}{2}g^{ab}_{(0,0)}h_{(n,m)} \big) = 0\) 
and \(h_{(n,m)} = g^{ab}_{(0,0)}h^{(n,m)}_{ab}\) 
for all \(n, m\).

At second order the calculation is identical, and using again the 
Lorenz Gauge we find:
\begin{gather}
    \Box_{(2,0)}\varphi=-h^{ab}_{(2,0)} \nabla_a^{(0,0)} \partial_b \varphi \ .
\end{gather}
This procedure can be iterated to find 
all terms $\Box_{(n,m)}$ in 
the expansion of the wave operator.

% ====================================================
\section{Field Equation Comparison Tables} \label{app:
Comp Table}
% ====================================================

For clarity and ease of comparison, Table \ref{tab:
Comparison Table} shows the sources of the scalar
equations, $\mathcal{S}$, at each perturbative order,
for the single-field and two-field models. In the
single-field case, the source enters the massive
Klein-Gordon equation for $\varphi$,
\begin{equation}
    (\Box - \mu^2) \varphi^{(i,j)} = \mathcal{S}\ .
\end{equation}
In the two-field case, the two fields instead obey,
respectively, a massless wave equation and a massive
Klein-Gordon equation,
\begin{equation}
    \Box \varphi^{(i,j)} = \mathcal{S}\,, \qquad
    (\Box - \mu^2) \psi^{(i,j)} = \mathcal{S}\ .
\end{equation}
Self-interaction terms in the single-field case 
have been removed for better comparison, and the
conjugate, $\psi^*$, sources have also been omitted. 
As a result, in the single field case we can make 
the simplification \(\varphi^{(2,0)} = 0\) as its 
field equation is identical to the lower order \(\mathcal{O}(\xi)\).

Table \ref{tab: EE Comparison Table} provides the
equivalent comparison for the Einstein field
equations.

\begin{table*}[t]
    \centering
    \caption{Comparison of the sources 
    entering the scalar field equations of motion at
    each perturbative order, for the single-field
    ($\varphi$, governed by a massive Klein-Gordon
    equation) and two-field ($\varphi$, massless wave
    equation; $\psi$, massive Klein-Gordon equation)
    scenarios. Self-interaction terms in the single-field case 
    and the conjugate $\psi^*$ sources have been omitted for
    clarity.}
    \label{tab: Comparison Table}
    \renewcommand{\arraystretch}{1.5}
    \setlength{\tabcolsep}{6pt}
    \begin{tabular}{c|l|l}
        \hline
        \hline
        Order & Single Field & Two Field \\
        \hline
        &&
        \\[-3.5ex]
        \(\mathcal{O}(\xi)\)
        &
        \(\begin{aligned}
            0
        \end{aligned}
        \)
        &
        \(
        \begin{aligned}
            \varphi :& \quad 0\\
            \psi :& \quad 0
        \end{aligned}
        \)
        \\ [2ex]
        \hline
        &&
        \\[-3ex]
        \(\mathcal{O}(\epsilon)\)
        &
        \(
        \begin{aligned}
             m_{[1]}
            \int
            \frac{\delta^4(x^a-y^a(\tau))}
            {\sqrt{-g}}\,d\tau 
        \end{aligned}
        \)
        &
        \(
        \begin{aligned}
            \varphi :& \quad \kappa m_{[1]}
            \int
            \frac{\delta^4(x^a-y^a(\tau))}
            {\sqrt{-g}}\,d\tau\\
            \psi :& \quad 0
        \end{aligned}
        \)
        \\ [3.5ex]
        \hline
        && \\[-3ex]
        \(\mathcal{O}(\xi\epsilon)\)
        &
        \(
        \begin{aligned}
            &h_{(0,1)}^{ab}
               \nabla_a\nabla_b\varphi^{(1,0)}
            \\
            &+ 2 m_{[2]}
               \int \varphi^{(1,0)}(x^a)
               \frac{\delta^4(x^a-\tilde{y}^a(\tau))}
               {\sqrt{-g}}\,d\tau
        \end{aligned}
        \)
        &
        \(
        \begin{aligned}
            \varphi :& \quad 0\\
            \psi :& \quad h^{ab}_{(0,1)}\nabla_a\nabla_b \psi^{(1,0)} 
        \end{aligned}
        \)
        \\ [6ex]
        \hline
        &&
        \\[-3ex]
        \(\mathcal{O}(\xi^2)\)
        &
        0
        &
        \(
        \begin{aligned}
            \varphi :& \quad 0\\
            \psi :& \quad 0
        \end{aligned}
        \)
        \\ [2ex]
        \hline
        &&
        \\[-2.5ex]
        \(\mathcal{O}(\xi^2\epsilon)\)
        &
        \(\begin{aligned}
            &h^{ab}_{(2,0)}\nabla_a \nabla_b\varphi^{(0,1)} + h^{ab}_{(1,1)}\nabla_a \nabla_b\varphi^{(1,0)} 
            \\
            &+ \int \bigg[ 3 m_{[3]}(\varphi^{(1,0)})^2 + 2 m_{[2]}\varphi^{(2,0)} \bigg] \frac{\delta^4(x-\tilde{y}(\tau))}{\sqrt{-g}} d\tau
        \end{aligned}
        \)
        &
        \(
        \begin{aligned}
            \varphi:& \quad h^{ab}_{(2,0)}\nabla_a \nabla_b\varphi^{(0,1)}\\
            \psi:& 0  
        \end{aligned}
        \)
        \\[4ex]
        \hline
        \hline
    \end{tabular}
\end{table*}

\begin{table*}[t]
    \centering
    \caption{Comparison of the sources 
    entering the Einstein field equations at
    each perturbative order, for the single-field
    ($\varphi$, massive beyond-GR scalar) 
    and two-field ($\varphi$, massless beyond-GR 
    scalar; $\psi$, massive minimally coupled scalar)
    scenarios. Self-interaction terms in the single-field case 
    and the conjugate $\psi^*$ sources have been omitted for
    clarity. We note that \(\mathcal{S}^{(2,1)} \neq \tilde{\mathcal{S}}^{(2,1)}\).}
    \label{tab: EE Comparison Table}
    \renewcommand{\arraystretch}{1.5}
    \setlength{\tabcolsep}{6pt}
    \begin{tabular}{c|l|l}
        \hline
        \hline
        Order & Single Field & Two Field \\
        \hline 
        &&\\[-3ex]
        \(\mathcal{O}(\xi)\) 
        & \(\Glin{h_{cd}^{(1,0)}} = 0 \)
        & \(\Glin{h_{cd}^{(1,0)}} = 0 \)
        \\[1.5ex]
        \hline
        &&\\[-3ex]
        \(\mathcal{O}(\epsilon)\) 
        & \(
        \begin{aligned}
            \Glin{h_{cd}^{(0,1)}} = 8\pi m_p \int\frac{\delta^4(x-y(\tau))}{\sqrt{-\bar{g}}} \dot{y}_a \dot{y}_b d\tau
        \end{aligned} 
        \) 
        &  \(        
        \begin{aligned}
            \Glin{h_{cd}^{(0,1)}} = 8\pi m_p \int\frac{\delta^4(x-y(\tau))}{\sqrt{-\bar{g}}} \dot{y}_a \dot{y}_b d\tau
        \end{aligned}  
        \) 
        \\[1.5ex]
        \hline
        &&\\[-3ex]
        \(\mathcal{O}(\xi^2)\)
        & \(
        \begin{aligned}
            &\Glin{h^{(2,0)}_{cd}}= \kappa \, \bigg\{ \frac{1}{2}\partial_a \varphi^{(1,0)}\partial_b\varphi^{(1,0)} \\
            &\qquad - \frac{1}{4} \bar{g}_{ab} \left[\mu^2 \varphi_{(1,0)}^2 + \bar{g}^{cd} \partial_c\varphi^{(1,0)}\partial_d\varphi^{(1,0)}\right]\bigg\}
        \end{aligned}
        \)
        & \(
        \begin{aligned}
            &\Glin{h^{(2,0)}_{cd}}= \kappa \, \left \{ \partial_{(a}\psi^{(1,0)}\partial_{b)} \psi^*_{(1,0)} \right.\\  & \left .\quad- \frac{1}{2}\bar{g}_{ab}\left[ \partial_c \psi_{(1,0)}\partial^c \psi^*_{(1,0)} +\mu^2 |\psi_{(1,0)}|^2\right] \right\}
        \end{aligned}
        \)
        \\[4.5ex]
        \hline
        &&\\[-3ex]
        \(\mathcal{O}(\xi\epsilon)\)
        & \(
        \begin{aligned}
            & \Glin{h_{cd}^{(1,1)}} = \kappa \, \bigg\{\partial_{(a} \varphi^{(1,0)}\partial_{b)}\varphi^{(0,1)} \\
            & \quad - \frac{1}{2} \bar{g}_{ab} \left[\mu^2 \varphi^{(1,0)}\varphi^{(0,1)} + \bar{g}^{cd} \partial_{c}\varphi^{(1,0)}\partial_{d}\varphi^{(0,1)}\right] \bigg\} \\ 
            & \quad - 8\pi m_{[1]} \int \varphi^{(1,0)}\frac{\delta^4(x-y(\tau))}{\sqrt{-\bar{g}}} \dot{y}_a \dot{y}_b d\tau, 
        \end{aligned}
        \)
        & \(\Glin{h_{cd}^{(1,1)}} = 0\)
        \\[7.5ex]
        \hline
        &&\\[-3ex]
        \(\mathcal{O}(\xi^2\epsilon)\)
        & \(\Glin{h_{cd}^{(2,1)}} = - \Gquad{h_{cd}^{(2,0)}}{h_{cd}^{(0,1)}} + \mathcal{S}^{(2,1)}\)
        & \(\Glin{h_{cd}^{(2,1)}} = - \Gquad{h_{cd}^{(2,0)}}{h_{cd}^{(0,1)}} + \tilde{\mathcal{S}}^{(2,1)}\)
        \\[1.5ex]
        \hline \hline
    \end{tabular}
\end{table*}

% ====================================================
\section{Metric perturbations for a point particle
in the Schwarzschild background}
\label{app:metric}
% ====================================================

The environmental cloud perturbation sourced by the
orbiting particle, discussed in
Sec.~\ref{sec:EMRIdecoupling}, requires as input the
metric perturbation generated by the particle itself.
We summarise here the relevant results for a point
particle in circular equatorial motion around a
Schwarzschild black hole, following the formalism of
\cite{Regge:1957td,Zerilli:1970wzz,Zerilli:1970se,
Martel:2005ir,Sago:2002fe}, restricting to the
ingredients needed for the source term of
Eq.~\eqref{eq:Zpm}.

In a spherically symmetric background, metric
perturbations decompose into axial and polar sectors
under parity, and each mode $(\ell, m)$ is treated
independently. We work throughout in the
Regge--Wheeler gauge \cite{Regge:1957td}, in which
the perturbed metric takes the form
\begin{equation}
h^{(0,1)}_{\mu\nu} =\sum_{\ell m}[
h^{\rm ax, \ell m}_{\mu\nu} + h^{\rm pol,\ell m}_{\mu\nu}]\ ,
\end{equation}
where the axial and polar parts are, respectively,
\begin{equation}
h^{{\rm ax},\ell m}_{\mu\nu} =
\begin{pmatrix}
0 & 0 &
-h^{\ell m}_0 S^{\ell m}_\theta &
h^{\ell m}_0S^{\ell m}_\phi \\
* & 0 &
-h^{\ell m}_1 S^{\ell m}_\theta &
h^{\ell m}_1S^{\ell m}_\phi \\
* & * & 0 & 0 \\
* & * & * & 0
\end{pmatrix}\ ,
\label{eq:haxial}
\end{equation}
and
\begin{equation}
h^{{\rm pol},\ell m}_{\mu\nu} =
\begin{pmatrix}
H^{\ell m}_0  & H^{\ell m}_1 & 0 & 0 \\
* & H^{\ell m}_2 & 0 & 0 \\
* & * & r^2 K^{\ell m} & 0 \\
* & * & * &
r^2\sin^2\theta\, K^{\ell m}
\end{pmatrix}Y^{\ell m}\ ,
\label{eq:hpolar}
\end{equation}
where $S^{\ell m}_\phi=\sin\theta\partial_\theta
Y_{\ell m}(\theta,\phi)$, $S^{\ell
m}_\theta=\partial_\phi Y_{\ell
m}(\theta,\phi)/\sin\theta$, $Y^{\ell m} = Y_{\ell
m}(\theta,\phi)$, asterisks denote symmetric
components, and $(h^{\ell m}_0, h^{\ell m}_1)$ and
$(H^{\ell m}_0, H^{\ell m}_1, H^{\ell m}_2, K^{\ell
m})$ are radial functions depending on $\{\sigma, r,
\ell, m\}$, with $\sigma$ the Fourier-domain
frequency.

% ---------------------------------------------------
\subsection*{Reconstruction for $\ell \geq 2$}
% ---------------------------------------------------

For $\ell\geq 2$, the axial and polar sectors each
reduce to a single gauge-invariant master function,
from which the full metric perturbation can be
reconstructed algebraically. In the axial sector, the
Cunningham--Price--Moncrief function $h^{\rm
RW}_{\ell m}$ is defined from the metric functions as
\cite{Martel:2005ir}
\begin{equation}
h^{\rm RW}_{\ell m} =
-\frac{r}{\lambda}
\left[
i\sigma h^{\ell m}_1 + h'^{\ell m}_0 - \frac{2h^{\ell m}_0}{r}
\right]\ ,
\label{eq:psiRW}
\end{equation}
and satisfies the Regge--Wheeler equation
\eqref{eq:RWZmaster} with source \eqref{eq:SRW}, with
$\lambda = (\ell-1)(\ell+2)/2$, and primes denoting
derivatives with respect to $r$.

In the polar sector, the Zerilli--Moncrief function
$h^{\rm Z}_{\ell m}$ is related to the metric
functions by \cite{Martel:2005ir}
\begin{equation}
h^{\rm Z}_{\ell m} =
\frac{2r}{\ell(\ell+1)}\left[
K^{\ell m} +
\frac{rf}{\lambda r + 3M}
\left(
fH_2^{\ell m} - r K'^{\ell m}
\right)
\right]\ ,
\label{eq:psiZ}
\end{equation}
and satisfies the Zerilli equation \eqref{eq:RWZmaster} with
source \eqref{eq:SZ}. The full set of polar metric
functions $\{H_0, H_1, H_2, K\}$ are needed to
determine the source for the cloud perturbation
$Z_{\ell_j m_j}^{+}$ (see App.~\ref{app:sources}),
and can be reconstructed algebraically from
$\psi^{\rm Z}_{\ell m}$ and its first derivative.
Using the results of \cite{Brito:2023pyl} we have
\begin{widetext}
\begin{align}
H_0^{\ell m} =&\
\left[\frac{(r-2M)\left(9M^3+9\lambda M^2 r
+3\lambda^2 M r^2+\lambda^2(\lambda+1)r^3\right)}
{r^3(3M+\lambda r)^2} - r\sigma^2\right]
h^{\rm Z}_{\ell m}+ \frac{(2M-r)\left[3M^2+\lambda r(3M-r)\right]}
{r^2(3M+\lambda r)}\,h^{{\rm Z}\prime}_{\ell m}
\nonumber\\
&+ \frac{8\pi r^2\left[3M^2+\lambda r(3M-r)\right]}
{(\lambda+1)(3M+\lambda r)^2}\,\tilde{A}^{(0)}_{\ell m}\ ,
\label{eq:H0recon}\\[4pt]
H_1^{\ell m} =&\
\frac{i\sigma\left[3M^2+\lambda r(3M-r)\right]}
{(r-2M)(3M+\lambda r)}\,h^{\rm Z}_{\ell m}
- i\sigma r\,h^{{\rm Z}\prime}_{\ell m}+ \frac{8i\pi r^5\sigma}{(\lambda+1)(r-2M)(3M+\lambda r)}\,
\tilde{A}^{(0)}_{\ell m}\ ,
\label{eq:H1recon}\\[4pt]
H_2^{\ell m} =&\
\left\{\frac{(r-2M)\left[9M^3+9\lambda M^2 r
+3\lambda^2 M r^2+\lambda^2(\lambda+1)r^3\right]}
{(3M+\lambda r)^2} - r^4\sigma^2\right\}
\frac{h^{\rm Z}_{\ell m}}{r(r-2M)^2}
\nonumber\\
&+ \left[1 + M\left(\frac{1}{2M-r}
- \frac{3}{3M+\lambda r}\right)\right]h^{{\rm Z}\prime}_{\ell m}
+ \frac{8\pi r^4\left[3M^2+\lambda r(3M-r)\right]}
{(\lambda+1)(r-2M)^2(3M+\lambda r)^2}\,\tilde{A}^{(0)}_{\ell m}
- \frac{8\sqrt{2}\pi r^3}{\sqrt{\lambda(\lambda+1)}\,(r-2M)}\,
\tilde{F}_{\ell m}\ ,
\label{eq:H2recon}\\[4pt]
K^{\ell m} =&\
\frac{6M^2+3\lambda M r+\lambda(\lambda+1)r^2}
{r^2(3M+\lambda r)}\,h^{\rm Z}_{\ell m}
+ \left(1-\frac{2M}{r}\right)h^{{\rm Z}\prime}_{\ell m}- \frac{8\pi r^3}{(\lambda+1)(3M+\lambda r)}\,
\tilde{A}^{(0)}_{\ell m}\ ,
\label{eq:Krecon}
\end{align}
\end{widetext}
where a prime denotes a derivative with respect to
$r$.

The terms $\tilde{A}^{(0)}_{\ell m}$,
$\tilde{F}_{\ell m}$, $\tilde{Q}^{(0)}_{\ell m}$ are
the Fourier-domain coefficients of the particle
stress-energy tensor decomposed in tensor harmonics,
whose explicit form for circular equatorial orbits is
given in \cite{Martel:2005ir,Sago:2002fe}.

% ====================================================
\subsection{Dipolar perturbations}
\label{app:dipolarmetric}
% ====================================================

The $\ell = 1$ dipolar mode requires separate
treatment, since it is non-radiative and the
master-function formalism above does not apply. Its
solution is nonetheless required as a source for the
environmental cloud perturbation $\psi\pw{1}{1}$ at
order $\mathcal{O}(\xi\epsilon)$, and we summarise
it here for completeness.

The dipolar perturbation has both axial
and polar components. For the monopolar $\ell_i=0$
cloud considered in this work, we only need the polar
contributions. The solution is most conveniently
expressed in the \emph{singular gauge} of Detweiler
and Poisson \cite{Detweiler:2003ci}, in which the
perturbation is supported entirely at $r = r_p$. In
this gauge the non-vanishing metric components are
\begin{equation}
h^{{\rm pol},1m}_{\mu\nu} =
\begin{pmatrix}
0 & H^{1m}_1 & 0 & 0 \\
* & H^{1m}_2  &
\eta^{1m}_1 \partial_\theta  &
\eta^{1m}_1 \partial_\phi\\
* & * & 0 & 0 \\
* & * & * & 0
\end{pmatrix}Y_{1m}\ ,
\label{eq:hpoldip}
\end{equation}
with metric functions \cite{Detweiler:2003ci,
Brito:2023pyl}
\begin{align}
H^{1m}_1 &= i\,Y^*_{1m}(\theta_p,\phi_p)\,
\frac{4\pi r_p^2 E\sigma}{3M}
\,\delta(r-r_p)\,\delta(\sigma - m\Omega_p)\ ,
\label{eq:Hs1}\\
H^{1m}_2 &= Y^*_{1m}(\theta_p,\phi_p)\,
\frac{8\pi r_p^2 E}{3M(r_p-2M)}
\,\delta(r-r_p)\,\delta(\sigma - m\Omega_p)\ ,
\label{eq:Hs2}\\
\eta^{1m}_1 &= Y^*_{1m}(\theta_p,\phi_p)\,
\frac{4\pi r_p^2 E}{3M}
\,\delta(r-r_p)\,\delta(\sigma - m\Omega_p)\ ,
\label{eq:etas1}
\end{align}
where $\theta_p=\pi/2$. The singular gauge is
particularly convenient for computing the source of
the cloud perturbation equation~\eqref{eq:Zpm}, since
the $\ell=1$ polar contribution to ${\cal P}_{\ell_j
m_j}$ in Eq.~\eqref{eq:Plm} then reduces to a
delta-function contribution localised at the
particle. We have verified that the scalar fluxes at
the horizon and at infinity obtained using the
singular gauge for the $\ell=1$ modes agree with
those from the Zerilli gauge\footnote{Expressions for
the $\ell=1$ metric functions in the Regge--Wheeler
gauge are not shown here, and can be found in
Ref.~\cite{Brito:2023pyl}.} to better than $10\%$
accuracy, reaching the sub-percent level for
$\alpha_c\lesssim0.1$.

% ====================================================
\section{Sources of the perturbation equations}
\label{app:sources}
% ====================================================

In this appendix we collect the explicit source terms
for the perturbation equations discussed in
Sec.~\ref{sec:EMRIdecoupling}: the Regge--Wheeler and
Zerilli equations sourced by the particle itself, and
the environmental cloud perturbation sourced by the
coupling between the particle's metric perturbation
and the background cloud profile. Throughout, we
assume a point particle in circular equatorial motion
at orbital radius $r_p$, with orbital frequency
$\Omega_p = \sqrt{M/r_p^3}$.

% ---------------------------------------------------
\subsection*{Regge--Wheeler and Zerilli sources}
% ---------------------------------------------------

The source terms for the axial (Regge--Wheeler) and
polar (Zerilli) master equations follow from
projecting the point-particle stress-energy tensor
onto tensor spherical harmonics
\cite{Martel:2005ir,Sago:2002fe}. For circular
equatorial orbits the sources factorise as $S^{\rm
RW,Z}_{\ell m} = \tilde{S}^{\rm RW,Z}_{\ell m}
\,\delta(\sigma - m\Omega_p)$, with radial parts
\begin{align}
S^{\rm RW}_{\ell m} &=
-\frac{16\pi r\,f}
{\sqrt{\ell(\ell+1)\lambda}}
\left(r\tilde{Q}^{(0)\prime}_{\ell m}
+ \tilde{Q}^{(0)}_{\ell m}\right)\delta(r-r_p)\ ,
\label{eq:SRW}
\end{align}
and
\begin{align}
S^{\rm Z}_{\ell m} &=
\frac{4\pi}{\lambda(\lambda+1)(3M+\lambda r)^2}
\Biggl\{
-2rf(3M+\lambda r)
\nonumber\\
&\times\
\Bigl[
\sqrt{2\lambda(\lambda+1)}\,\tilde{F}_{\ell m}
(3M+\lambda r)- \lambda r^2 \tilde{A}^{(0)\prime}_{\ell m}
\Bigr]\nonumber\\
&- 2\lambda r\,\tilde{A}^{(0)}_{\ell m}
\Bigl[
24M^2 + (7\lambda-9)Mr
+ (\lambda-1)\lambda r^2
\Bigr]
\Biggr\}\ .
\label{eq:SZ}
\end{align}
For circular orbits the sources contain only terms
proportional to $\delta(r-r_p)$ and $\delta'(r-r_p)$,
so the Green's-function integrals in
Eq.~\eqref{eq:greenscircular} can be evaluated
analytically.

% ====================================================
\subsection*{Non-minimally coupled scalar source}
% ====================================================

The source term for the non-minimally coupled scalar
field $\varphi_{\ell m}$ in Eq.~\eqref{eq:varphieq}
is given, for circular orbits, by
\begin{align}
S_{\ell m}^\varphi=-\frac{4\pi d}{r^{3/2}}f\sqrt{r-3M}Y^\star_{\ell m}(\theta_p,0)
\delta(r-r_p)\delta(\sigma-m \Omega_p)\ ,
\end{align}
where $Y_{\ell m}(\theta_p,0)$ are the 
standard spherical harmonics evaluated at the secondary's location.

% ====================================================
\subsection*{Environmental cloud source
$\tilde{S}^+_{\ell_j m_j}$}
% ====================================================

The source for the environmental cloud perturbation
$Z^+_{\ell_j m_j}$ is obtained from
Eq.~\eqref{eq:Zpm} by projecting the Klein--Gordon
source term -- built from the metric perturbation
$h^{(0,1)}_{ab}$ discussed in App.~\ref{app:metric}
and the background cloud profile $R_{00}(r)$ -- onto
scalar spherical harmonics \cite{Brito:2023pyl}. For
a monopole background cloud ($\ell_i = m_i = 0$), the
selection rules set $\ell_j = \ell$ and $m_j = m$,
and the axial metric sector decouples entirely. The
source reduces to
\begin{equation}
\tilde{S}^+_{\ell_j m_j}
= \frac{1}{\sqrt{4\pi}}\,{\cal P}_{\ell_j m_j}\ ,
\label{eq:sourceZ+app}
\end{equation}
where, in the Regge--Wheeler gauge,
\begin{align}
{\cal P}_{\ell_j m_j} =&
H^{\ell_j m_j}_0 \frac{(f-1)f R'_{00}
- r\omega_c R_{00}(\sigma + 2\omega_c)}{2f}
\nonumber\\
&+ iH^{\ell_j m_j}_1 f\bigl[r(\sigma+2\omega_c)R'_{00}
+ 2\omega_c R_{00}\bigr]
\nonumber\\
&- K^{\ell_j m_j}\,R_{00}
\frac{f\,\ell_j(\ell_j+1) + r^2\sigma\omega_c}{r}
- K'^{\ell_j m_j} R'_{00} f^2 r
\nonumber\\
&- H^{\ell_j m_j}_2\,f\bigg[
R_{00}\frac{r^2\omega_c(\sigma+2\omega_c)
- 2f(\ell_j^2+\ell_j+\mu^2 r^2)}{2r}\nonumber\\
&+ \frac{(f-1)f r R'_{00}}{2r}
\bigg]+ \tfrac{1}{2}H'^{\ell_j m_j}_0 R'_{00} f r
\nonumber\\
&
+ i\omega_c H'^{\ell_j m_j}_1 R_{00} f r
+ \tfrac{1}{2}H'^{\ell_j m_j}_2 R'_{00} f^3 r\ ,
\label{eq:Plm}
\end{align}
where $R_{00}(r)$ is the radial profile of the
background monopole cloud, solution of
Eq.~\eqref{eq: Psi 2FE O(e)}, with frequency 
$\omega_c$. The source for $Z^-_{\ell_j m_j}$ 
is obtained from Eq.~\eqref{eq:Plm} by the 
replacements $R_{00} \to R^*_{00}$ and 
$\omega_c \to -\omega_c$.

% ====================================================
\section{Mass profile of a dipolar cloud}
\label{app:dipole}
% ====================================================

In this appendix we compute the mass profile of a
dipolar scalar cloud with $\ell_i=m_i=1$, to assess
whether the picture discussed in
Sec.~\ref{sec:dephasing} for the monopole cloud also
applies to this more realistic configuration.

\begin{figure}[hbpt!]
\centering
\includegraphics[scale=0.56]{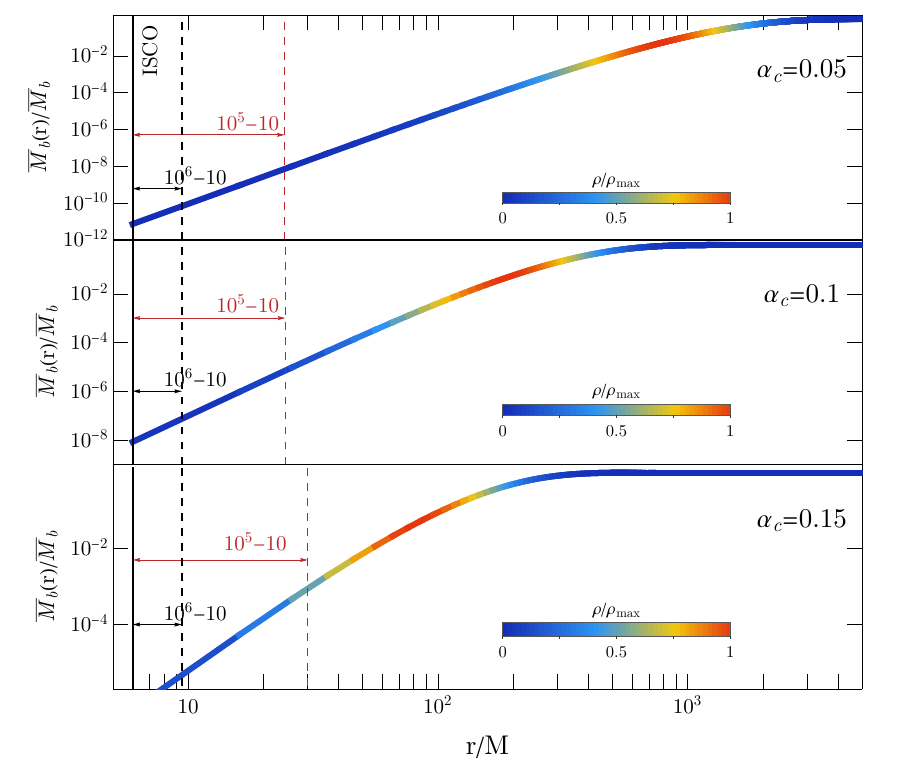}
\caption{
Cumulative cloud mass profile $M_b(r)/M_b$,
normalised to its asymptotic value, as a function of
$r/M$ for a dipolar $\ell_i=m_i=1$ scalar cloud, shown
for three values of the coupling: $\alpha_c = 0.05$
(top panel), $\alpha_c = 0.10$ (middle panel) and
$\alpha_c = 0.15$ (bottom panel). The color gradient
encodes the local cloud density $\rho/\rho_{\rm
max}$, with red (blue) tones corresponding to higher
(lower) values. Vertical lines mark the ISCO
and the initial orbital radii $r_0$ for the
$(10^6$--$10)\,M_\odot$ (dashed black) and
$(10^5$--$10)\,M_\odot$ (dashed red) systems. 
For the sake of simplicity we draw the same initial 
radii shown in Fig.~\ref{fig:mass}, 
obtained from evolutions that include both the 
dissipative and the conservative effects of the $\ell=0$ 
cloud, with the cloud mass fixed to $\bar{M}_b=0.1$.}
\label{fig:massApp}
\end{figure}

Figure~\ref{fig:massApp} shows the cumulative cloud
mass function $\bar{M}_b(r)/\bar{M}_b$, normalised to its
asymptotic value, for three values of the coupling,
$\alpha_c = 0.05$, $0.10$, and $0.15$. The color
gradient encodes the local cloud density
$\rho/\rho_{\rm max}$, and
the vertical lines mark the ISCO and the initial
orbital radii $r_0$ of the $(10^6$--$10)\,M_\odot$
and $(10^5$--$10)\,M_\odot$ systems considered in the
main text.

The $\ell_i=1$ cloud is significantly more extended
than its $\ell_i=0$ counterpart at the same
$\alpha_c$. As a consequence, both EMRI systems
evolve entirely within the low-density inner region of
the cloud across the full range of $\alpha_c$
considered. Even for $\alpha_c=0.15$, the most
compact case shown, the starting radius of the
lighter $(10^5$--$10)\,M_\odot$ system encloses only
$\sim 0.1\%$ of the total cloud mass, while the heavier
system encloses a negligible fraction. This confirms
that the shell-like regime identified in
Sec.~\ref{sec:dephasing} for the monopole cloud is
even more pronounced for the dipolar case, and that
the redshift effect and the suppression of dynamical
friction extend across the entire astrophysically
motivated parameter space for $\ell_i=1$ clouds.

%%%%%%%%%%%%%
%%%%%%%%%%%%%

% ====================================================
\section{Errors on the scalar charge and cloud mass}
\label{app:errors}
% ====================================================

In this appendix we report, in the same figure format
as Sec.~\ref{sec:results}, the statistical
uncertainties and systematic biases on the scalar
charge $d$ and the cloud mass $\bar{M}_b \equiv
M_b/M$ for two additional configurations only briefly
discussed in the main text: $d=0.1$ with
$M_b=0.01\,M$, and $d=0.025$ with $M_b=0.1\,M$.

%%%%%%%%%%%%%
\begin{figure*}[hbpt!]
\centering
\includegraphics[scale=0.55]{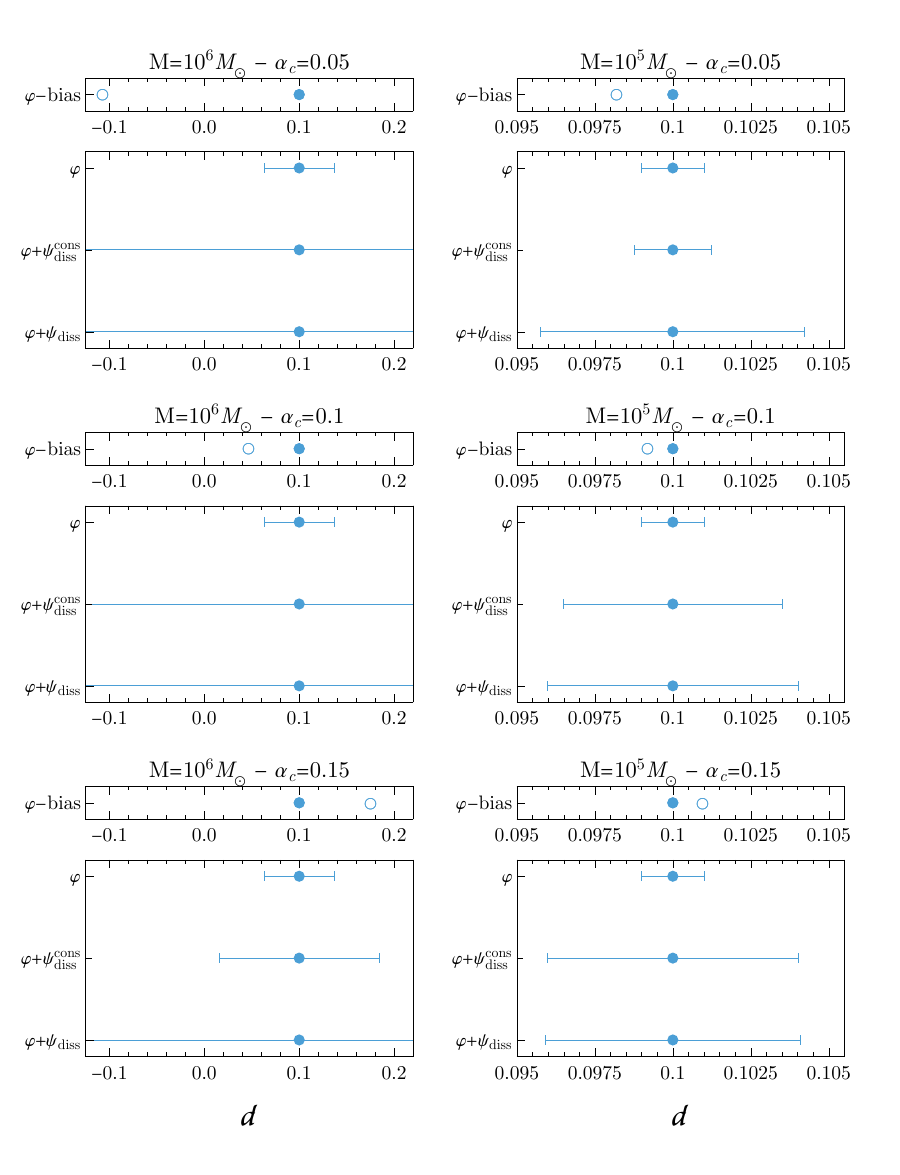}
\includegraphics[scale=0.55]{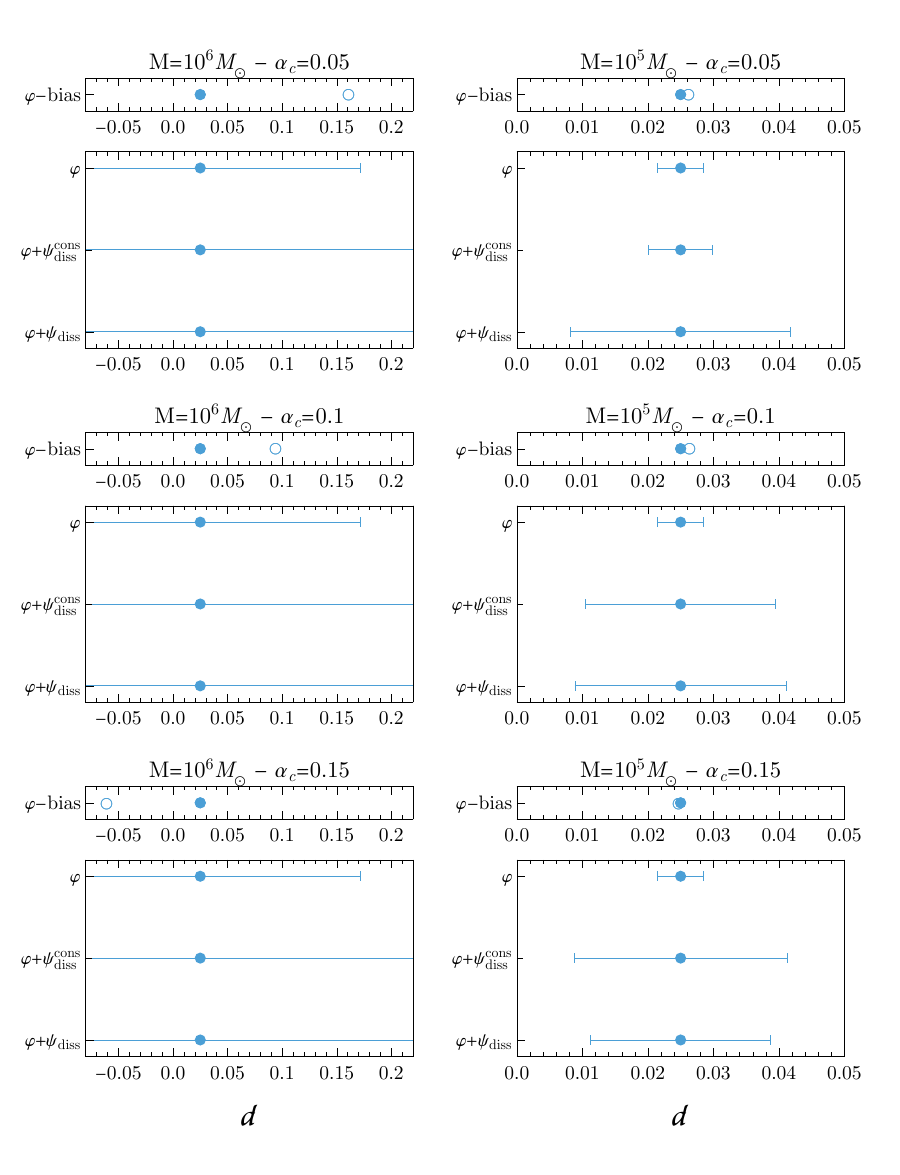}
\caption{
Statistical $95\%$ credible intervals on the
scalar charge $d$ (bottom sub-panels, blue markers)
for the three configurations $\varphi+\psi_{\rm
diss}$, $\varphi+\psi_{\rm diss}^{\rm cons}$, and
$\varphi$ (charge-only recovery, i.e. cloud switched
off), for $(10^6\text{--}10)\,M_\odot$ and
$(10^5\text{--}10)\,M_\odot$ binaries, and for
$\alpha_c = 0.05, 0.10, 0.15$ (rows). The first
two columns show results for $d=0.1$, $M_b=0.01\,M$,
while the last two columns correspond to binaries
with $d=0.025$, $M_b=0.1\,M$. The top strip in each
panel ("$\varphi$-bias") shows the true injected
value of $d$ (filled marker) and the systematic bias
on the recovered $d$ (open circle) induced by
neglecting the environmental cloud, computed via the
Cutler--Vallisneri formalism of
Eq.~\eqref{eq:cvbias}, with the true signal including
both the dissipative and conservative cloud
corrections. All uncertainties are rescaled to a
common signal-to-noise ratio of $\mathrm{SNR}=50$.
}
\label{fig:errorsd2}
\end{figure*}
%%%%%%%%%%%%%

%%%%%%%%%%%%%
\begin{figure*}[hbpt!]
\centering
\includegraphics[scale=0.55]{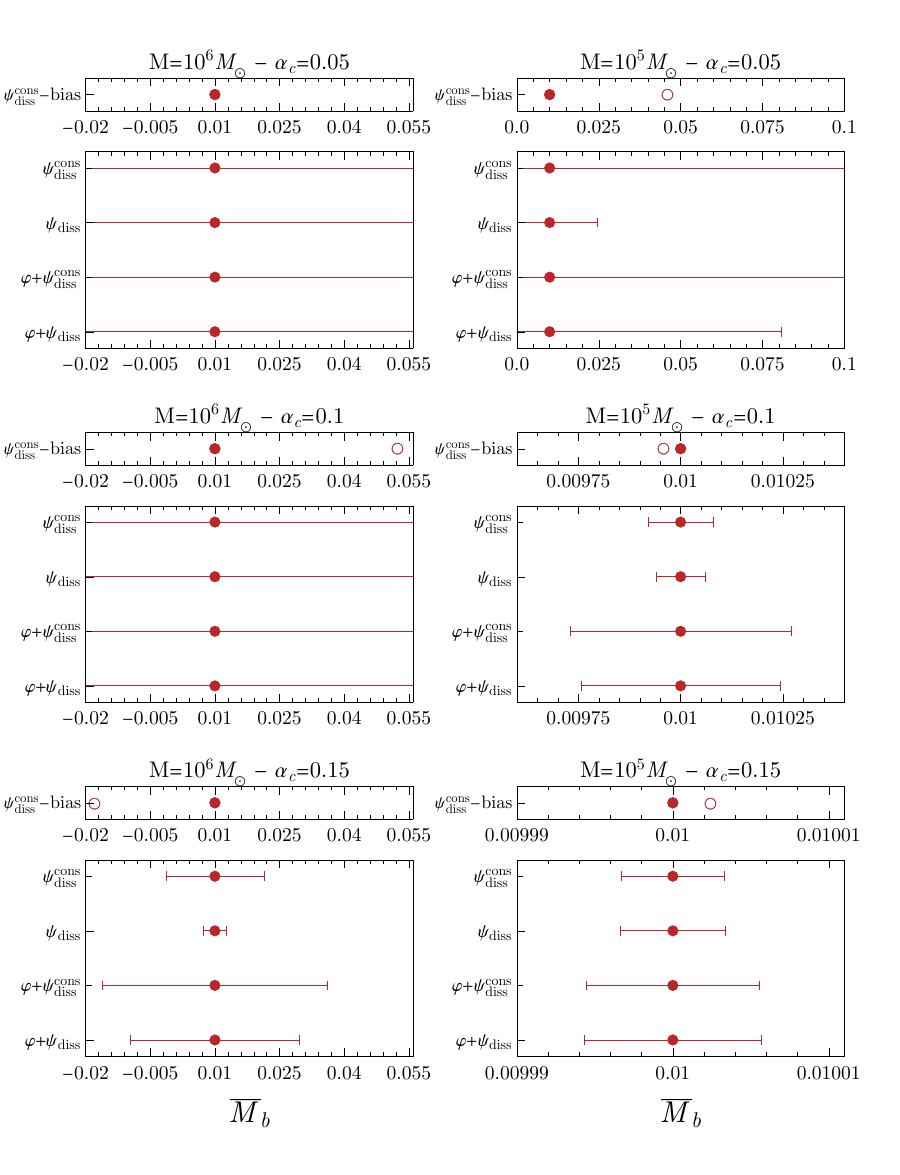}
\includegraphics[scale=0.55]{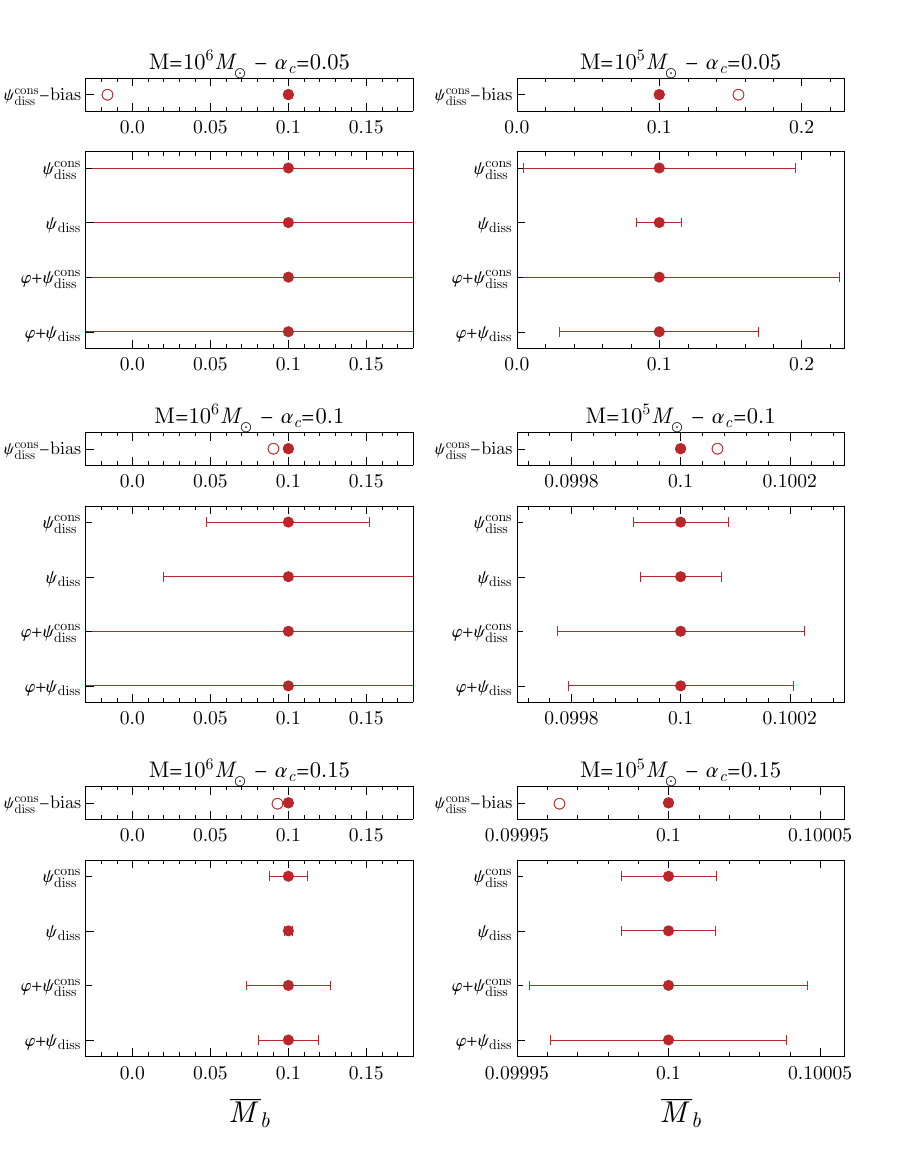}
\caption{
Statistical $95\%$ credible intervals on the
cloud mass $\bar{M}_b = M_b/M$, for the four
configurations $\varphi+\psi_{\rm diss}$,
$\varphi+\psi_{\rm diss}^{\rm cons}$, $\psi_{\rm
diss}$, and $\psi_{\rm diss}^{\rm cons}$ (cloud-only
recovery, i.e. scalar charge switched off), for
$(10^6\text{--}10)\,M_\odot$ and
$(10^5\text{--}10)\,M_\odot$ binaries, and for
$\alpha_c = 0.05, 0.10, 0.15$. The first two columns
show results for $d=0.1$, $M_b=0.01\,M$, while the
last two columns correspond to binaries with
$d=0.025$, $M_b=0.1\,M$. The top strip in each panel
("$\psi_{\rm diss}^{\rm cons}$-bias") shows the true
injected value of $\bar{M}_b$ (filled marker) and the
systematic bias on the recovered $\bar{M}_b$ (open
circle) induced by neglecting the scalar charge,
computed via the Cutler--Vallisneri formalism of
Eq.~\eqref{eq:cvbias}. All uncertainties are rescaled
to a common signal-to-noise ratio of
$\mathrm{SNR}=50$.
}
\label{fig:errorsMb2}
\end{figure*}
%%%%%%%%%%%%%

% ====================================================
\section{Systematic bias using the Cutler-Vallisneri approach}
\label{app:CV}
% ====================================================

In this appendix we provide further details on the
application of the Cutler--Vallisneri
formalism~\cite{Cutler:2007mi} to the systematic-bias
studies discussed in Sec.~\ref{sec:fisher}. We follow
in particular the derivation of
\cite{Kejriwal:2023djc}. Using the terminology of
Ref.~\cite{Kejriwal:2023djc} we consider a waveform
that belongs to the image space of the \textit{true}
signals $h_{\rm true}\in {\cal S}$, and a recovery
waveform $h_{\rm rec}\in {\cal T}$, such that
$h_{\rm true}\notin {\cal T}$. 
We first consider the case ${\cal T}\subset{\cal S}$
describing a neglected effect, in which ${\cal T}$ is the
subspace where the extra parameters take their vanishing
value. This corresponds to the
analyses discussed in
Secs.~\ref{sec:fisher-charge}--\ref{sec:fisher-cloudconsdiss}.

We partition the parameters as
$\boldsymbol{\theta}=\boldsymbol{\theta}_1\cup \boldsymbol{\theta}_2$,
where $\boldsymbol{\theta}_2$ describes some effect
that vanishes for
$\boldsymbol{\theta}_2=\boldsymbol{\theta}_0$. The
true signal is hence
$h_{\rm true}=h(\tilde{\boldsymbol{\theta}}_1,\tilde{\boldsymbol{\theta}}_2)$,
where a tilde identifies the true parameters of the
model, while
$h_{\rm rec}(\boldsymbol{\theta}_1)=h(\boldsymbol{\theta}_1,\boldsymbol{\theta}_2={\boldsymbol{\theta}}_0)$
for
$\tilde{\boldsymbol{\theta}}_2\ne\boldsymbol{\theta}_0$.
The likelihood corresponding to $h_{\rm rec}$ yields
the best-fit parameters
$(\hat{\boldsymbol{\theta}}_1,\boldsymbol{\theta}_0)$,
such that the Fisher matrix on ${\cal T}$ is then a
submatrix of the full matrix on ${\cal S}$ and given
by
$\Gamma_{\boldsymbol{\theta}_1\boldsymbol{\theta}_1}$
evaluated at
$(\hat{\boldsymbol{\theta}}_1,\boldsymbol{\theta}_0)$.

Following \cite{Kejriwal:2023djc}, the bias on the
parameters $\boldsymbol{\theta}_1$ is given
by\footnote{The recovery template is evaluated at
$h_{\rm rec}=h(\hat{\boldsymbol{\theta}}_1,\boldsymbol{\theta}_0)$,
which, at the leading order in the bias is also given
by
$h_{\rm rec}=h(\tilde{\boldsymbol{\theta}}_1,\boldsymbol{\theta}_0)$.}
\begin{equation}
\Delta \boldsymbol{\theta}_1=(\Gamma_{\boldsymbol{\theta}_1\boldsymbol{\theta}_1})^{-1}
\langle \partial_{\boldsymbol{\theta}_1} h_{\rm rec}(\hat{\boldsymbol{\theta}}_1) \vert h_{\rm true}-h_{\rm rec}(\tilde{\boldsymbol{\theta}}_1)\rangle\ .
\label{eq:cvbias1}
\end{equation}
We can now identify how the parameters are
partitioned, specifically, for each of the cases
discussed in Sec.~\ref{sec:fisher}.

For the study of Sec.~\ref{sec:fisher-charge} the
recovery template does not include the contribution
of the primary cloud. In this configuration
$\boldsymbol{\theta}_1=\boldsymbol{\Theta}\cup \Lambda$
where
\begin{equation}
\boldsymbol{\Theta} = \{M,\, m_p,\, d_L,\, \theta_s,\, \phi_s,\, \theta_k,\, \phi_k,\,
p_0,\, \phi_0\}\ ,
\end{equation}
while $\boldsymbol{\theta}_2=\xi^2$ and
$\boldsymbol{\theta}_0=\xi^2=0$. In the complementary
case study discussed in Sec.~\ref{sec:fisher-cloud},
the recovery template neglects the effect of the
secondary charge, such that
$\boldsymbol{\theta}_1=\boldsymbol{\Theta}\cup \xi^2$,
$\boldsymbol{\theta}_2=\Lambda$ and
$\boldsymbol{\theta}_0=\Lambda=0$.

For the analysis of the cloud conservative effects
discussed in Sec.~\ref{sec:fisher-cloudconsdiss}, the
true signal contains both dissipative and conservative
cloud terms (no charge is taken into account). To cast
this in the nested form above, we introduce an auxiliary
amplitude $\kappa$ multiplying the conservative
corrections, with $\kappa=1$ for the full model and
$\kappa=0$ for the dissipative-only template. Then
$\boldsymbol{\theta}_1=\boldsymbol{\Theta}\cup \xi^2$,
$\boldsymbol{\theta}_2=\kappa$, and
$\boldsymbol{\theta}_0=\kappa=0$, with
$\tilde\kappa=1$ for the true signal.

The case discussed in Sec.~\ref{sec:falsedeviations}
is qualitatively different from the three cases
above, since the recovery and true signals belong to
genuinely different model families, rather than one
being a restriction of the other. For this case, we
write
$h_{\rm true}=h_{\cal S}(\tilde{\boldsymbol{\theta}}_1)$ and
$h_{\rm rec}=h_{\cal T}(\boldsymbol{\theta}_2)$,
where $\boldsymbol{\theta}_1$ and
$\boldsymbol{\theta}_2$ denote the full parameter
sets of the true and recovery models, respectively,
distinct from their use in the previous paragraphs.
The two sets generally share a common subset of
parameters (e.g.\ the vacuum-GR ones), differing in
the remaining components: for the cases studied in
Sec.~\ref{sec:falsedeviations}, we either have
$\boldsymbol{\theta}_1=\boldsymbol{\Theta}\cup \Lambda$
and
$\boldsymbol{\theta}_2=\boldsymbol{\Theta}\cup \xi^2$,
or
$\boldsymbol{\theta}_1=\boldsymbol{\Theta}\cup \xi^2$
and
$\boldsymbol{\theta}_2=\boldsymbol{\Theta}\cup \Lambda$.

The likelihood for $h_{\rm rec}$ yields the best fit
parameters $\hat{\boldsymbol{\theta}}_2$, with the
Fisher matrix on ${\cal T}$ determined only in terms
of $\boldsymbol{\theta}_2$.\footnote{Since the scope
of this test is to investigate the possibility of a
false deviation from GR (a non-zero charge $d$) or
from vacuum (a non-zero amplitude $\xi$), the
recovery template, its derivative
$\partial_{\boldsymbol{\theta}_2}h_{\cal T}$, and
hence the Fisher matrix, are all evaluated with the
non-shared component of $\boldsymbol{\theta}_2$
(i.e.\ $\Lambda$ or $\xi^2$, depending on the case)
set to its vanishing value.}
The best-fit parameters then satisfy
\cite{Cutler:2007mi}
\begin{equation}
\langle\partial_{\boldsymbol{\theta}_2} h_{\cal T}(\hat{\boldsymbol{\theta}}_2)
|h_{\rm true}-h_{\cal T}(\hat{\boldsymbol{\theta}}_2)\rangle= 0\ .
\end{equation}
Expanding $\hat{\boldsymbol{\theta}}_2$ around
$\tilde{\boldsymbol{\theta}}_2$, i.e.\ the true values of the shared parameters with 
the non-shared component ($\Lambda$ or $\xi^2$) set to zero, we obtain
\begin{equation}
\Delta \boldsymbol{\theta}_2=(\Gamma_{\boldsymbol{\theta}_2\boldsymbol{\theta}_2})^{-1}
\langle \partial_{\boldsymbol{\theta}_2} h_{\cal T}(\hat{\boldsymbol{\theta}}_2)\vert h_{\rm true}
-h_{\cal T}(\tilde{\boldsymbol{\theta}}_2)\rangle\ .
\label{eq:cvbias2}
\end{equation}

Equations~\eqref{eq:cvbias1} and \eqref{eq:cvbias2} are 
linear estimates, 
valid as long as the bias is small compared with 
the scale over which the waveform and the Fisher 
matrix vary with the parameters. 
Where the inferred bias becomes comparable to, or larger
than, the injected value itself, as occurs in some
configurations at small $\alpha_c$, it should be read as
an indication of the direction and relative size of the
systematic, rather than as a precise estimate of the
recovered value; quantifying it accurately would require
a full likelihood analysis.

% ====================================================
\section{Timescale evolution of the environmental cloud}
\label{app:timescales}
% ====================================================

In this appendix we assess the validity of the 
stationary-cloud approximation, in which the cloud 
frequency $\omega_c$ is taken to be purely real, by 
comparing the timescale over which the cloud evolves, 
$\tau_c=1/|{\rm Im}\,\omega_c|$, with the duration of 
the inspiral. For simplicity, we evaluate the latter using 
the analytic post-Newtonian expression~\cite{Cutler:1994ys,Poisson:1995ef}
\begin{equation}
\frac{t_{\rm GW}}{M}\simeq \frac{5}{256}\frac{\bar{r}_p^4}{\epsilon}\left[1+\frac{743}{252}\frac{1}{\bar{r}_p}
+\left(\frac{266}{15}\chi-\frac{32\pi}{5}\right)\frac{1}{\bar{r}_p^{3/2}}\right]\ ,
\end{equation}
where $\bar{r}_p=r_p/M$, $r_p$ is the Boyer--Lindquist 
radius of the orbit and $\chi$ the dimensionless spin of 
the primary; the frequency of circular 
equatorial orbits in Kerr~\cite{Bardeen:1972fi} has been 
used to express the result in terms of $r_p$.

\begin{figure}[hbpt!]
\centering
\includegraphics[scale=0.45]{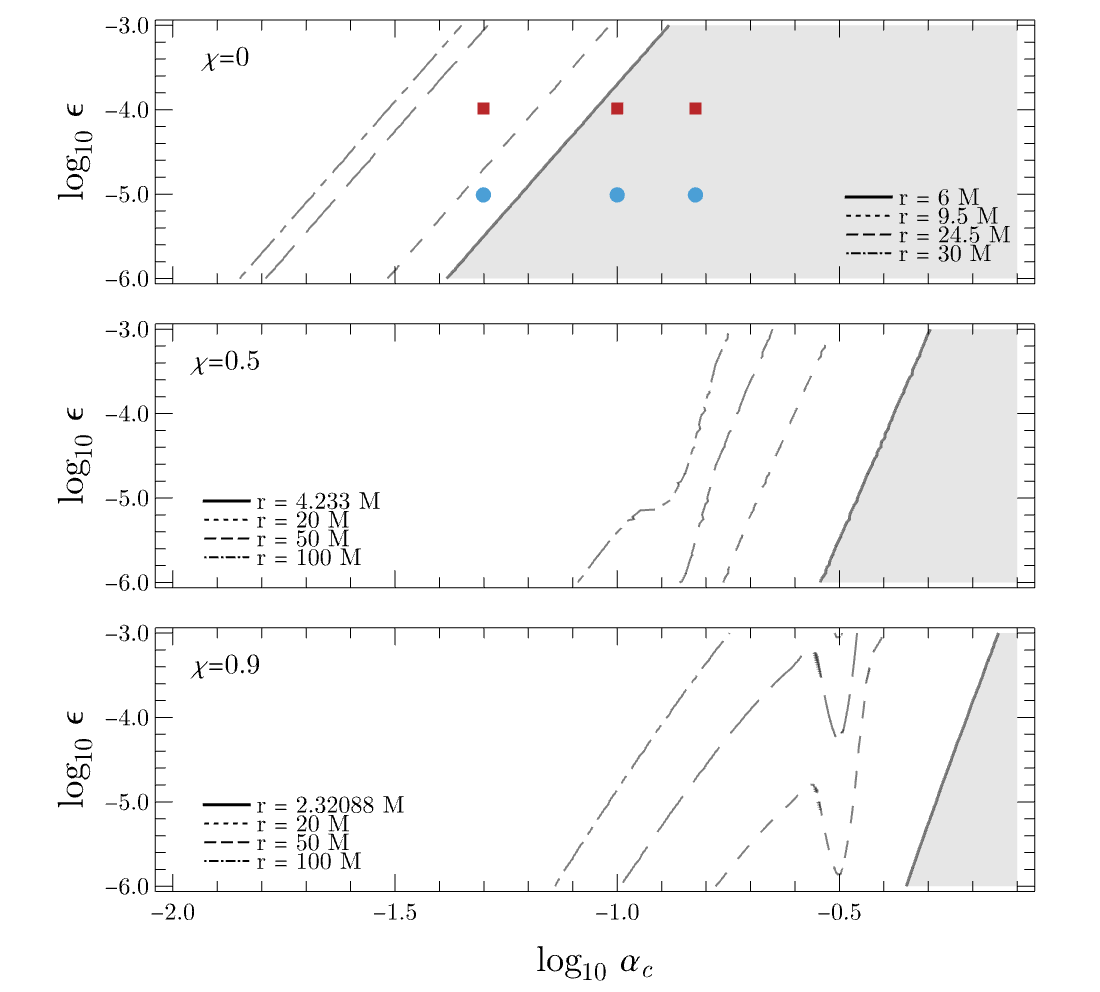}
\caption{Contours of
the critical orbital radius $r_p$ below which the
cloud's instability timescale, set by the inverse of
the imaginary part of the cloud frequency, exceeds
the gravitational-wave inspiral timescale, so that
the cloud can be considered stationary during the orbital 
evolution. We consider three values of the BH spin,
$\chi=(0,0.5,0.9)$, and show in each panel the
corresponding ISCO for prograde orbits. Round 
and square markers in the top panels identify 
binaries with $\epsilon=\{10^{-5},10^{-4}\}$ and 
$\alpha_c=(0.05,0.1,0.15)$ considered in the 
numerical results of Sec.~\ref{sec:fisher}.}
\label{fig:timescale}
\end{figure}

Figure~\ref{fig:timescale} shows contours of the critical 
orbital radius $r_c$ at which the two timescales are equal, 
as a function of the mass ratio $\epsilon$ and of the 
coupling $\alpha_c=\mu M$, for different values of the 
spin $\chi$ of the primary. For $\chi=0$ and $\chi>0$ 
we consider the cloud in the $\ell_i=m_i=0$ and $\ell_i=m_i=1$ 
state, respectively. An inspiral that 
starts at a radius $r_0\leq r_c$ is shorter than $\tau_c$, 
and sees the cloud as effectively stationary throughout the evolution.

The markers in the top panel of Fig.~\ref{fig:timescale} 
correspond to the EMRI configurations considered in 
Sec.~\ref{sec:results}, with $\alpha_c=(0.05,0.1,0.15)$. 
Their initial radii $r_0$ are obtained by evolving 
the binaries for one year until the plunge, including 
both the dissipative and the conservative effects of 
the cloud, with $\bar M_b=0.1$, and a scalar charge 
$d=0.1$. Binaries with masses $(10^6$--$10)\,M_\odot$ 
(blue dots) start from  $r_0\simeq 9.5M$, regardless 
of the coupling. For $\alpha_c=0.05$ this is close 
to the critical radius, $r_c\simeq 9.1M$, and the cloud 
is marginally stationary over the whole inspiral, while 
for $\alpha_c=(0.1,0.15)$ the  critical radius lies inside 
the ISCO and the cloud evolves on a timescale much 
shorter than the inspiral. Binaries with masses 
$(10^5$--$10)\,M_\odot$ (red squares) start from $r_0\simeq(24.4,24.5,30.2)M$, which is larger than the 
critical radius, $r_c\simeq(14.8,6.8,5.7)M$, for 
all configurations.

%%%%%%%%%%%%%
%%%%%%%%%%%%%

\bibliographystyle{apsrev4-2}
\bibliography{biblio}

\begin{thebibliography}{144}%
\makeatletter
\providecommand \@ifxundefined [1]{%
 \@ifx{#1\undefined}
}%
\providecommand \@ifnum [1]{%
 \ifnum #1\expandafter \@firstoftwo
 \else \expandafter \@secondoftwo
 \fi
}%
\providecommand \@ifx [1]{%
 \ifx #1\expandafter \@firstoftwo
 \else \expandafter \@secondoftwo
 \fi
}%
\providecommand \natexlab [1]{#1}%
\providecommand \enquote  [1]{``#1''}%
\providecommand \bibnamefont  [1]{#1}%
\providecommand \bibfnamefont [1]{#1}%
\providecommand \citenamefont [1]{#1}%
\providecommand \href@noop [0]{\@secondoftwo}%
\providecommand \href [0]{\begingroup \@sanitize@url \@href}%
\providecommand \@href[1]{\@@startlink{#1}\@@href}%
\providecommand \@@href[1]{\endgroup#1\@@endlink}%
\providecommand \@sanitize@url [0]{\catcode `\\12\catcode `\$12\catcode
  `\&12\catcode `\#12\catcode `\^12\catcode `\_12\catcode `\%12\relax}%
\providecommand \@@startlink[1]{}%
\providecommand \@@endlink[0]{}%
\providecommand \url  [0]{\begingroup\@sanitize@url \@url }%
\providecommand \@url [1]{\endgroup\@href {#1}{\urlprefix }}%
\providecommand \urlprefix  [0]{URL }%
\providecommand \Eprint [0]{\href }%
\providecommand \doibase [0]{https://doi.org/}%
\providecommand \selectlanguage [0]{\@gobble}%
\providecommand \bibinfo  [0]{\@secondoftwo}%
\providecommand \bibfield  [0]{\@secondoftwo}%
\providecommand \translation [1]{[#1]}%
\providecommand \BibitemOpen [0]{}%
\providecommand \bibitemStop [0]{}%
\providecommand \bibitemNoStop [0]{.\EOS\space}%
\providecommand \EOS [0]{\spacefactor3000\relax}%
\providecommand \BibitemShut  [1]{\csname bibitem#1\endcsname}%
\let\auto@bib@innerbib\@empty
%</preamble>
\bibitem [{\citenamefont {Babak}\ \emph {et~al.}(2017)\citenamefont {Babak},
  \citenamefont {Gair}, \citenamefont {Sesana}, \citenamefont {Barausse},
  \citenamefont {Sopuerta}, \citenamefont {Berry}, \citenamefont {Berti},
  \citenamefont {Amaro-Seoane}, \citenamefont {Petiteau},\ and\ \citenamefont
  {Klein}}]{Babak:2017tow}%
  \BibitemOpen
  \bibfield  {author} {\bibinfo {author} {\bibfnamefont {S.}~\bibnamefont
  {Babak}}, \bibinfo {author} {\bibfnamefont {J.}~\bibnamefont {Gair}},
  \bibinfo {author} {\bibfnamefont {A.}~\bibnamefont {Sesana}}, \bibinfo
  {author} {\bibfnamefont {E.}~\bibnamefont {Barausse}}, \bibinfo {author}
  {\bibfnamefont {C.~F.}\ \bibnamefont {Sopuerta}}, \bibinfo {author}
  {\bibfnamefont {C.~P.~L.}\ \bibnamefont {Berry}}, \bibinfo {author}
  {\bibfnamefont {E.}~\bibnamefont {Berti}}, \bibinfo {author} {\bibfnamefont
  {P.}~\bibnamefont {Amaro-Seoane}}, \bibinfo {author} {\bibfnamefont
  {A.}~\bibnamefont {Petiteau}},\ and\ \bibinfo {author} {\bibfnamefont
  {A.}~\bibnamefont {Klein}},\ }\href
  {https://doi.org/10.1103/PhysRevD.95.103012} {\bibfield  {journal} {\bibinfo
  {journal} {Phys. Rev. D}\ }\textbf {\bibinfo {volume} {95}},\ \bibinfo
  {pages} {103012} (\bibinfo {year} {2017})},\ \Eprint
  {https://arxiv.org/abs/1703.09722} {arXiv:1703.09722 [gr-qc]} \BibitemShut
  {NoStop}%
\bibitem [{\citenamefont {Chapman-Bird}\ \emph {et~al.}(2025)\citenamefont
  {Chapman-Bird} \emph {et~al.}}]{Chapman-Bird:2025xtd}%
  \BibitemOpen
  \bibfield  {author} {\bibinfo {author} {\bibfnamefont {C.~E.~A.}\
  \bibnamefont {Chapman-Bird}} \emph {et~al.},\ }\href
  {https://doi.org/10.1103/scbp-75pf} {\bibfield  {journal} {\bibinfo
  {journal} {Phys. Rev. D}\ }\textbf {\bibinfo {volume} {112}},\ \bibinfo
  {pages} {104023} (\bibinfo {year} {2025})},\ \Eprint
  {https://arxiv.org/abs/2506.09470} {arXiv:2506.09470 [gr-qc]} \BibitemShut
  {NoStop}%
\bibitem [{\citenamefont {Speri}\ \emph
  {et~al.}(2026{\natexlab{a}})\citenamefont {Speri}, \citenamefont {Duque},
  \citenamefont {Barsanti}, \citenamefont {Santini}, \citenamefont {Kejriwal},
  \citenamefont {Burke},\ and\ \citenamefont {Chapman-Bird}}]{Speri:2026ade}%
  \BibitemOpen
  \bibfield  {author} {\bibinfo {author} {\bibfnamefont {L.}~\bibnamefont
  {Speri}}, \bibinfo {author} {\bibfnamefont {F.}~\bibnamefont {Duque}},
  \bibinfo {author} {\bibfnamefont {S.}~\bibnamefont {Barsanti}}, \bibinfo
  {author} {\bibfnamefont {A.}~\bibnamefont {Santini}}, \bibinfo {author}
  {\bibfnamefont {S.}~\bibnamefont {Kejriwal}}, \bibinfo {author}
  {\bibfnamefont {O.}~\bibnamefont {Burke}},\ and\ \bibinfo {author}
  {\bibfnamefont {C.~E.~A.}\ \bibnamefont {Chapman-Bird}},\ }\href
  {https://doi.org/10.1103/k15y-nq5f} {\bibfield  {journal} {\bibinfo
  {journal} {Phys. Rev. D}\ }\textbf {\bibinfo {volume} {114}},\ \bibinfo
  {pages} {064012} (\bibinfo {year} {2026}{\natexlab{a}})},\ \Eprint
  {https://arxiv.org/abs/2603.17072} {arXiv:2603.17072 [astro-ph.IM]}
  \BibitemShut {NoStop}%
\bibitem [{\citenamefont {C{\'a}rdenas-Avenda{\~n}o}\ and\ \citenamefont
  {Sopuerta}(2024)}]{Cardenas-Avendano:2024mqp}%
  \BibitemOpen
  \bibfield  {author} {\bibinfo {author} {\bibfnamefont {A.}~\bibnamefont
  {C{\'a}rdenas-Avenda{\~n}o}}\ and\ \bibinfo {author} {\bibfnamefont {C.~F.}\
  \bibnamefont {Sopuerta}},\ }\bibinfo {title} {{Testing Gravity with
  Extreme-Mass-Ratio Inspirals}}\ (\bibinfo {year} {2024})\ \Eprint
  {https://arxiv.org/abs/2401.08085} {arXiv:2401.08085 [gr-qc]} \BibitemShut
  {NoStop}%
\bibitem [{\citenamefont {Barack}\ \emph {et~al.}(2019)\citenamefont {Barack}
  \emph {et~al.}}]{Barack:2018yly}%
  \BibitemOpen
  \bibfield  {author} {\bibinfo {author} {\bibfnamefont {L.}~\bibnamefont
  {Barack}} \emph {et~al.},\ }\href {https://doi.org/10.1088/1361-6382/ab0587}
  {\bibfield  {journal} {\bibinfo  {journal} {Class. Quant. Grav.}\ }\textbf
  {\bibinfo {volume} {36}},\ \bibinfo {pages} {143001} (\bibinfo {year}
  {2019})},\ \Eprint {https://arxiv.org/abs/1806.05195} {arXiv:1806.05195
  [gr-qc]} \BibitemShut {NoStop}%
\bibitem [{\citenamefont {Barausse}\ \emph {et~al.}(2020)\citenamefont
  {Barausse} \emph {et~al.}}]{Barausse:2020rsu}%
  \BibitemOpen
  \bibfield  {author} {\bibinfo {author} {\bibfnamefont {E.}~\bibnamefont
  {Barausse}} \emph {et~al.},\ }\href
  {https://doi.org/10.1007/s10714-020-02691-1} {\bibfield  {journal} {\bibinfo
  {journal} {Gen. Rel. Grav.}\ }\textbf {\bibinfo {volume} {52}},\ \bibinfo
  {pages} {81} (\bibinfo {year} {2020})},\ \Eprint
  {https://arxiv.org/abs/2001.09793} {arXiv:2001.09793 [gr-qc]} \BibitemShut
  {NoStop}%
\bibitem [{\citenamefont {Barausse}\ \emph {et~al.}(2016)\citenamefont
  {Barausse}, \citenamefont {Yunes},\ and\ \citenamefont
  {Chamberlain}}]{Barausse:2016eii}%
  \BibitemOpen
  \bibfield  {author} {\bibinfo {author} {\bibfnamefont {E.}~\bibnamefont
  {Barausse}}, \bibinfo {author} {\bibfnamefont {N.}~\bibnamefont {Yunes}},\
  and\ \bibinfo {author} {\bibfnamefont {K.}~\bibnamefont {Chamberlain}},\
  }\href {https://doi.org/10.1103/PhysRevLett.116.241104} {\bibfield  {journal}
  {\bibinfo  {journal} {Phys. Rev. Lett.}\ }\textbf {\bibinfo {volume} {116}},\
  \bibinfo {pages} {241104} (\bibinfo {year} {2016})},\ \Eprint
  {https://arxiv.org/abs/1603.04075} {arXiv:1603.04075 [gr-qc]} \BibitemShut
  {NoStop}%
\bibitem [{\citenamefont {Bl{\'a}zquez-Salcedo}\ \emph
  {et~al.}(2016)\citenamefont {Bl{\'a}zquez-Salcedo}, \citenamefont {Macedo},
  \citenamefont {Cardoso}, \citenamefont {Ferrari}, \citenamefont {Gualtieri},
  \citenamefont {Khoo}, \citenamefont {Kunz},\ and\ \citenamefont
  {Pani}}]{Blazquez-Salcedo:2016enn}%
  \BibitemOpen
  \bibfield  {author} {\bibinfo {author} {\bibfnamefont {J.~L.}\ \bibnamefont
  {Bl{\'a}zquez-Salcedo}}, \bibinfo {author} {\bibfnamefont {C.~F.~B.}\
  \bibnamefont {Macedo}}, \bibinfo {author} {\bibfnamefont {V.}~\bibnamefont
  {Cardoso}}, \bibinfo {author} {\bibfnamefont {V.}~\bibnamefont {Ferrari}},
  \bibinfo {author} {\bibfnamefont {L.}~\bibnamefont {Gualtieri}}, \bibinfo
  {author} {\bibfnamefont {F.~S.}\ \bibnamefont {Khoo}}, \bibinfo {author}
  {\bibfnamefont {J.}~\bibnamefont {Kunz}},\ and\ \bibinfo {author}
  {\bibfnamefont {P.}~\bibnamefont {Pani}},\ }\href
  {https://doi.org/10.1103/PhysRevD.94.104024} {\bibfield  {journal} {\bibinfo
  {journal} {Phys. Rev. D}\ }\textbf {\bibinfo {volume} {94}},\ \bibinfo
  {pages} {104024} (\bibinfo {year} {2016})},\ \Eprint
  {https://arxiv.org/abs/1609.01286} {arXiv:1609.01286 [gr-qc]} \BibitemShut
  {NoStop}%
\bibitem [{\citenamefont {Glampedakis}\ and\ \citenamefont
  {Babak}(2006)}]{Glampedakis:2005cf}%
  \BibitemOpen
  \bibfield  {author} {\bibinfo {author} {\bibfnamefont {K.}~\bibnamefont
  {Glampedakis}}\ and\ \bibinfo {author} {\bibfnamefont {S.}~\bibnamefont
  {Babak}},\ }\href {https://doi.org/10.1088/0264-9381/23/12/013} {\bibfield
  {journal} {\bibinfo  {journal} {Class. Quant. Grav.}\ }\textbf {\bibinfo
  {volume} {23}},\ \bibinfo {pages} {4167} (\bibinfo {year} {2006})},\ \Eprint
  {https://arxiv.org/abs/gr-qc/0510057} {arXiv:gr-qc/0510057} \BibitemShut
  {NoStop}%
\bibitem [{\citenamefont {Barack}\ and\ \citenamefont
  {Cutler}(2007)}]{Barack:2006pq}%
  \BibitemOpen
  \bibfield  {author} {\bibinfo {author} {\bibfnamefont {L.}~\bibnamefont
  {Barack}}\ and\ \bibinfo {author} {\bibfnamefont {C.}~\bibnamefont
  {Cutler}},\ }\href {https://doi.org/10.1103/PhysRevD.75.042003} {\bibfield
  {journal} {\bibinfo  {journal} {Phys. Rev. D}\ }\textbf {\bibinfo {volume}
  {75}},\ \bibinfo {pages} {042003} (\bibinfo {year} {2007})},\ \Eprint
  {https://arxiv.org/abs/gr-qc/0612029} {arXiv:gr-qc/0612029} \BibitemShut
  {NoStop}%
\bibitem [{\citenamefont {Cardoso}\ \emph {et~al.}(2018)\citenamefont
  {Cardoso}, \citenamefont {Castro},\ and\ \citenamefont
  {Maselli}}]{Cardoso:2018zhm}%
  \BibitemOpen
  \bibfield  {author} {\bibinfo {author} {\bibfnamefont {V.}~\bibnamefont
  {Cardoso}}, \bibinfo {author} {\bibfnamefont {G.}~\bibnamefont {Castro}},\
  and\ \bibinfo {author} {\bibfnamefont {A.}~\bibnamefont {Maselli}},\ }\href
  {https://doi.org/10.1103/PhysRevLett.121.251103} {\bibfield  {journal}
  {\bibinfo  {journal} {Phys. Rev. Lett.}\ }\textbf {\bibinfo {volume} {121}},\
  \bibinfo {pages} {251103} (\bibinfo {year} {2018})},\ \Eprint
  {https://arxiv.org/abs/1809.00673} {arXiv:1809.00673 [gr-qc]} \BibitemShut
  {NoStop}%
\bibitem [{\citenamefont {Datta}\ \emph {et~al.}(2020)\citenamefont {Datta},
  \citenamefont {Brito}, \citenamefont {Bose}, \citenamefont {Pani},\ and\
  \citenamefont {Hughes}}]{Datta:2019epe}%
  \BibitemOpen
  \bibfield  {author} {\bibinfo {author} {\bibfnamefont {S.}~\bibnamefont
  {Datta}}, \bibinfo {author} {\bibfnamefont {R.}~\bibnamefont {Brito}},
  \bibinfo {author} {\bibfnamefont {S.}~\bibnamefont {Bose}}, \bibinfo {author}
  {\bibfnamefont {P.}~\bibnamefont {Pani}},\ and\ \bibinfo {author}
  {\bibfnamefont {S.~A.}\ \bibnamefont {Hughes}},\ }\href
  {https://doi.org/10.1103/PhysRevD.101.044004} {\bibfield  {journal} {\bibinfo
   {journal} {Phys. Rev. D}\ }\textbf {\bibinfo {volume} {101}},\ \bibinfo
  {pages} {044004} (\bibinfo {year} {2020})},\ \Eprint
  {https://arxiv.org/abs/1910.07841} {arXiv:1910.07841 [gr-qc]} \BibitemShut
  {NoStop}%
\bibitem [{\citenamefont {Pani}\ and\ \citenamefont
  {Maselli}(2019)}]{Pani:2019cyc}%
  \BibitemOpen
  \bibfield  {author} {\bibinfo {author} {\bibfnamefont {P.}~\bibnamefont
  {Pani}}\ and\ \bibinfo {author} {\bibfnamefont {A.}~\bibnamefont {Maselli}},\
  }\href {https://doi.org/10.1142/S0218271819440012} {\bibfield  {journal}
  {\bibinfo  {journal} {Int. J. Mod. Phys. D}\ }\textbf {\bibinfo {volume}
  {28}},\ \bibinfo {pages} {1944001} (\bibinfo {year} {2019})},\ \Eprint
  {https://arxiv.org/abs/1905.03947} {arXiv:1905.03947 [gr-qc]} \BibitemShut
  {NoStop}%
\bibitem [{\citenamefont {Maggio}\ \emph {et~al.}(2021)\citenamefont {Maggio},
  \citenamefont {van~de Meent},\ and\ \citenamefont {Pani}}]{Maggio:2021uge}%
  \BibitemOpen
  \bibfield  {author} {\bibinfo {author} {\bibfnamefont {E.}~\bibnamefont
  {Maggio}}, \bibinfo {author} {\bibfnamefont {M.}~\bibnamefont {van~de
  Meent}},\ and\ \bibinfo {author} {\bibfnamefont {P.}~\bibnamefont {Pani}},\
  }\href {https://doi.org/10.1103/PhysRevD.104.104026} {\bibfield  {journal}
  {\bibinfo  {journal} {Phys. Rev. D}\ }\textbf {\bibinfo {volume} {104}},\
  \bibinfo {pages} {104026} (\bibinfo {year} {2021})},\ \Eprint
  {https://arxiv.org/abs/2106.07195} {arXiv:2106.07195 [gr-qc]} \BibitemShut
  {NoStop}%
\bibitem [{\citenamefont {Destounis}\ \emph {et~al.}(2020)\citenamefont
  {Destounis}, \citenamefont {Suvorov},\ and\ \citenamefont
  {Kokkotas}}]{Destounis:2020kss}%
  \BibitemOpen
  \bibfield  {author} {\bibinfo {author} {\bibfnamefont {K.}~\bibnamefont
  {Destounis}}, \bibinfo {author} {\bibfnamefont {A.~G.}\ \bibnamefont
  {Suvorov}},\ and\ \bibinfo {author} {\bibfnamefont {K.~D.}\ \bibnamefont
  {Kokkotas}},\ }\href {https://doi.org/10.1103/PhysRevD.102.064041} {\bibfield
   {journal} {\bibinfo  {journal} {Phys. Rev. D}\ }\textbf {\bibinfo {volume}
  {102}},\ \bibinfo {pages} {064041} (\bibinfo {year} {2020})},\ \Eprint
  {https://arxiv.org/abs/2009.00028} {arXiv:2009.00028 [gr-qc]} \BibitemShut
  {NoStop}%
\bibitem [{\citenamefont {Piovano}\ \emph {et~al.}(2020)\citenamefont
  {Piovano}, \citenamefont {Maselli},\ and\ \citenamefont
  {Pani}}]{Piovano:2020ooe}%
  \BibitemOpen
  \bibfield  {author} {\bibinfo {author} {\bibfnamefont {G.~A.}\ \bibnamefont
  {Piovano}}, \bibinfo {author} {\bibfnamefont {A.}~\bibnamefont {Maselli}},\
  and\ \bibinfo {author} {\bibfnamefont {P.}~\bibnamefont {Pani}},\ }\href
  {https://doi.org/10.1016/j.physletb.2020.135860} {\bibfield  {journal}
  {\bibinfo  {journal} {Phys. Lett. B}\ }\textbf {\bibinfo {volume} {811}},\
  \bibinfo {pages} {135860} (\bibinfo {year} {2020})},\ \Eprint
  {https://arxiv.org/abs/2003.08448} {arXiv:2003.08448 [gr-qc]} \BibitemShut
  {NoStop}%
\bibitem [{\citenamefont {Sago}\ and\ \citenamefont
  {Tanaka}(2021)}]{Sago:2021iku}%
  \BibitemOpen
  \bibfield  {author} {\bibinfo {author} {\bibfnamefont {N.}~\bibnamefont
  {Sago}}\ and\ \bibinfo {author} {\bibfnamefont {T.}~\bibnamefont {Tanaka}},\
  }\href {https://doi.org/10.1103/PhysRevD.104.064009} {\bibfield  {journal}
  {\bibinfo  {journal} {Phys. Rev. D}\ }\textbf {\bibinfo {volume} {104}},\
  \bibinfo {pages} {064009} (\bibinfo {year} {2021})},\ \Eprint
  {https://arxiv.org/abs/2106.07123} {arXiv:2106.07123 [gr-qc]} \BibitemShut
  {NoStop}%
\bibitem [{\citenamefont {Piovano}\ \emph {et~al.}(2023)\citenamefont
  {Piovano}, \citenamefont {Maselli},\ and\ \citenamefont
  {Pani}}]{Piovano:2022ojl}%
  \BibitemOpen
  \bibfield  {author} {\bibinfo {author} {\bibfnamefont {G.~A.}\ \bibnamefont
  {Piovano}}, \bibinfo {author} {\bibfnamefont {A.}~\bibnamefont {Maselli}},\
  and\ \bibinfo {author} {\bibfnamefont {P.}~\bibnamefont {Pani}},\ }\href
  {https://doi.org/10.1103/PhysRevD.107.024021} {\bibfield  {journal} {\bibinfo
   {journal} {Phys. Rev. D}\ }\textbf {\bibinfo {volume} {107}},\ \bibinfo
  {pages} {024021} (\bibinfo {year} {2023})},\ \Eprint
  {https://arxiv.org/abs/2207.07452} {arXiv:2207.07452 [gr-qc]} \BibitemShut
  {NoStop}%
\bibitem [{\citenamefont {Collodel}\ \emph {et~al.}(2022)\citenamefont
  {Collodel}, \citenamefont {Doneva},\ and\ \citenamefont
  {Yazadjiev}}]{Collodel:2021jwi}%
  \BibitemOpen
  \bibfield  {author} {\bibinfo {author} {\bibfnamefont {L.~G.}\ \bibnamefont
  {Collodel}}, \bibinfo {author} {\bibfnamefont {D.~D.}\ \bibnamefont
  {Doneva}},\ and\ \bibinfo {author} {\bibfnamefont {S.~S.}\ \bibnamefont
  {Yazadjiev}},\ }\href {https://doi.org/10.1103/PhysRevD.105.044036}
  {\bibfield  {journal} {\bibinfo  {journal} {Phys. Rev. D}\ }\textbf {\bibinfo
  {volume} {105}},\ \bibinfo {pages} {044036} (\bibinfo {year} {2022})},\
  \Eprint {https://arxiv.org/abs/2108.11658} {arXiv:2108.11658 [gr-qc]}
  \BibitemShut {NoStop}%
\bibitem [{\citenamefont {Sopuerta}\ and\ \citenamefont
  {Yunes}(2009)}]{Sopuerta:2009iy}%
  \BibitemOpen
  \bibfield  {author} {\bibinfo {author} {\bibfnamefont {C.~F.}\ \bibnamefont
  {Sopuerta}}\ and\ \bibinfo {author} {\bibfnamefont {N.}~\bibnamefont
  {Yunes}},\ }\href {https://doi.org/10.1103/PhysRevD.80.064006} {\bibfield
  {journal} {\bibinfo  {journal} {Phys. Rev. D}\ }\textbf {\bibinfo {volume}
  {80}},\ \bibinfo {pages} {064006} (\bibinfo {year} {2009})},\ \Eprint
  {https://arxiv.org/abs/0904.4501} {arXiv:0904.4501 [gr-qc]} \BibitemShut
  {NoStop}%
\bibitem [{\citenamefont {Fransen}\ and\ \citenamefont
  {Mayerson}(2022)}]{Fransen:2022jtw}%
  \BibitemOpen
  \bibfield  {author} {\bibinfo {author} {\bibfnamefont {K.}~\bibnamefont
  {Fransen}}\ and\ \bibinfo {author} {\bibfnamefont {D.~R.}\ \bibnamefont
  {Mayerson}},\ }\href {https://doi.org/10.1103/PhysRevD.106.064035} {\bibfield
   {journal} {\bibinfo  {journal} {Phys. Rev. D}\ }\textbf {\bibinfo {volume}
  {106}},\ \bibinfo {pages} {064035} (\bibinfo {year} {2022})},\ \Eprint
  {https://arxiv.org/abs/2201.03569} {arXiv:2201.03569 [gr-qc]} \BibitemShut
  {NoStop}%
\bibitem [{\citenamefont {Raposo}\ \emph {et~al.}(2019)\citenamefont {Raposo},
  \citenamefont {Pani},\ and\ \citenamefont {Emparan}}]{Raposo:2018xkf}%
  \BibitemOpen
  \bibfield  {author} {\bibinfo {author} {\bibfnamefont {G.}~\bibnamefont
  {Raposo}}, \bibinfo {author} {\bibfnamefont {P.}~\bibnamefont {Pani}},\ and\
  \bibinfo {author} {\bibfnamefont {R.}~\bibnamefont {Emparan}},\ }\href
  {https://doi.org/10.1103/PhysRevD.99.104050} {\bibfield  {journal} {\bibinfo
  {journal} {Phys. Rev. D}\ }\textbf {\bibinfo {volume} {99}},\ \bibinfo
  {pages} {104050} (\bibinfo {year} {2019})},\ \Eprint
  {https://arxiv.org/abs/1812.07615} {arXiv:1812.07615 [gr-qc]} \BibitemShut
  {NoStop}%
\bibitem [{\citenamefont {Bena}\ and\ \citenamefont
  {Mayerson}(2020)}]{Bena:2020see}%
  \BibitemOpen
  \bibfield  {author} {\bibinfo {author} {\bibfnamefont {I.}~\bibnamefont
  {Bena}}\ and\ \bibinfo {author} {\bibfnamefont {D.~R.}\ \bibnamefont
  {Mayerson}},\ }\href {https://doi.org/10.1103/PhysRevLett.125.221602}
  {\bibfield  {journal} {\bibinfo  {journal} {Phys. Rev. Lett.}\ }\textbf
  {\bibinfo {volume} {125}},\ \bibinfo {pages} {221602} (\bibinfo {year}
  {2020})},\ \Eprint {https://arxiv.org/abs/2006.10750} {arXiv:2006.10750
  [hep-th]} \BibitemShut {NoStop}%
\bibitem [{\citenamefont {Bianchi}\ \emph {et~al.}(2020)\citenamefont
  {Bianchi}, \citenamefont {Consoli}, \citenamefont {Grillo}, \citenamefont
  {Morales}, \citenamefont {Pani},\ and\ \citenamefont
  {Raposo}}]{Bianchi:2020bxa}%
  \BibitemOpen
  \bibfield  {author} {\bibinfo {author} {\bibfnamefont {M.}~\bibnamefont
  {Bianchi}}, \bibinfo {author} {\bibfnamefont {D.}~\bibnamefont {Consoli}},
  \bibinfo {author} {\bibfnamefont {A.}~\bibnamefont {Grillo}}, \bibinfo
  {author} {\bibfnamefont {J.~F.}\ \bibnamefont {Morales}}, \bibinfo {author}
  {\bibfnamefont {P.}~\bibnamefont {Pani}},\ and\ \bibinfo {author}
  {\bibfnamefont {G.}~\bibnamefont {Raposo}},\ }\href
  {https://doi.org/10.1103/PhysRevLett.125.221601} {\bibfield  {journal}
  {\bibinfo  {journal} {Phys. Rev. Lett.}\ }\textbf {\bibinfo {volume} {125}},\
  \bibinfo {pages} {221601} (\bibinfo {year} {2020})},\ \Eprint
  {https://arxiv.org/abs/2007.01743} {arXiv:2007.01743 [hep-th]} \BibitemShut
  {NoStop}%
\bibitem [{\citenamefont {Loutrel}\ \emph {et~al.}(2022)\citenamefont
  {Loutrel}, \citenamefont {Brito}, \citenamefont {Maselli},\ and\
  \citenamefont {Pani}}]{Loutrel:2022ant}%
  \BibitemOpen
  \bibfield  {author} {\bibinfo {author} {\bibfnamefont {N.}~\bibnamefont
  {Loutrel}}, \bibinfo {author} {\bibfnamefont {R.}~\bibnamefont {Brito}},
  \bibinfo {author} {\bibfnamefont {A.}~\bibnamefont {Maselli}},\ and\ \bibinfo
  {author} {\bibfnamefont {P.}~\bibnamefont {Pani}},\ }\href
  {https://doi.org/10.1103/PhysRevD.105.124050} {\bibfield  {journal} {\bibinfo
   {journal} {Phys. Rev. D}\ }\textbf {\bibinfo {volume} {105}},\ \bibinfo
  {pages} {124050} (\bibinfo {year} {2022})},\ \Eprint
  {https://arxiv.org/abs/2203.01725} {arXiv:2203.01725 [gr-qc]} \BibitemShut
  {NoStop}%
\bibitem [{\citenamefont {Datta}\ and\ \citenamefont
  {Bose}(2019)}]{Datta:2019euh}%
  \BibitemOpen
  \bibfield  {author} {\bibinfo {author} {\bibfnamefont {S.}~\bibnamefont
  {Datta}}\ and\ \bibinfo {author} {\bibfnamefont {S.}~\bibnamefont {Bose}},\
  }\href {https://doi.org/10.1103/PhysRevD.99.084001} {\bibfield  {journal}
  {\bibinfo  {journal} {Phys. Rev. D}\ }\textbf {\bibinfo {volume} {99}},\
  \bibinfo {pages} {084001} (\bibinfo {year} {2019})},\ \Eprint
  {https://arxiv.org/abs/1902.01723} {arXiv:1902.01723 [gr-qc]} \BibitemShut
  {NoStop}%
\bibitem [{\citenamefont {Pani}\ \emph {et~al.}(2010)\citenamefont {Pani},
  \citenamefont {Berti}, \citenamefont {Cardoso}, \citenamefont {Chen},\ and\
  \citenamefont {Norte}}]{Pani:2010em}%
  \BibitemOpen
  \bibfield  {author} {\bibinfo {author} {\bibfnamefont {P.}~\bibnamefont
  {Pani}}, \bibinfo {author} {\bibfnamefont {E.}~\bibnamefont {Berti}},
  \bibinfo {author} {\bibfnamefont {V.}~\bibnamefont {Cardoso}}, \bibinfo
  {author} {\bibfnamefont {Y.}~\bibnamefont {Chen}},\ and\ \bibinfo {author}
  {\bibfnamefont {R.}~\bibnamefont {Norte}},\ }\href
  {https://doi.org/10.1103/PhysRevD.81.084011} {\bibfield  {journal} {\bibinfo
  {journal} {Phys. Rev. D}\ }\textbf {\bibinfo {volume} {81}},\ \bibinfo
  {pages} {084011} (\bibinfo {year} {2010})},\ \Eprint
  {https://arxiv.org/abs/1001.3031} {arXiv:1001.3031 [gr-qc]} \BibitemShut
  {NoStop}%
\bibitem [{\citenamefont {Macedo}\ \emph {et~al.}(2013)\citenamefont {Macedo},
  \citenamefont {Pani}, \citenamefont {Cardoso},\ and\ \citenamefont
  {Crispino}}]{Macedo:2013qea}%
  \BibitemOpen
  \bibfield  {author} {\bibinfo {author} {\bibfnamefont {C.~F.~B.}\
  \bibnamefont {Macedo}}, \bibinfo {author} {\bibfnamefont {P.}~\bibnamefont
  {Pani}}, \bibinfo {author} {\bibfnamefont {V.}~\bibnamefont {Cardoso}},\ and\
  \bibinfo {author} {\bibfnamefont {L.~C.~B.}\ \bibnamefont {Crispino}},\
  }\href {https://doi.org/10.1088/0004-637X/774/1/48} {\bibfield  {journal}
  {\bibinfo  {journal} {Astrophys. J.}\ }\textbf {\bibinfo {volume} {774}},\
  \bibinfo {pages} {48} (\bibinfo {year} {2013})},\ \Eprint
  {https://arxiv.org/abs/1302.2646} {arXiv:1302.2646 [gr-qc]} \BibitemShut
  {NoStop}%
\bibitem [{\citenamefont {Destounis}\ \emph
  {et~al.}(2023{\natexlab{a}})\citenamefont {Destounis}, \citenamefont
  {Angeloni}, \citenamefont {Vaglio},\ and\ \citenamefont
  {Pani}}]{Destounis:2023khj}%
  \BibitemOpen
  \bibfield  {author} {\bibinfo {author} {\bibfnamefont {K.}~\bibnamefont
  {Destounis}}, \bibinfo {author} {\bibfnamefont {F.}~\bibnamefont {Angeloni}},
  \bibinfo {author} {\bibfnamefont {M.}~\bibnamefont {Vaglio}},\ and\ \bibinfo
  {author} {\bibfnamefont {P.}~\bibnamefont {Pani}},\ }\href
  {https://doi.org/10.1103/PhysRevD.108.084062} {\bibfield  {journal} {\bibinfo
   {journal} {Phys. Rev. D}\ }\textbf {\bibinfo {volume} {108}},\ \bibinfo
  {pages} {084062} (\bibinfo {year} {2023}{\natexlab{a}})},\ \Eprint
  {https://arxiv.org/abs/2305.05691} {arXiv:2305.05691 [gr-qc]} \BibitemShut
  {NoStop}%
\bibitem [{\citenamefont {Liu}\ and\ \citenamefont
  {Zhang}(2020)}]{Liu:2020ghq}%
  \BibitemOpen
  \bibfield  {author} {\bibinfo {author} {\bibfnamefont {M.}~\bibnamefont
  {Liu}}\ and\ \bibinfo {author} {\bibfnamefont {J.-d.}\ \bibnamefont
  {Zhang}},\ }\href@noop {} {\  (\bibinfo {year} {2020})},\ \Eprint
  {https://arxiv.org/abs/2008.11396} {arXiv:2008.11396 [gr-qc]} \BibitemShut
  {NoStop}%
\bibitem [{\citenamefont {Burke}\ \emph {et~al.}(2020)\citenamefont {Burke},
  \citenamefont {Gair}, \citenamefont {Sim{\'o}n},\ and\ \citenamefont
  {Edwards}}]{Burke:2020vvk}%
  \BibitemOpen
  \bibfield  {author} {\bibinfo {author} {\bibfnamefont {O.}~\bibnamefont
  {Burke}}, \bibinfo {author} {\bibfnamefont {J.~R.}\ \bibnamefont {Gair}},
  \bibinfo {author} {\bibfnamefont {J.}~\bibnamefont {Sim{\'o}n}},\ and\
  \bibinfo {author} {\bibfnamefont {M.~C.}\ \bibnamefont {Edwards}},\ }\href
  {https://doi.org/10.1103/PhysRevD.102.124054} {\bibfield  {journal} {\bibinfo
   {journal} {Phys. Rev. D}\ }\textbf {\bibinfo {volume} {102}},\ \bibinfo
  {pages} {124054} (\bibinfo {year} {2020})},\ \Eprint
  {https://arxiv.org/abs/2010.05932} {arXiv:2010.05932 [gr-qc]} \BibitemShut
  {NoStop}%
\bibitem [{\citenamefont {Rahman}\ and\ \citenamefont
  {Bhattacharyya}(2023)}]{Rahman:2021eay}%
  \BibitemOpen
  \bibfield  {author} {\bibinfo {author} {\bibfnamefont {M.}~\bibnamefont
  {Rahman}}\ and\ \bibinfo {author} {\bibfnamefont {A.}~\bibnamefont
  {Bhattacharyya}},\ }\href {https://doi.org/10.1103/PhysRevD.107.024006}
  {\bibfield  {journal} {\bibinfo  {journal} {Phys. Rev. D}\ }\textbf {\bibinfo
  {volume} {107}},\ \bibinfo {pages} {024006} (\bibinfo {year} {2023})},\
  \Eprint {https://arxiv.org/abs/2112.13869} {arXiv:2112.13869 [gr-qc]}
  \BibitemShut {NoStop}%
\bibitem [{\citenamefont {Miller}(2025)}]{Miller:2024rca}%
  \BibitemOpen
  \bibfield  {author} {\bibinfo {author} {\bibfnamefont {A.~L.}\ \bibnamefont
  {Miller}},\ }\bibinfo {title} {{Gravitational Waves from~Sub-Solar Mass
  Primordial Black Holes}}\ (\bibinfo {year} {2025})\ \Eprint
  {https://arxiv.org/abs/2404.11601} {arXiv:2404.11601 [gr-qc]} \BibitemShut
  {NoStop}%
\bibitem [{\citenamefont {Zi}(2024)}]{Zi:2024dpi}%
  \BibitemOpen
  \bibfield  {author} {\bibinfo {author} {\bibfnamefont {T.}~\bibnamefont
  {Zi}},\ }\href {https://doi.org/10.1016/j.physletb.2024.138538} {\bibfield
  {journal} {\bibinfo  {journal} {Phys. Lett. B}\ }\textbf {\bibinfo {volume}
  {850}},\ \bibinfo {pages} {138538} (\bibinfo {year} {2024})}\BibitemShut
  {NoStop}%
\bibitem [{\citenamefont {Zi}\ and\ \citenamefont {Li}(2024)}]{Zi:2023qfk}%
  \BibitemOpen
  \bibfield  {author} {\bibinfo {author} {\bibfnamefont {T.}~\bibnamefont
  {Zi}}\ and\ \bibinfo {author} {\bibfnamefont {P.-C.}\ \bibnamefont {Li}},\
  }\href {https://doi.org/10.1103/PhysRevD.109.064089} {\bibfield  {journal}
  {\bibinfo  {journal} {Phys. Rev. D}\ }\textbf {\bibinfo {volume} {109}},\
  \bibinfo {pages} {064089} (\bibinfo {year} {2024})},\ \Eprint
  {https://arxiv.org/abs/2311.07279} {arXiv:2311.07279 [gr-qc]} \BibitemShut
  {NoStop}%
\bibitem [{\citenamefont {Chua}\ \emph {et~al.}(2018)\citenamefont {Chua},
  \citenamefont {Hee}, \citenamefont {Handley}, \citenamefont {Higson},
  \citenamefont {Moore}, \citenamefont {Gair}, \citenamefont {Hobson},\ and\
  \citenamefont {Lasenby}}]{Chua:2018yng}%
  \BibitemOpen
  \bibfield  {author} {\bibinfo {author} {\bibfnamefont {A.~J.~K.}\
  \bibnamefont {Chua}}, \bibinfo {author} {\bibfnamefont {S.}~\bibnamefont
  {Hee}}, \bibinfo {author} {\bibfnamefont {W.~J.}\ \bibnamefont {Handley}},
  \bibinfo {author} {\bibfnamefont {E.}~\bibnamefont {Higson}}, \bibinfo
  {author} {\bibfnamefont {C.~J.}\ \bibnamefont {Moore}}, \bibinfo {author}
  {\bibfnamefont {J.~R.}\ \bibnamefont {Gair}}, \bibinfo {author}
  {\bibfnamefont {M.~P.}\ \bibnamefont {Hobson}},\ and\ \bibinfo {author}
  {\bibfnamefont {A.~N.}\ \bibnamefont {Lasenby}},\ }\href
  {https://doi.org/10.1093/mnras/sty1079} {\bibfield  {journal} {\bibinfo
  {journal} {Mon. Not. Roy. Astron. Soc.}\ }\textbf {\bibinfo {volume} {478}},\
  \bibinfo {pages} {28} (\bibinfo {year} {2018})},\ \Eprint
  {https://arxiv.org/abs/1803.10210} {arXiv:1803.10210 [gr-qc]} \BibitemShut
  {NoStop}%
\bibitem [{\citenamefont {Gair}\ and\ \citenamefont
  {Yunes}(2011)}]{Gair:2011ym}%
  \BibitemOpen
  \bibfield  {author} {\bibinfo {author} {\bibfnamefont {J.}~\bibnamefont
  {Gair}}\ and\ \bibinfo {author} {\bibfnamefont {N.}~\bibnamefont {Yunes}},\
  }\href {https://doi.org/10.1103/PhysRevD.84.064016} {\bibfield  {journal}
  {\bibinfo  {journal} {Phys. Rev. D}\ }\textbf {\bibinfo {volume} {84}},\
  \bibinfo {pages} {064016} (\bibinfo {year} {2011})},\ \Eprint
  {https://arxiv.org/abs/1106.6313} {arXiv:1106.6313 [gr-qc]} \BibitemShut
  {NoStop}%
\bibitem [{\citenamefont {Cardoso}\ \emph {et~al.}(2011)\citenamefont
  {Cardoso}, \citenamefont {Chakrabarti}, \citenamefont {Pani}, \citenamefont
  {Berti},\ and\ \citenamefont {Gualtieri}}]{Cardoso:2011xi}%
  \BibitemOpen
  \bibfield  {author} {\bibinfo {author} {\bibfnamefont {V.}~\bibnamefont
  {Cardoso}}, \bibinfo {author} {\bibfnamefont {S.}~\bibnamefont
  {Chakrabarti}}, \bibinfo {author} {\bibfnamefont {P.}~\bibnamefont {Pani}},
  \bibinfo {author} {\bibfnamefont {E.}~\bibnamefont {Berti}},\ and\ \bibinfo
  {author} {\bibfnamefont {L.}~\bibnamefont {Gualtieri}},\ }\href
  {https://doi.org/10.1103/PhysRevLett.107.241101} {\bibfield  {journal}
  {\bibinfo  {journal} {Phys. Rev. Lett.}\ }\textbf {\bibinfo {volume} {107}},\
  \bibinfo {pages} {241101} (\bibinfo {year} {2011})},\ \Eprint
  {https://arxiv.org/abs/1109.6021} {arXiv:1109.6021 [gr-qc]} \BibitemShut
  {NoStop}%
\bibitem [{\citenamefont {Yunes}\ \emph {et~al.}(2012)\citenamefont {Yunes},
  \citenamefont {Pani},\ and\ \citenamefont {Cardoso}}]{Yunes:2011aa}%
  \BibitemOpen
  \bibfield  {author} {\bibinfo {author} {\bibfnamefont {N.}~\bibnamefont
  {Yunes}}, \bibinfo {author} {\bibfnamefont {P.}~\bibnamefont {Pani}},\ and\
  \bibinfo {author} {\bibfnamefont {V.}~\bibnamefont {Cardoso}},\ }\href
  {https://doi.org/10.1103/PhysRevD.85.102003} {\bibfield  {journal} {\bibinfo
  {journal} {Phys. Rev. D}\ }\textbf {\bibinfo {volume} {85}},\ \bibinfo
  {pages} {102003} (\bibinfo {year} {2012})},\ \Eprint
  {https://arxiv.org/abs/1112.3351} {arXiv:1112.3351 [gr-qc]} \BibitemShut
  {NoStop}%
\bibitem [{\citenamefont {Pani}\ \emph {et~al.}(2011)\citenamefont {Pani},
  \citenamefont {Cardoso},\ and\ \citenamefont {Gualtieri}}]{Pani:2011xj}%
  \BibitemOpen
  \bibfield  {author} {\bibinfo {author} {\bibfnamefont {P.}~\bibnamefont
  {Pani}}, \bibinfo {author} {\bibfnamefont {V.}~\bibnamefont {Cardoso}},\ and\
  \bibinfo {author} {\bibfnamefont {L.}~\bibnamefont {Gualtieri}},\ }\href
  {https://doi.org/10.1103/PhysRevD.83.104048} {\bibfield  {journal} {\bibinfo
  {journal} {Phys. Rev. D}\ }\textbf {\bibinfo {volume} {83}},\ \bibinfo
  {pages} {104048} (\bibinfo {year} {2011})},\ \Eprint
  {https://arxiv.org/abs/1104.1183} {arXiv:1104.1183 [gr-qc]} \BibitemShut
  {NoStop}%
\bibitem [{\citenamefont {Canizares}\ \emph {et~al.}(2012)\citenamefont
  {Canizares}, \citenamefont {Gair},\ and\ \citenamefont
  {Sopuerta}}]{Canizares:2012is}%
  \BibitemOpen
  \bibfield  {author} {\bibinfo {author} {\bibfnamefont {P.}~\bibnamefont
  {Canizares}}, \bibinfo {author} {\bibfnamefont {J.~R.}\ \bibnamefont
  {Gair}},\ and\ \bibinfo {author} {\bibfnamefont {C.~F.}\ \bibnamefont
  {Sopuerta}},\ }\href {https://doi.org/10.1103/PhysRevD.86.044010} {\bibfield
  {journal} {\bibinfo  {journal} {Phys. Rev. D}\ }\textbf {\bibinfo {volume}
  {86}},\ \bibinfo {pages} {044010} (\bibinfo {year} {2012})},\ \Eprint
  {https://arxiv.org/abs/1205.1253} {arXiv:1205.1253 [gr-qc]} \BibitemShut
  {NoStop}%
\bibitem [{\citenamefont {Maselli}\ \emph {et~al.}(2020)\citenamefont
  {Maselli}, \citenamefont {Franchini}, \citenamefont {Gualtieri},\ and\
  \citenamefont {Sotiriou}}]{Maselli:2020zgv}%
  \BibitemOpen
  \bibfield  {author} {\bibinfo {author} {\bibfnamefont {A.}~\bibnamefont
  {Maselli}}, \bibinfo {author} {\bibfnamefont {N.}~\bibnamefont {Franchini}},
  \bibinfo {author} {\bibfnamefont {L.}~\bibnamefont {Gualtieri}},\ and\
  \bibinfo {author} {\bibfnamefont {T.~P.}\ \bibnamefont {Sotiriou}},\ }\href
  {https://doi.org/10.1103/PhysRevLett.125.141101} {\bibfield  {journal}
  {\bibinfo  {journal} {Phys. Rev. Lett.}\ }\textbf {\bibinfo {volume} {125}},\
  \bibinfo {pages} {141101} (\bibinfo {year} {2020})},\ \Eprint
  {https://arxiv.org/abs/2004.11895} {arXiv:2004.11895 [gr-qc]} \BibitemShut
  {NoStop}%
\bibitem [{\citenamefont {Barsanti}\ \emph {et~al.}(2022)\citenamefont
  {Barsanti}, \citenamefont {Franchini}, \citenamefont {Gualtieri},
  \citenamefont {Maselli},\ and\ \citenamefont {Sotiriou}}]{Barsanti:2022ana}%
  \BibitemOpen
  \bibfield  {author} {\bibinfo {author} {\bibfnamefont {S.}~\bibnamefont
  {Barsanti}}, \bibinfo {author} {\bibfnamefont {N.}~\bibnamefont {Franchini}},
  \bibinfo {author} {\bibfnamefont {L.}~\bibnamefont {Gualtieri}}, \bibinfo
  {author} {\bibfnamefont {A.}~\bibnamefont {Maselli}},\ and\ \bibinfo {author}
  {\bibfnamefont {T.~P.}\ \bibnamefont {Sotiriou}},\ }\href
  {https://doi.org/10.1103/PhysRevD.106.044029} {\bibfield  {journal} {\bibinfo
   {journal} {Phys. Rev. D}\ }\textbf {\bibinfo {volume} {106}},\ \bibinfo
  {pages} {044029} (\bibinfo {year} {2022})},\ \Eprint
  {https://arxiv.org/abs/2203.05003} {arXiv:2203.05003 [gr-qc]} \BibitemShut
  {NoStop}%
\bibitem [{\citenamefont {Maselli}\ \emph {et~al.}(2022)\citenamefont
  {Maselli}, \citenamefont {Franchini}, \citenamefont {Gualtieri},
  \citenamefont {Sotiriou}, \citenamefont {Barsanti},\ and\ \citenamefont
  {Pani}}]{Maselli:2021men}%
  \BibitemOpen
  \bibfield  {author} {\bibinfo {author} {\bibfnamefont {A.}~\bibnamefont
  {Maselli}}, \bibinfo {author} {\bibfnamefont {N.}~\bibnamefont {Franchini}},
  \bibinfo {author} {\bibfnamefont {L.}~\bibnamefont {Gualtieri}}, \bibinfo
  {author} {\bibfnamefont {T.~P.}\ \bibnamefont {Sotiriou}}, \bibinfo {author}
  {\bibfnamefont {S.}~\bibnamefont {Barsanti}},\ and\ \bibinfo {author}
  {\bibfnamefont {P.}~\bibnamefont {Pani}},\ }\href
  {https://doi.org/10.1038/s41550-021-01589-5} {\bibfield  {journal} {\bibinfo
  {journal} {Nature Astron.}\ }\textbf {\bibinfo {volume} {6}},\ \bibinfo
  {pages} {464} (\bibinfo {year} {2022})},\ \Eprint
  {https://arxiv.org/abs/2106.11325} {arXiv:2106.11325 [gr-qc]} \BibitemShut
  {NoStop}%
\bibitem [{\citenamefont {Della~Rocca}\ \emph {et~al.}(2024)\citenamefont
  {Della~Rocca}, \citenamefont {Barsanti}, \citenamefont {Gualtieri},\ and\
  \citenamefont {Maselli}}]{DellaRocca:2024pnm}%
  \BibitemOpen
  \bibfield  {author} {\bibinfo {author} {\bibfnamefont {M.}~\bibnamefont
  {Della~Rocca}}, \bibinfo {author} {\bibfnamefont {S.}~\bibnamefont
  {Barsanti}}, \bibinfo {author} {\bibfnamefont {L.}~\bibnamefont
  {Gualtieri}},\ and\ \bibinfo {author} {\bibfnamefont {A.}~\bibnamefont
  {Maselli}},\ }\href {https://doi.org/10.1103/PhysRevD.109.104079} {\bibfield
  {journal} {\bibinfo  {journal} {Phys. Rev. D}\ }\textbf {\bibinfo {volume}
  {109}},\ \bibinfo {pages} {104079} (\bibinfo {year} {2024})},\ \Eprint
  {https://arxiv.org/abs/2401.09542} {arXiv:2401.09542 [gr-qc]} \BibitemShut
  {NoStop}%
\bibitem [{\citenamefont {Barsanti}\ \emph {et~al.}(2023)\citenamefont
  {Barsanti}, \citenamefont {Maselli}, \citenamefont {Sotiriou},\ and\
  \citenamefont {Gualtieri}}]{Barsanti:2022vvl}%
  \BibitemOpen
  \bibfield  {author} {\bibinfo {author} {\bibfnamefont {S.}~\bibnamefont
  {Barsanti}}, \bibinfo {author} {\bibfnamefont {A.}~\bibnamefont {Maselli}},
  \bibinfo {author} {\bibfnamefont {T.~P.}\ \bibnamefont {Sotiriou}},\ and\
  \bibinfo {author} {\bibfnamefont {L.}~\bibnamefont {Gualtieri}},\ }\href
  {https://doi.org/10.1103/PhysRevLett.131.051401} {\bibfield  {journal}
  {\bibinfo  {journal} {Phys. Rev. Lett.}\ }\textbf {\bibinfo {volume} {131}},\
  \bibinfo {pages} {051401} (\bibinfo {year} {2023})},\ \Eprint
  {https://arxiv.org/abs/2212.03888} {arXiv:2212.03888 [gr-qc]} \BibitemShut
  {NoStop}%
\bibitem [{\citenamefont {Liang}\ \emph {et~al.}(2023)\citenamefont {Liang},
  \citenamefont {Xu}, \citenamefont {Mai},\ and\ \citenamefont
  {Shao}}]{Liang:2022gdk}%
  \BibitemOpen
  \bibfield  {author} {\bibinfo {author} {\bibfnamefont {D.}~\bibnamefont
  {Liang}}, \bibinfo {author} {\bibfnamefont {R.}~\bibnamefont {Xu}}, \bibinfo
  {author} {\bibfnamefont {Z.-F.}\ \bibnamefont {Mai}},\ and\ \bibinfo {author}
  {\bibfnamefont {L.}~\bibnamefont {Shao}},\ }\href
  {https://doi.org/10.1103/PhysRevD.107.044053} {\bibfield  {journal} {\bibinfo
   {journal} {Phys. Rev. D}\ }\textbf {\bibinfo {volume} {107}},\ \bibinfo
  {pages} {044053} (\bibinfo {year} {2023})},\ \Eprint
  {https://arxiv.org/abs/2212.09346} {arXiv:2212.09346 [gr-qc]} \BibitemShut
  {NoStop}%
\bibitem [{\citenamefont {Zhang}\ \emph
  {et~al.}(2023{\natexlab{a}})\citenamefont {Zhang}, \citenamefont {Guo},
  \citenamefont {Gong},\ and\ \citenamefont {Wang}}]{Zhang:2023vok}%
  \BibitemOpen
  \bibfield  {author} {\bibinfo {author} {\bibfnamefont {C.}~\bibnamefont
  {Zhang}}, \bibinfo {author} {\bibfnamefont {H.}~\bibnamefont {Guo}}, \bibinfo
  {author} {\bibfnamefont {Y.}~\bibnamefont {Gong}},\ and\ \bibinfo {author}
  {\bibfnamefont {B.}~\bibnamefont {Wang}},\ }\href
  {https://doi.org/10.1088/1475-7516/2023/06/020} {\bibfield  {journal}
  {\bibinfo  {journal} {JCAP}\ }\textbf {\bibinfo {volume} {06}},\ \bibinfo
  {pages} {020}},\ \Eprint {https://arxiv.org/abs/2301.05915} {arXiv:2301.05915
  [gr-qc]} \BibitemShut {NoStop}%
\bibitem [{\citenamefont {Zi}\ \emph {et~al.}(2023)\citenamefont {Zi},
  \citenamefont {Zhou}, \citenamefont {Wang}, \citenamefont {Li}, \citenamefont
  {Zhang},\ and\ \citenamefont {Chen}}]{Zi:2022hcc}%
  \BibitemOpen
  \bibfield  {author} {\bibinfo {author} {\bibfnamefont {T.}~\bibnamefont
  {Zi}}, \bibinfo {author} {\bibfnamefont {Z.}~\bibnamefont {Zhou}}, \bibinfo
  {author} {\bibfnamefont {H.-T.}\ \bibnamefont {Wang}}, \bibinfo {author}
  {\bibfnamefont {P.-C.}\ \bibnamefont {Li}}, \bibinfo {author} {\bibfnamefont
  {J.-d.}\ \bibnamefont {Zhang}},\ and\ \bibinfo {author} {\bibfnamefont
  {B.}~\bibnamefont {Chen}},\ }\href
  {https://doi.org/10.1103/PhysRevD.107.023005} {\bibfield  {journal} {\bibinfo
   {journal} {Phys. Rev. D}\ }\textbf {\bibinfo {volume} {107}},\ \bibinfo
  {pages} {023005} (\bibinfo {year} {2023})},\ \Eprint
  {https://arxiv.org/abs/2205.00425} {arXiv:2205.00425 [gr-qc]} \BibitemShut
  {NoStop}%
\bibitem [{\citenamefont {Lestingi}\ \emph {et~al.}(2024)\citenamefont
  {Lestingi}, \citenamefont {Cannizzaro},\ and\ \citenamefont
  {Pani}}]{Lestingi:2023ovn}%
  \BibitemOpen
  \bibfield  {author} {\bibinfo {author} {\bibfnamefont {J.}~\bibnamefont
  {Lestingi}}, \bibinfo {author} {\bibfnamefont {E.}~\bibnamefont
  {Cannizzaro}},\ and\ \bibinfo {author} {\bibfnamefont {P.}~\bibnamefont
  {Pani}},\ }\href {https://doi.org/10.1103/PhysRevD.109.044052} {\bibfield
  {journal} {\bibinfo  {journal} {Phys. Rev. D}\ }\textbf {\bibinfo {volume}
  {109}},\ \bibinfo {pages} {044052} (\bibinfo {year} {2024})},\ \Eprint
  {https://arxiv.org/abs/2310.07772} {arXiv:2310.07772 [gr-qc]} \BibitemShut
  {NoStop}%
\bibitem [{\citenamefont {Fell}\ \emph {et~al.}(2023)\citenamefont {Fell},
  \citenamefont {Heisenberg},\ and\ \citenamefont {Veske}}]{Fell:2023mtf}%
  \BibitemOpen
  \bibfield  {author} {\bibinfo {author} {\bibfnamefont {S.~D.~B.}\
  \bibnamefont {Fell}}, \bibinfo {author} {\bibfnamefont {L.}~\bibnamefont
  {Heisenberg}},\ and\ \bibinfo {author} {\bibfnamefont {D.}~\bibnamefont
  {Veske}},\ }\href {https://doi.org/10.1103/PhysRevD.108.083010} {\bibfield
  {journal} {\bibinfo  {journal} {Phys. Rev. D}\ }\textbf {\bibinfo {volume}
  {108}},\ \bibinfo {pages} {083010} (\bibinfo {year} {2023})},\ \Eprint
  {https://arxiv.org/abs/2304.14129} {arXiv:2304.14129 [gr-qc]} \BibitemShut
  {NoStop}%
\bibitem [{\citenamefont {Babak}\ \emph {et~al.}(2007)\citenamefont {Babak},
  \citenamefont {Fang}, \citenamefont {Gair}, \citenamefont {Glampedakis},\
  and\ \citenamefont {Hughes}}]{Babak:2006uv}%
  \BibitemOpen
  \bibfield  {author} {\bibinfo {author} {\bibfnamefont {S.}~\bibnamefont
  {Babak}}, \bibinfo {author} {\bibfnamefont {H.}~\bibnamefont {Fang}},
  \bibinfo {author} {\bibfnamefont {J.~R.}\ \bibnamefont {Gair}}, \bibinfo
  {author} {\bibfnamefont {K.}~\bibnamefont {Glampedakis}},\ and\ \bibinfo
  {author} {\bibfnamefont {S.~A.}\ \bibnamefont {Hughes}},\ }\href
  {https://doi.org/10.1103/PhysRevD.75.024005} {\bibfield  {journal} {\bibinfo
  {journal} {Phys. Rev. D}\ }\textbf {\bibinfo {volume} {75}},\ \bibinfo
  {pages} {024005} (\bibinfo {year} {2007})},\ \bibinfo {note} {[Erratum:
  Phys.Rev.D 77, 04990 (2008)]},\ \Eprint {https://arxiv.org/abs/gr-qc/0607007}
  {arXiv:gr-qc/0607007} \BibitemShut {NoStop}%
\bibitem [{\citenamefont {Destounis}\ \emph {et~al.}(2021)\citenamefont
  {Destounis}, \citenamefont {Suvorov},\ and\ \citenamefont
  {Kokkotas}}]{Destounis:2021mqv}%
  \BibitemOpen
  \bibfield  {author} {\bibinfo {author} {\bibfnamefont {K.}~\bibnamefont
  {Destounis}}, \bibinfo {author} {\bibfnamefont {A.~G.}\ \bibnamefont
  {Suvorov}},\ and\ \bibinfo {author} {\bibfnamefont {K.~D.}\ \bibnamefont
  {Kokkotas}},\ }\href {https://doi.org/10.1103/PhysRevLett.126.141102}
  {\bibfield  {journal} {\bibinfo  {journal} {Phys. Rev. Lett.}\ }\textbf
  {\bibinfo {volume} {126}},\ \bibinfo {pages} {141102} (\bibinfo {year}
  {2021})},\ \Eprint {https://arxiv.org/abs/2103.05643} {arXiv:2103.05643
  [gr-qc]} \BibitemShut {NoStop}%
\bibitem [{\citenamefont {Destounis}\ \emph
  {et~al.}(2023{\natexlab{b}})\citenamefont {Destounis}, \citenamefont
  {Kulathingal}, \citenamefont {Kokkotas},\ and\ \citenamefont
  {Papadopoulos}}]{Destounis:2022obl}%
  \BibitemOpen
  \bibfield  {author} {\bibinfo {author} {\bibfnamefont {K.}~\bibnamefont
  {Destounis}}, \bibinfo {author} {\bibfnamefont {A.}~\bibnamefont
  {Kulathingal}}, \bibinfo {author} {\bibfnamefont {K.~D.}\ \bibnamefont
  {Kokkotas}},\ and\ \bibinfo {author} {\bibfnamefont {G.~O.}\ \bibnamefont
  {Papadopoulos}},\ }\href {https://doi.org/10.1103/PhysRevD.107.084027}
  {\bibfield  {journal} {\bibinfo  {journal} {Phys. Rev. D}\ }\textbf {\bibinfo
  {volume} {107}},\ \bibinfo {pages} {084027} (\bibinfo {year}
  {2023}{\natexlab{b}})},\ \Eprint {https://arxiv.org/abs/2210.09357}
  {arXiv:2210.09357 [gr-qc]} \BibitemShut {NoStop}%
\bibitem [{\citenamefont {Hannuksela}\ \emph {et~al.}(2020)\citenamefont
  {Hannuksela}, \citenamefont {Ng},\ and\ \citenamefont
  {Li}}]{Hannuksela:2019vip}%
  \BibitemOpen
  \bibfield  {author} {\bibinfo {author} {\bibfnamefont {O.~A.}\ \bibnamefont
  {Hannuksela}}, \bibinfo {author} {\bibfnamefont {K.~C.~Y.}\ \bibnamefont
  {Ng}},\ and\ \bibinfo {author} {\bibfnamefont {T.~G.~F.}\ \bibnamefont
  {Li}},\ }\href {https://doi.org/10.1103/PhysRevD.102.103022} {\bibfield
  {journal} {\bibinfo  {journal} {Phys. Rev. D}\ }\textbf {\bibinfo {volume}
  {102}},\ \bibinfo {pages} {103022} (\bibinfo {year} {2020})},\ \Eprint
  {https://arxiv.org/abs/1906.11845} {arXiv:1906.11845 [astro-ph.CO]}
  \BibitemShut {NoStop}%
\bibitem [{\citenamefont {Yunes}\ \emph {et~al.}(2011)\citenamefont {Yunes},
  \citenamefont {Kocsis}, \citenamefont {Loeb},\ and\ \citenamefont
  {Haiman}}]{Yunes:2011ws}%
  \BibitemOpen
  \bibfield  {author} {\bibinfo {author} {\bibfnamefont {N.}~\bibnamefont
  {Yunes}}, \bibinfo {author} {\bibfnamefont {B.}~\bibnamefont {Kocsis}},
  \bibinfo {author} {\bibfnamefont {A.}~\bibnamefont {Loeb}},\ and\ \bibinfo
  {author} {\bibfnamefont {Z.}~\bibnamefont {Haiman}},\ }\href
  {https://doi.org/10.1103/PhysRevLett.107.171103} {\bibfield  {journal}
  {\bibinfo  {journal} {Phys. Rev. Lett.}\ }\textbf {\bibinfo {volume} {107}},\
  \bibinfo {pages} {171103} (\bibinfo {year} {2011})},\ \Eprint
  {https://arxiv.org/abs/1103.4609} {arXiv:1103.4609 [astro-ph.CO]}
  \BibitemShut {NoStop}%
\bibitem [{\citenamefont {Speri}\ \emph {et~al.}(2023)\citenamefont {Speri},
  \citenamefont {Antonelli}, \citenamefont {Sberna}, \citenamefont {Babak},
  \citenamefont {Barausse}, \citenamefont {Gair},\ and\ \citenamefont
  {Katz}}]{Speri:2022upm}%
  \BibitemOpen
  \bibfield  {author} {\bibinfo {author} {\bibfnamefont {L.}~\bibnamefont
  {Speri}}, \bibinfo {author} {\bibfnamefont {A.}~\bibnamefont {Antonelli}},
  \bibinfo {author} {\bibfnamefont {L.}~\bibnamefont {Sberna}}, \bibinfo
  {author} {\bibfnamefont {S.}~\bibnamefont {Babak}}, \bibinfo {author}
  {\bibfnamefont {E.}~\bibnamefont {Barausse}}, \bibinfo {author}
  {\bibfnamefont {J.~R.}\ \bibnamefont {Gair}},\ and\ \bibinfo {author}
  {\bibfnamefont {M.~L.}\ \bibnamefont {Katz}},\ }\href
  {https://doi.org/10.1103/PhysRevX.13.021035} {\bibfield  {journal} {\bibinfo
  {journal} {Phys. Rev. X}\ }\textbf {\bibinfo {volume} {13}},\ \bibinfo
  {pages} {021035} (\bibinfo {year} {2023})},\ \Eprint
  {https://arxiv.org/abs/2207.10086} {arXiv:2207.10086 [gr-qc]} \BibitemShut
  {NoStop}%
\bibitem [{\citenamefont {Kavanagh}\ \emph {et~al.}(2020)\citenamefont
  {Kavanagh}, \citenamefont {Nichols}, \citenamefont {Bertone},\ and\
  \citenamefont {Gaggero}}]{Kavanagh:2020cfn}%
  \BibitemOpen
  \bibfield  {author} {\bibinfo {author} {\bibfnamefont {B.~J.}\ \bibnamefont
  {Kavanagh}}, \bibinfo {author} {\bibfnamefont {D.~A.}\ \bibnamefont
  {Nichols}}, \bibinfo {author} {\bibfnamefont {G.}~\bibnamefont {Bertone}},\
  and\ \bibinfo {author} {\bibfnamefont {D.}~\bibnamefont {Gaggero}},\ }\href
  {https://doi.org/10.1103/PhysRevD.102.083006} {\bibfield  {journal} {\bibinfo
   {journal} {Phys. Rev. D}\ }\textbf {\bibinfo {volume} {102}},\ \bibinfo
  {pages} {083006} (\bibinfo {year} {2020})},\ \Eprint
  {https://arxiv.org/abs/2002.12811} {arXiv:2002.12811 [gr-qc]} \BibitemShut
  {NoStop}%
\bibitem [{\citenamefont {Eda}\ \emph {et~al.}(2013)\citenamefont {Eda},
  \citenamefont {Itoh}, \citenamefont {Kuroyanagi},\ and\ \citenamefont
  {Silk}}]{Eda:2013gg}%
  \BibitemOpen
  \bibfield  {author} {\bibinfo {author} {\bibfnamefont {K.}~\bibnamefont
  {Eda}}, \bibinfo {author} {\bibfnamefont {Y.}~\bibnamefont {Itoh}}, \bibinfo
  {author} {\bibfnamefont {S.}~\bibnamefont {Kuroyanagi}},\ and\ \bibinfo
  {author} {\bibfnamefont {J.}~\bibnamefont {Silk}},\ }\href
  {https://doi.org/10.1103/PhysRevLett.110.221101} {\bibfield  {journal}
  {\bibinfo  {journal} {Phys. Rev. Lett.}\ }\textbf {\bibinfo {volume} {110}},\
  \bibinfo {pages} {221101} (\bibinfo {year} {2013})},\ \Eprint
  {https://arxiv.org/abs/1301.5971} {arXiv:1301.5971 [gr-qc]} \BibitemShut
  {NoStop}%
\bibitem [{\citenamefont {Eda}\ \emph {et~al.}(2015)\citenamefont {Eda},
  \citenamefont {Itoh}, \citenamefont {Kuroyanagi},\ and\ \citenamefont
  {Silk}}]{Eda:2014kra}%
  \BibitemOpen
  \bibfield  {author} {\bibinfo {author} {\bibfnamefont {K.}~\bibnamefont
  {Eda}}, \bibinfo {author} {\bibfnamefont {Y.}~\bibnamefont {Itoh}}, \bibinfo
  {author} {\bibfnamefont {S.}~\bibnamefont {Kuroyanagi}},\ and\ \bibinfo
  {author} {\bibfnamefont {J.}~\bibnamefont {Silk}},\ }\href
  {https://doi.org/10.1103/PhysRevD.91.044045} {\bibfield  {journal} {\bibinfo
  {journal} {Phys. Rev. D}\ }\textbf {\bibinfo {volume} {91}},\ \bibinfo
  {pages} {044045} (\bibinfo {year} {2015})},\ \Eprint
  {https://arxiv.org/abs/1408.3534} {arXiv:1408.3534 [gr-qc]} \BibitemShut
  {NoStop}%
\bibitem [{\citenamefont {Speeney}\ \emph {et~al.}(2022)\citenamefont
  {Speeney}, \citenamefont {Antonelli}, \citenamefont {Baibhav},\ and\
  \citenamefont {Berti}}]{Speeney:2022ryg}%
  \BibitemOpen
  \bibfield  {author} {\bibinfo {author} {\bibfnamefont {N.}~\bibnamefont
  {Speeney}}, \bibinfo {author} {\bibfnamefont {A.}~\bibnamefont {Antonelli}},
  \bibinfo {author} {\bibfnamefont {V.}~\bibnamefont {Baibhav}},\ and\ \bibinfo
  {author} {\bibfnamefont {E.}~\bibnamefont {Berti}},\ }\href
  {https://doi.org/10.1103/PhysRevD.106.044027} {\bibfield  {journal} {\bibinfo
   {journal} {Phys. Rev. D}\ }\textbf {\bibinfo {volume} {106}},\ \bibinfo
  {pages} {044027} (\bibinfo {year} {2022})},\ \Eprint
  {https://arxiv.org/abs/2204.12508} {arXiv:2204.12508 [gr-qc]} \BibitemShut
  {NoStop}%
\bibitem [{\citenamefont {Coogan}\ \emph {et~al.}(2022)\citenamefont {Coogan},
  \citenamefont {Bertone}, \citenamefont {Gaggero}, \citenamefont {Kavanagh},\
  and\ \citenamefont {Nichols}}]{Coogan:2021uqv}%
  \BibitemOpen
  \bibfield  {author} {\bibinfo {author} {\bibfnamefont {A.}~\bibnamefont
  {Coogan}}, \bibinfo {author} {\bibfnamefont {G.}~\bibnamefont {Bertone}},
  \bibinfo {author} {\bibfnamefont {D.}~\bibnamefont {Gaggero}}, \bibinfo
  {author} {\bibfnamefont {B.~J.}\ \bibnamefont {Kavanagh}},\ and\ \bibinfo
  {author} {\bibfnamefont {D.~A.}\ \bibnamefont {Nichols}},\ }\href
  {https://doi.org/10.1103/PhysRevD.105.043009} {\bibfield  {journal} {\bibinfo
   {journal} {Phys. Rev. D}\ }\textbf {\bibinfo {volume} {105}},\ \bibinfo
  {pages} {043009} (\bibinfo {year} {2022})},\ \Eprint
  {https://arxiv.org/abs/2108.04154} {arXiv:2108.04154 [gr-qc]} \BibitemShut
  {NoStop}%
\bibitem [{\citenamefont {Cole}\ \emph {et~al.}(2023)\citenamefont {Cole},
  \citenamefont {Bertone}, \citenamefont {Coogan}, \citenamefont {Gaggero},
  \citenamefont {Karydas}, \citenamefont {Kavanagh}, \citenamefont {Spieksma},\
  and\ \citenamefont {Tomaselli}}]{Cole:2022yzw}%
  \BibitemOpen
  \bibfield  {author} {\bibinfo {author} {\bibfnamefont {P.~S.}\ \bibnamefont
  {Cole}}, \bibinfo {author} {\bibfnamefont {G.}~\bibnamefont {Bertone}},
  \bibinfo {author} {\bibfnamefont {A.}~\bibnamefont {Coogan}}, \bibinfo
  {author} {\bibfnamefont {D.}~\bibnamefont {Gaggero}}, \bibinfo {author}
  {\bibfnamefont {T.}~\bibnamefont {Karydas}}, \bibinfo {author} {\bibfnamefont
  {B.~J.}\ \bibnamefont {Kavanagh}}, \bibinfo {author} {\bibfnamefont
  {T.~F.~M.}\ \bibnamefont {Spieksma}},\ and\ \bibinfo {author} {\bibfnamefont
  {G.~M.}\ \bibnamefont {Tomaselli}},\ }\href
  {https://doi.org/10.1038/s41550-023-01990-2} {\bibfield  {journal} {\bibinfo
  {journal} {Nature Astron.}\ }\textbf {\bibinfo {volume} {7}},\ \bibinfo
  {pages} {943} (\bibinfo {year} {2023})},\ \Eprint
  {https://arxiv.org/abs/2211.01362} {arXiv:2211.01362 [gr-qc]} \BibitemShut
  {NoStop}%
\bibitem [{\citenamefont {Cardoso}\ \emph
  {et~al.}(2022{\natexlab{a}})\citenamefont {Cardoso}, \citenamefont
  {Destounis}, \citenamefont {Duque}, \citenamefont {Macedo},\ and\
  \citenamefont {Maselli}}]{Cardoso:2021wlq}%
  \BibitemOpen
  \bibfield  {author} {\bibinfo {author} {\bibfnamefont {V.}~\bibnamefont
  {Cardoso}}, \bibinfo {author} {\bibfnamefont {K.}~\bibnamefont {Destounis}},
  \bibinfo {author} {\bibfnamefont {F.}~\bibnamefont {Duque}}, \bibinfo
  {author} {\bibfnamefont {R.~P.}\ \bibnamefont {Macedo}},\ and\ \bibinfo
  {author} {\bibfnamefont {A.}~\bibnamefont {Maselli}},\ }\href
  {https://doi.org/10.1103/PhysRevD.105.L061501} {\bibfield  {journal}
  {\bibinfo  {journal} {Phys. Rev. D}\ }\textbf {\bibinfo {volume} {105}},\
  \bibinfo {pages} {L061501} (\bibinfo {year} {2022}{\natexlab{a}})},\ \Eprint
  {https://arxiv.org/abs/2109.00005} {arXiv:2109.00005 [gr-qc]} \BibitemShut
  {NoStop}%
\bibitem [{\citenamefont {Cardoso}\ \emph
  {et~al.}(2022{\natexlab{b}})\citenamefont {Cardoso}, \citenamefont
  {Destounis}, \citenamefont {Duque}, \citenamefont {Panosso~Macedo},\ and\
  \citenamefont {Maselli}}]{Cardoso:2022whc}%
  \BibitemOpen
  \bibfield  {author} {\bibinfo {author} {\bibfnamefont {V.}~\bibnamefont
  {Cardoso}}, \bibinfo {author} {\bibfnamefont {K.}~\bibnamefont {Destounis}},
  \bibinfo {author} {\bibfnamefont {F.}~\bibnamefont {Duque}}, \bibinfo
  {author} {\bibfnamefont {R.}~\bibnamefont {Panosso~Macedo}},\ and\ \bibinfo
  {author} {\bibfnamefont {A.}~\bibnamefont {Maselli}},\ }\href
  {https://doi.org/10.1103/PhysRevLett.129.241103} {\bibfield  {journal}
  {\bibinfo  {journal} {Phys. Rev. Lett.}\ }\textbf {\bibinfo {volume} {129}},\
  \bibinfo {pages} {241103} (\bibinfo {year} {2022}{\natexlab{b}})},\ \Eprint
  {https://arxiv.org/abs/2210.01133} {arXiv:2210.01133 [gr-qc]} \BibitemShut
  {NoStop}%
\bibitem [{\citenamefont {Figueiredo}\ \emph {et~al.}(2023)\citenamefont
  {Figueiredo}, \citenamefont {Maselli},\ and\ \citenamefont
  {Cardoso}}]{Figueiredo:2023gas}%
  \BibitemOpen
  \bibfield  {author} {\bibinfo {author} {\bibfnamefont {E.}~\bibnamefont
  {Figueiredo}}, \bibinfo {author} {\bibfnamefont {A.}~\bibnamefont
  {Maselli}},\ and\ \bibinfo {author} {\bibfnamefont {V.}~\bibnamefont
  {Cardoso}},\ }\href {https://doi.org/10.1103/PhysRevD.107.104033} {\bibfield
  {journal} {\bibinfo  {journal} {Phys. Rev. D}\ }\textbf {\bibinfo {volume}
  {107}},\ \bibinfo {pages} {104033} (\bibinfo {year} {2023})},\ \Eprint
  {https://arxiv.org/abs/2303.08183} {arXiv:2303.08183 [gr-qc]} \BibitemShut
  {NoStop}%
\bibitem [{\citenamefont {Baumann}\ \emph {et~al.}(2022)\citenamefont
  {Baumann}, \citenamefont {Bertone}, \citenamefont {Stout},\ and\
  \citenamefont {Tomaselli}}]{Baumann:2021fkf}%
  \BibitemOpen
  \bibfield  {author} {\bibinfo {author} {\bibfnamefont {D.}~\bibnamefont
  {Baumann}}, \bibinfo {author} {\bibfnamefont {G.}~\bibnamefont {Bertone}},
  \bibinfo {author} {\bibfnamefont {J.}~\bibnamefont {Stout}},\ and\ \bibinfo
  {author} {\bibfnamefont {G.~M.}\ \bibnamefont {Tomaselli}},\ }\href
  {https://doi.org/10.1103/PhysRevD.105.115036} {\bibfield  {journal} {\bibinfo
   {journal} {Phys. Rev. D}\ }\textbf {\bibinfo {volume} {105}},\ \bibinfo
  {pages} {115036} (\bibinfo {year} {2022})},\ \Eprint
  {https://arxiv.org/abs/2112.14777} {arXiv:2112.14777 [gr-qc]} \BibitemShut
  {NoStop}%
\bibitem [{\citenamefont {Duque}\ \emph {et~al.}(2025)\citenamefont {Duque},
  \citenamefont {Kejriwal}, \citenamefont {Sberna}, \citenamefont {Speri},\
  and\ \citenamefont {Gair}}]{Duque:2024mfw}%
  \BibitemOpen
  \bibfield  {author} {\bibinfo {author} {\bibfnamefont {F.}~\bibnamefont
  {Duque}}, \bibinfo {author} {\bibfnamefont {S.}~\bibnamefont {Kejriwal}},
  \bibinfo {author} {\bibfnamefont {L.}~\bibnamefont {Sberna}}, \bibinfo
  {author} {\bibfnamefont {L.}~\bibnamefont {Speri}},\ and\ \bibinfo {author}
  {\bibfnamefont {J.}~\bibnamefont {Gair}},\ }\href
  {https://doi.org/10.1103/PhysRevD.111.084006} {\bibfield  {journal} {\bibinfo
   {journal} {Phys. Rev. D}\ }\textbf {\bibinfo {volume} {111}},\ \bibinfo
  {pages} {084006} (\bibinfo {year} {2025})},\ \Eprint
  {https://arxiv.org/abs/2411.03436} {arXiv:2411.03436 [gr-qc]} \BibitemShut
  {NoStop}%
\bibitem [{\citenamefont {Vicente}\ \emph {et~al.}(2025)\citenamefont
  {Vicente}, \citenamefont {Karydas},\ and\ \citenamefont
  {Bertone}}]{Vicente:2025gsg}%
  \BibitemOpen
  \bibfield  {author} {\bibinfo {author} {\bibfnamefont {R.}~\bibnamefont
  {Vicente}}, \bibinfo {author} {\bibfnamefont {T.~K.}\ \bibnamefont
  {Karydas}},\ and\ \bibinfo {author} {\bibfnamefont {G.}~\bibnamefont
  {Bertone}},\ }\href {https://doi.org/10.1103/s4wh-x6c4} {\bibfield  {journal}
  {\bibinfo  {journal} {Phys. Rev. Lett.}\ }\textbf {\bibinfo {volume} {135}},\
  \bibinfo {pages} {211401} (\bibinfo {year} {2025})},\ \Eprint
  {https://arxiv.org/abs/2505.09715} {arXiv:2505.09715 [gr-qc]} \BibitemShut
  {NoStop}%
\bibitem [{\citenamefont {Speeney}\ \emph {et~al.}(2026)\citenamefont
  {Speeney}, \citenamefont {Mitra}, \citenamefont {Berti}, \citenamefont
  {Maselli},\ and\ \citenamefont {Chakraborty}}]{Speeney:2026mve}%
  \BibitemOpen
  \bibfield  {author} {\bibinfo {author} {\bibfnamefont {N.}~\bibnamefont
  {Speeney}}, \bibinfo {author} {\bibfnamefont {S.}~\bibnamefont {Mitra}},
  \bibinfo {author} {\bibfnamefont {E.}~\bibnamefont {Berti}}, \bibinfo
  {author} {\bibfnamefont {A.}~\bibnamefont {Maselli}},\ and\ \bibinfo {author}
  {\bibfnamefont {S.}~\bibnamefont {Chakraborty}},\ }\href@noop {} {\
  (\bibinfo {year} {2026})},\ \Eprint {https://arxiv.org/abs/2611.31061}
  {arXiv:2611.31061 [gr-qc]} \BibitemShut {NoStop}%
\bibitem [{\citenamefont {Wade}\ and\ \citenamefont
  {Nichols}(2026)}]{Wade:2025rkk}%
  \BibitemOpen
  \bibfield  {author} {\bibinfo {author} {\bibfnamefont {B.~A.}\ \bibnamefont
  {Wade}}\ and\ \bibinfo {author} {\bibfnamefont {D.~A.}\ \bibnamefont
  {Nichols}},\ }\href {https://doi.org/10.1103/5s63-kgx2} {\bibfield  {journal}
  {\bibinfo  {journal} {Phys. Rev. D}\ }\textbf {\bibinfo {volume} {113}},\
  \bibinfo {pages} {044014} (\bibinfo {year} {2026})},\ \Eprint
  {https://arxiv.org/abs/2508.21132} {arXiv:2508.21132 [gr-qc]} \BibitemShut
  {NoStop}%
\bibitem [{\citenamefont {Fantoccoli}\ \emph {et~al.}(2026)\citenamefont
  {Fantoccoli}, \citenamefont {Duque},\ and\ \citenamefont
  {Gair}}]{Fantoccoli:2026idl}%
  \BibitemOpen
  \bibfield  {author} {\bibinfo {author} {\bibfnamefont {F.}~\bibnamefont
  {Fantoccoli}}, \bibinfo {author} {\bibfnamefont {F.}~\bibnamefont {Duque}},\
  and\ \bibinfo {author} {\bibfnamefont {J.}~\bibnamefont {Gair}},\ }\href@noop
  {} {\  (\bibinfo {year} {2026})},\ \Eprint {https://arxiv.org/abs/2606.12531}
  {arXiv:2606.12531 [gr-qc]} \BibitemShut {NoStop}%
\bibitem [{\citenamefont {Duque}\ \emph {et~al.}(2026)\citenamefont {Duque},
  \citenamefont {Sberna}, \citenamefont {Spiers},\ and\ \citenamefont
  {Vicente}}]{Duque:2025yfm}%
  \BibitemOpen
  \bibfield  {author} {\bibinfo {author} {\bibfnamefont {F.}~\bibnamefont
  {Duque}}, \bibinfo {author} {\bibfnamefont {L.}~\bibnamefont {Sberna}},
  \bibinfo {author} {\bibfnamefont {A.}~\bibnamefont {Spiers}},\ and\ \bibinfo
  {author} {\bibfnamefont {R.}~\bibnamefont {Vicente}},\ }\href
  {https://doi.org/10.1103/jcv5-ssfd} {\bibfield  {journal} {\bibinfo
  {journal} {Phys. Rev. D}\ }\textbf {\bibinfo {volume} {113}},\ \bibinfo
  {pages} {084028} (\bibinfo {year} {2026})},\ \Eprint
  {https://arxiv.org/abs/2510.02433} {arXiv:2510.02433 [gr-qc]} \BibitemShut
  {NoStop}%
\bibitem [{\citenamefont {Hannuksela}\ \emph {et~al.}(2019)\citenamefont
  {Hannuksela}, \citenamefont {Wong}, \citenamefont {Brito}, \citenamefont
  {Berti},\ and\ \citenamefont {Li}}]{Hannuksela:2018izj}%
  \BibitemOpen
  \bibfield  {author} {\bibinfo {author} {\bibfnamefont {O.~A.}\ \bibnamefont
  {Hannuksela}}, \bibinfo {author} {\bibfnamefont {K.~W.~K.}\ \bibnamefont
  {Wong}}, \bibinfo {author} {\bibfnamefont {R.}~\bibnamefont {Brito}},
  \bibinfo {author} {\bibfnamefont {E.}~\bibnamefont {Berti}},\ and\ \bibinfo
  {author} {\bibfnamefont {T.~G.~F.}\ \bibnamefont {Li}},\ }\href
  {https://doi.org/10.1038/s41550-019-0712-4} {\bibfield  {journal} {\bibinfo
  {journal} {Nature Astron.}\ }\textbf {\bibinfo {volume} {3}},\ \bibinfo
  {pages} {447} (\bibinfo {year} {2019})},\ \Eprint
  {https://arxiv.org/abs/1804.09659} {arXiv:1804.09659 [astro-ph.HE]}
  \BibitemShut {NoStop}%
\bibitem [{\citenamefont {Brito}\ and\ \citenamefont
  {Shah}(2023)}]{Brito:2023pyl}%
  \BibitemOpen
  \bibfield  {author} {\bibinfo {author} {\bibfnamefont {R.}~\bibnamefont
  {Brito}}\ and\ \bibinfo {author} {\bibfnamefont {S.}~\bibnamefont {Shah}},\
  }\href {https://doi.org/10.1103/PhysRevD.108.084019} {\bibfield  {journal}
  {\bibinfo  {journal} {Phys. Rev. D}\ }\textbf {\bibinfo {volume} {108}},\
  \bibinfo {pages} {084019} (\bibinfo {year} {2023})},\ \bibinfo {note}
  {[Erratum: Phys.Rev.D 110, 109902 (2024)]},\ \Eprint
  {https://arxiv.org/abs/2307.16093} {arXiv:2307.16093 [gr-qc]} \BibitemShut
  {NoStop}%
\bibitem [{\citenamefont {Duque}\ \emph {et~al.}(2024)\citenamefont {Duque},
  \citenamefont {Macedo}, \citenamefont {Vicente},\ and\ \citenamefont
  {Cardoso}}]{Duque:2023seg}%
  \BibitemOpen
  \bibfield  {author} {\bibinfo {author} {\bibfnamefont {F.}~\bibnamefont
  {Duque}}, \bibinfo {author} {\bibfnamefont {C.~F.~B.}\ \bibnamefont
  {Macedo}}, \bibinfo {author} {\bibfnamefont {R.}~\bibnamefont {Vicente}},\
  and\ \bibinfo {author} {\bibfnamefont {V.}~\bibnamefont {Cardoso}},\ }\href
  {https://doi.org/10.1103/PhysRevLett.133.121404} {\bibfield  {journal}
  {\bibinfo  {journal} {Phys. Rev. Lett.}\ }\textbf {\bibinfo {volume} {133}},\
  \bibinfo {pages} {121404} (\bibinfo {year} {2024})},\ \Eprint
  {https://arxiv.org/abs/2312.06767} {arXiv:2312.06767 [gr-qc]} \BibitemShut
  {NoStop}%
\bibitem [{\citenamefont {Vicente}\ and\ \citenamefont
  {Cardoso}(2022)}]{Vicente:2022ivh}%
  \BibitemOpen
  \bibfield  {author} {\bibinfo {author} {\bibfnamefont {R.}~\bibnamefont
  {Vicente}}\ and\ \bibinfo {author} {\bibfnamefont {V.}~\bibnamefont
  {Cardoso}},\ }\href {https://doi.org/10.1103/PhysRevD.105.083008} {\bibfield
  {journal} {\bibinfo  {journal} {Phys. Rev. D}\ }\textbf {\bibinfo {volume}
  {105}},\ \bibinfo {pages} {083008} (\bibinfo {year} {2022})},\ \Eprint
  {https://arxiv.org/abs/2201.08854} {arXiv:2201.08854 [gr-qc]} \BibitemShut
  {NoStop}%
\bibitem [{\citenamefont {Traykova}\ \emph {et~al.}(2021)\citenamefont
  {Traykova}, \citenamefont {Clough}, \citenamefont {Helfer}, \citenamefont
  {Berti}, \citenamefont {Ferreira},\ and\ \citenamefont
  {Hui}}]{Traykova:2021dua}%
  \BibitemOpen
  \bibfield  {author} {\bibinfo {author} {\bibfnamefont {D.}~\bibnamefont
  {Traykova}}, \bibinfo {author} {\bibfnamefont {K.}~\bibnamefont {Clough}},
  \bibinfo {author} {\bibfnamefont {T.}~\bibnamefont {Helfer}}, \bibinfo
  {author} {\bibfnamefont {E.}~\bibnamefont {Berti}}, \bibinfo {author}
  {\bibfnamefont {P.~G.}\ \bibnamefont {Ferreira}},\ and\ \bibinfo {author}
  {\bibfnamefont {L.}~\bibnamefont {Hui}},\ }\href
  {https://doi.org/10.1103/PhysRevD.104.103014} {\bibfield  {journal} {\bibinfo
   {journal} {Phys. Rev. D}\ }\textbf {\bibinfo {volume} {104}},\ \bibinfo
  {pages} {103014} (\bibinfo {year} {2021})},\ \Eprint
  {https://arxiv.org/abs/2106.08280} {arXiv:2106.08280 [gr-qc]} \BibitemShut
  {NoStop}%
\bibitem [{\citenamefont {Bo{\v{s}}kovi{\'c}}\ \emph
  {et~al.}(2018)\citenamefont {Bo{\v{s}}kovi{\'c}}, \citenamefont {Duque},
  \citenamefont {Ferreira}, \citenamefont {Miguel},\ and\ \citenamefont
  {Cardoso}}]{Boskovic:2018rub}%
  \BibitemOpen
  \bibfield  {author} {\bibinfo {author} {\bibfnamefont {M.}~\bibnamefont
  {Bo{\v{s}}kovi{\'c}}}, \bibinfo {author} {\bibfnamefont {F.}~\bibnamefont
  {Duque}}, \bibinfo {author} {\bibfnamefont {M.~C.}\ \bibnamefont {Ferreira}},
  \bibinfo {author} {\bibfnamefont {F.~S.}\ \bibnamefont {Miguel}},\ and\
  \bibinfo {author} {\bibfnamefont {V.}~\bibnamefont {Cardoso}},\ }\href
  {https://doi.org/10.1103/PhysRevD.98.024037} {\bibfield  {journal} {\bibinfo
  {journal} {Phys. Rev. D}\ }\textbf {\bibinfo {volume} {98}},\ \bibinfo
  {pages} {024037} (\bibinfo {year} {2018})},\ \Eprint
  {https://arxiv.org/abs/1806.07331} {arXiv:1806.07331 [gr-qc]} \BibitemShut
  {NoStop}%
\bibitem [{\citenamefont {Annulli}\ \emph {et~al.}(2020)\citenamefont
  {Annulli}, \citenamefont {Cardoso},\ and\ \citenamefont
  {Vicente}}]{Annulli:2020lyc}%
  \BibitemOpen
  \bibfield  {author} {\bibinfo {author} {\bibfnamefont {L.}~\bibnamefont
  {Annulli}}, \bibinfo {author} {\bibfnamefont {V.}~\bibnamefont {Cardoso}},\
  and\ \bibinfo {author} {\bibfnamefont {R.}~\bibnamefont {Vicente}},\ }\href
  {https://doi.org/10.1103/PhysRevD.102.063022} {\bibfield  {journal} {\bibinfo
   {journal} {Phys. Rev. D}\ }\textbf {\bibinfo {volume} {102}},\ \bibinfo
  {pages} {063022} (\bibinfo {year} {2020})},\ \Eprint
  {https://arxiv.org/abs/2009.00012} {arXiv:2009.00012 [gr-qc]} \BibitemShut
  {NoStop}%
\bibitem [{\citenamefont {Xu}\ \emph {et~al.}(2026{\natexlab{a}})\citenamefont
  {Xu}, \citenamefont {Brito}, \citenamefont {Della~Monica}, \citenamefont
  {Vicente},\ and\ \citenamefont {Yuan}}]{Xu:2026aic}%
  \BibitemOpen
  \bibfield  {author} {\bibinfo {author} {\bibfnamefont {Q.-X.}\ \bibnamefont
  {Xu}}, \bibinfo {author} {\bibfnamefont {R.}~\bibnamefont {Brito}}, \bibinfo
  {author} {\bibfnamefont {R.}~\bibnamefont {Della~Monica}}, \bibinfo {author}
  {\bibfnamefont {R.}~\bibnamefont {Vicente}},\ and\ \bibinfo {author}
  {\bibfnamefont {C.}~\bibnamefont {Yuan}},\ }\href@noop {} {\  (\bibinfo
  {year} {2026}{\natexlab{a}})},\ \Eprint {https://arxiv.org/abs/2606.21439}
  {arXiv:2606.21439 [gr-qc]} \BibitemShut {NoStop}%
\bibitem [{\citenamefont {Xu}\ \emph {et~al.}(2026{\natexlab{b}})\citenamefont
  {Xu}, \citenamefont {Brito}, \citenamefont {Della~Monica}, \citenamefont
  {Vicente},\ and\ \citenamefont {Yuan}}]{Xu:2026cky}%
  \BibitemOpen
  \bibfield  {author} {\bibinfo {author} {\bibfnamefont {Q.-X.}\ \bibnamefont
  {Xu}}, \bibinfo {author} {\bibfnamefont {R.}~\bibnamefont {Brito}}, \bibinfo
  {author} {\bibfnamefont {R.}~\bibnamefont {Della~Monica}}, \bibinfo {author}
  {\bibfnamefont {R.}~\bibnamefont {Vicente}},\ and\ \bibinfo {author}
  {\bibfnamefont {C.}~\bibnamefont {Yuan}},\ }\href@noop {} {\  (\bibinfo
  {year} {2026}{\natexlab{b}})},\ \Eprint {https://arxiv.org/abs/2605.03756}
  {arXiv:2605.03756 [gr-qc]} \BibitemShut {NoStop}%
\bibitem [{\citenamefont {Keijzer}\ \emph {et~al.}(2026)\citenamefont
  {Keijzer}, \citenamefont {Maenaut}, \citenamefont {Inchausp{\'e}},\ and\
  \citenamefont {Hertog}}]{Keijzer:2026vul}%
  \BibitemOpen
  \bibfield  {author} {\bibinfo {author} {\bibfnamefont {R.}~\bibnamefont
  {Keijzer}}, \bibinfo {author} {\bibfnamefont {S.}~\bibnamefont {Maenaut}},
  \bibinfo {author} {\bibfnamefont {H.}~\bibnamefont {Inchausp{\'e}}},\ and\
  \bibinfo {author} {\bibfnamefont {T.}~\bibnamefont {Hertog}},\ }\href@noop {}
  {\  (\bibinfo {year} {2026})},\ \Eprint {https://arxiv.org/abs/2604.11893}
  {arXiv:2604.11893 [gr-qc]} \BibitemShut {NoStop}%
\bibitem [{\citenamefont {Li}\ \emph {et~al.}(2026)\citenamefont {Li},
  \citenamefont {Kuan}, \citenamefont {Weller}, \citenamefont {Yang},
  \citenamefont {Lam}, \citenamefont {Bourg}, \citenamefont {Chung},
  \citenamefont {Chen}, \citenamefont {Yunes},\ and\ \citenamefont
  {Yang}}]{Li:2026foy}%
  \BibitemOpen
  \bibfield  {author} {\bibinfo {author} {\bibfnamefont {D.}~\bibnamefont
  {Li}}, \bibinfo {author} {\bibfnamefont {H.-J.}\ \bibnamefont {Kuan}},
  \bibinfo {author} {\bibfnamefont {C.}~\bibnamefont {Weller}}, \bibinfo
  {author} {\bibfnamefont {C.}~\bibnamefont {Yang}}, \bibinfo {author}
  {\bibfnamefont {K.~K.-H.}\ \bibnamefont {Lam}}, \bibinfo {author}
  {\bibfnamefont {P.}~\bibnamefont {Bourg}}, \bibinfo {author} {\bibfnamefont
  {A.~K.-W.}\ \bibnamefont {Chung}}, \bibinfo {author} {\bibfnamefont
  {Y.}~\bibnamefont {Chen}}, \bibinfo {author} {\bibfnamefont {N.}~\bibnamefont
  {Yunes}},\ and\ \bibinfo {author} {\bibfnamefont {H.}~\bibnamefont {Yang}},\
  }\href@noop {} {\  (\bibinfo {year} {2026})},\ \Eprint
  {https://arxiv.org/abs/2610.22480} {arXiv:2610.22480 [gr-qc]} \BibitemShut
  {NoStop}%
\bibitem [{\citenamefont {Li}\ \emph {et~al.}(2025)\citenamefont {Li},
  \citenamefont {Weller}, \citenamefont {Bourg}, \citenamefont {LaHaye},
  \citenamefont {Yunes},\ and\ \citenamefont {Yang}}]{Li:2025ffh}%
  \BibitemOpen
  \bibfield  {author} {\bibinfo {author} {\bibfnamefont {D.}~\bibnamefont
  {Li}}, \bibinfo {author} {\bibfnamefont {C.}~\bibnamefont {Weller}}, \bibinfo
  {author} {\bibfnamefont {P.}~\bibnamefont {Bourg}}, \bibinfo {author}
  {\bibfnamefont {M.}~\bibnamefont {LaHaye}}, \bibinfo {author} {\bibfnamefont
  {N.}~\bibnamefont {Yunes}},\ and\ \bibinfo {author} {\bibfnamefont
  {H.}~\bibnamefont {Yang}},\ }\href {https://doi.org/10.1103/7l9s-g21j}
  {\bibfield  {journal} {\bibinfo  {journal} {Phys. Rev. D}\ }\textbf {\bibinfo
  {volume} {112}},\ \bibinfo {pages} {084057} (\bibinfo {year} {2025})},\
  \Eprint {https://arxiv.org/abs/2507.02045} {arXiv:2507.02045 [gr-qc]}
  \BibitemShut {NoStop}%
\bibitem [{\citenamefont {Dyson}\ \emph {et~al.}(2025)\citenamefont {Dyson},
  \citenamefont {Spieksma}, \citenamefont {Brito}, \citenamefont {van~de
  Meent},\ and\ \citenamefont {Dolan}}]{Dyson:2025dlj}%
  \BibitemOpen
  \bibfield  {author} {\bibinfo {author} {\bibfnamefont {C.}~\bibnamefont
  {Dyson}}, \bibinfo {author} {\bibfnamefont {T.~F.~M.}\ \bibnamefont
  {Spieksma}}, \bibinfo {author} {\bibfnamefont {R.}~\bibnamefont {Brito}},
  \bibinfo {author} {\bibfnamefont {M.}~\bibnamefont {van~de Meent}},\ and\
  \bibinfo {author} {\bibfnamefont {S.}~\bibnamefont {Dolan}},\ }\href
  {https://doi.org/10.1103/PhysRevLett.134.211403} {\bibfield  {journal}
  {\bibinfo  {journal} {Phys. Rev. Lett.}\ }\textbf {\bibinfo {volume} {134}},\
  \bibinfo {pages} {211403} (\bibinfo {year} {2025})},\ \Eprint
  {https://arxiv.org/abs/2501.09806} {arXiv:2501.09806 [gr-qc]} \BibitemShut
  {NoStop}%
\bibitem [{\citenamefont {Warburton}\ \emph {et~al.}(2021)\citenamefont
  {Warburton}, \citenamefont {Pound}, \citenamefont {Wardell}, \citenamefont
  {Miller},\ and\ \citenamefont {Durkan}}]{Warburton:2021kwk}%
  \BibitemOpen
  \bibfield  {author} {\bibinfo {author} {\bibfnamefont {N.}~\bibnamefont
  {Warburton}}, \bibinfo {author} {\bibfnamefont {A.}~\bibnamefont {Pound}},
  \bibinfo {author} {\bibfnamefont {B.}~\bibnamefont {Wardell}}, \bibinfo
  {author} {\bibfnamefont {J.}~\bibnamefont {Miller}},\ and\ \bibinfo {author}
  {\bibfnamefont {L.}~\bibnamefont {Durkan}},\ }\href
  {https://doi.org/10.1103/PhysRevLett.127.151102} {\bibfield  {journal}
  {\bibinfo  {journal} {Phys. Rev. Lett.}\ }\textbf {\bibinfo {volume} {127}},\
  \bibinfo {pages} {151102} (\bibinfo {year} {2021})},\ \Eprint
  {https://arxiv.org/abs/2107.01298} {arXiv:2107.01298 [gr-qc]} \BibitemShut
  {NoStop}%
\bibitem [{\citenamefont {Barack}\ and\ \citenamefont
  {Pound}(2019)}]{Barack:2018yvs}%
  \BibitemOpen
  \bibfield  {author} {\bibinfo {author} {\bibfnamefont {L.}~\bibnamefont
  {Barack}}\ and\ \bibinfo {author} {\bibfnamefont {A.}~\bibnamefont {Pound}},\
  }\href {https://doi.org/10.1088/1361-6633/aae552} {\bibfield  {journal}
  {\bibinfo  {journal} {Rept. Prog. Phys.}\ }\textbf {\bibinfo {volume} {82}},\
  \bibinfo {pages} {016904} (\bibinfo {year} {2019})},\ \Eprint
  {https://arxiv.org/abs/1805.10385} {arXiv:1805.10385 [gr-qc]} \BibitemShut
  {NoStop}%
\bibitem [{\citenamefont {Wardell}\ \emph {et~al.}(2023)\citenamefont
  {Wardell}, \citenamefont {Pound}, \citenamefont {Warburton}, \citenamefont
  {Miller}, \citenamefont {Durkan},\ and\ \citenamefont
  {Le~Tiec}}]{Wardell:2021fyy}%
  \BibitemOpen
  \bibfield  {author} {\bibinfo {author} {\bibfnamefont {B.}~\bibnamefont
  {Wardell}}, \bibinfo {author} {\bibfnamefont {A.}~\bibnamefont {Pound}},
  \bibinfo {author} {\bibfnamefont {N.}~\bibnamefont {Warburton}}, \bibinfo
  {author} {\bibfnamefont {J.}~\bibnamefont {Miller}}, \bibinfo {author}
  {\bibfnamefont {L.}~\bibnamefont {Durkan}},\ and\ \bibinfo {author}
  {\bibfnamefont {A.}~\bibnamefont {Le~Tiec}},\ }\href
  {https://doi.org/10.1103/PhysRevLett.130.241402} {\bibfield  {journal}
  {\bibinfo  {journal} {Phys. Rev. Lett.}\ }\textbf {\bibinfo {volume} {130}},\
  \bibinfo {pages} {241402} (\bibinfo {year} {2023})},\ \Eprint
  {https://arxiv.org/abs/2112.12265} {arXiv:2112.12265 [gr-qc]} \BibitemShut
  {NoStop}%
\bibitem [{\citenamefont {Pound}\ \emph {et~al.}(2020)\citenamefont {Pound},
  \citenamefont {Wardell}, \citenamefont {Warburton},\ and\ \citenamefont
  {Miller}}]{Pound:2019lzj}%
  \BibitemOpen
  \bibfield  {author} {\bibinfo {author} {\bibfnamefont {A.}~\bibnamefont
  {Pound}}, \bibinfo {author} {\bibfnamefont {B.}~\bibnamefont {Wardell}},
  \bibinfo {author} {\bibfnamefont {N.}~\bibnamefont {Warburton}},\ and\
  \bibinfo {author} {\bibfnamefont {J.}~\bibnamefont {Miller}},\ }\href
  {https://doi.org/10.1103/PhysRevLett.124.021101} {\bibfield  {journal}
  {\bibinfo  {journal} {Phys. Rev. Lett.}\ }\textbf {\bibinfo {volume} {124}},\
  \bibinfo {pages} {021101} (\bibinfo {year} {2020})},\ \Eprint
  {https://arxiv.org/abs/1908.07419} {arXiv:1908.07419 [gr-qc]} \BibitemShut
  {NoStop}%
\bibitem [{\citenamefont {Zhang}\ \emph
  {et~al.}(2023{\natexlab{b}})\citenamefont {Zhang}, \citenamefont {Gong},
  \citenamefont {Liang},\ and\ \citenamefont {Wang}}]{Zhang:2022rfr}%
  \BibitemOpen
  \bibfield  {author} {\bibinfo {author} {\bibfnamefont {C.}~\bibnamefont
  {Zhang}}, \bibinfo {author} {\bibfnamefont {Y.}~\bibnamefont {Gong}},
  \bibinfo {author} {\bibfnamefont {D.}~\bibnamefont {Liang}},\ and\ \bibinfo
  {author} {\bibfnamefont {B.}~\bibnamefont {Wang}},\ }\href
  {https://doi.org/10.1088/1475-7516/2023/06/054} {\bibfield  {journal}
  {\bibinfo  {journal} {JCAP}\ }\textbf {\bibinfo {volume} {06}},\ \bibinfo
  {pages} {054}},\ \Eprint {https://arxiv.org/abs/2210.11121} {arXiv:2210.11121
  [gr-qc]} \BibitemShut {NoStop}%
\bibitem [{\citenamefont {Roy}\ \emph {et~al.}(2026)\citenamefont {Roy},
  \citenamefont {K{\"u}chler}, \citenamefont {Pound},\ and\ \citenamefont
  {Panosso~Macedo}}]{Roy:2025kra}%
  \BibitemOpen
  \bibfield  {author} {\bibinfo {author} {\bibfnamefont {A.}~\bibnamefont
  {Roy}}, \bibinfo {author} {\bibfnamefont {L.}~\bibnamefont {K{\"u}chler}},
  \bibinfo {author} {\bibfnamefont {A.}~\bibnamefont {Pound}},\ and\ \bibinfo
  {author} {\bibfnamefont {R.}~\bibnamefont {Panosso~Macedo}},\ }\href
  {https://doi.org/10.1103/7zjr-l5p8} {\bibfield  {journal} {\bibinfo
  {journal} {Phys. Rev. Lett.}\ }\textbf {\bibinfo {volume} {136}},\ \bibinfo
  {pages} {251404} (\bibinfo {year} {2026})},\ \Eprint
  {https://arxiv.org/abs/2510.11793} {arXiv:2510.11793 [gr-qc]} \BibitemShut
  {NoStop}%
\bibitem [{\citenamefont {Warburton}\ and\ \citenamefont
  {Barack}(2010)}]{Warburton:2010eq}%
  \BibitemOpen
  \bibfield  {author} {\bibinfo {author} {\bibfnamefont {N.}~\bibnamefont
  {Warburton}}\ and\ \bibinfo {author} {\bibfnamefont {L.}~\bibnamefont
  {Barack}},\ }\href {https://doi.org/10.1103/PhysRevD.81.084039} {\bibfield
  {journal} {\bibinfo  {journal} {Phys. Rev. D}\ }\textbf {\bibinfo {volume}
  {81}},\ \bibinfo {pages} {084039} (\bibinfo {year} {2010})},\ \Eprint
  {https://arxiv.org/abs/1003.1860} {arXiv:1003.1860 [gr-qc]} \BibitemShut
  {NoStop}%
\bibitem [{\citenamefont {Warburton}\ and\ \citenamefont
  {Barack}(2011)}]{Warburton:2011hp}%
  \BibitemOpen
  \bibfield  {author} {\bibinfo {author} {\bibfnamefont {N.}~\bibnamefont
  {Warburton}}\ and\ \bibinfo {author} {\bibfnamefont {L.}~\bibnamefont
  {Barack}},\ }\href {https://doi.org/10.1103/PhysRevD.83.124038} {\bibfield
  {journal} {\bibinfo  {journal} {Phys. Rev. D}\ }\textbf {\bibinfo {volume}
  {83}},\ \bibinfo {pages} {124038} (\bibinfo {year} {2011})},\ \Eprint
  {https://arxiv.org/abs/1103.0287} {arXiv:1103.0287 [gr-qc]} \BibitemShut
  {NoStop}%
\bibitem [{\citenamefont {Warburton}(2015)}]{Warburton:2014bya}%
  \BibitemOpen
  \bibfield  {author} {\bibinfo {author} {\bibfnamefont {N.}~\bibnamefont
  {Warburton}},\ }\href {https://doi.org/10.1103/PhysRevD.91.024045} {\bibfield
   {journal} {\bibinfo  {journal} {Phys. Rev. D}\ }\textbf {\bibinfo {volume}
  {91}},\ \bibinfo {pages} {024045} (\bibinfo {year} {2015})},\ \Eprint
  {https://arxiv.org/abs/1408.2885} {arXiv:1408.2885 [gr-qc]} \BibitemShut
  {NoStop}%
\bibitem [{\citenamefont {Nasipak}\ \emph {et~al.}(2019)\citenamefont
  {Nasipak}, \citenamefont {Osburn},\ and\ \citenamefont
  {Evans}}]{Nasipak:2019hxh}%
  \BibitemOpen
  \bibfield  {author} {\bibinfo {author} {\bibfnamefont {Z.}~\bibnamefont
  {Nasipak}}, \bibinfo {author} {\bibfnamefont {T.}~\bibnamefont {Osburn}},\
  and\ \bibinfo {author} {\bibfnamefont {C.~R.}\ \bibnamefont {Evans}},\ }\href
  {https://doi.org/10.1103/PhysRevD.100.064008} {\bibfield  {journal} {\bibinfo
   {journal} {Phys. Rev. D}\ }\textbf {\bibinfo {volume} {100}},\ \bibinfo
  {pages} {064008} (\bibinfo {year} {2019})},\ \Eprint
  {https://arxiv.org/abs/1905.13237} {arXiv:1905.13237 [gr-qc]} \BibitemShut
  {NoStop}%
\bibitem [{\citenamefont {Guo}\ \emph {et~al.}(2026)\citenamefont {Guo},
  \citenamefont {Liang},\ and\ \citenamefont {Shao}}]{Guo:2026tmq}%
  \BibitemOpen
  \bibfield  {author} {\bibinfo {author} {\bibfnamefont {H.}~\bibnamefont
  {Guo}}, \bibinfo {author} {\bibfnamefont {D.}~\bibnamefont {Liang}},\ and\
  \bibinfo {author} {\bibfnamefont {L.}~\bibnamefont {Shao}},\ }\href@noop {}
  {\  (\bibinfo {year} {2026})},\ \Eprint {https://arxiv.org/abs/2612.14715}
  {arXiv:2612.14715 [gr-qc]} \BibitemShut {NoStop}%
\bibitem [{\citenamefont {Spiers}\ \emph {et~al.}(2024)\citenamefont {Spiers},
  \citenamefont {Maselli},\ and\ \citenamefont {Sotiriou}}]{Spiers:2023cva}%
  \BibitemOpen
  \bibfield  {author} {\bibinfo {author} {\bibfnamefont {A.}~\bibnamefont
  {Spiers}}, \bibinfo {author} {\bibfnamefont {A.}~\bibnamefont {Maselli}},\
  and\ \bibinfo {author} {\bibfnamefont {T.~P.}\ \bibnamefont {Sotiriou}},\
  }\href {https://doi.org/10.1103/PhysRevD.109.064022} {\bibfield  {journal}
  {\bibinfo  {journal} {Phys. Rev. D}\ }\textbf {\bibinfo {volume} {109}},\
  \bibinfo {pages} {064022} (\bibinfo {year} {2024})},\ \Eprint
  {https://arxiv.org/abs/2310.02315} {arXiv:2310.02315 [gr-qc]} \BibitemShut
  {NoStop}%
\bibitem [{\citenamefont {Lestingi}\ \emph {et~al.}()\citenamefont {Lestingi},
  \citenamefont {Sotiriou}, \citenamefont {Spiers},\ and\ \citenamefont
  {Maselli}}]{Lestingi:2026inprep}%
  \BibitemOpen
  \bibfield  {author} {\bibinfo {author} {\bibfnamefont {J.}~\bibnamefont
  {Lestingi}}, \bibinfo {author} {\bibfnamefont {T.~P.}\ \bibnamefont
  {Sotiriou}}, \bibinfo {author} {\bibfnamefont {A.}~\bibnamefont {Spiers}},\
  and\ \bibinfo {author} {\bibfnamefont {A.}~\bibnamefont {Maselli}},\
  }\href@noop {} {\ }\bibinfo {note} {In preparation}\BibitemShut {NoStop}%
\bibitem [{\citenamefont {Speri}\ \emph
  {et~al.}(2026{\natexlab{b}})\citenamefont {Speri}, \citenamefont {Barsanti},
  \citenamefont {Maselli}, \citenamefont {Sotiriou}, \citenamefont {Warburton},
  \citenamefont {van~de Meent}, \citenamefont {Chua}, \citenamefont {Burke},\
  and\ \citenamefont {Gair}}]{Speri:2024qak}%
  \BibitemOpen
  \bibfield  {author} {\bibinfo {author} {\bibfnamefont {L.}~\bibnamefont
  {Speri}}, \bibinfo {author} {\bibfnamefont {S.}~\bibnamefont {Barsanti}},
  \bibinfo {author} {\bibfnamefont {A.}~\bibnamefont {Maselli}}, \bibinfo
  {author} {\bibfnamefont {T.~P.}\ \bibnamefont {Sotiriou}}, \bibinfo {author}
  {\bibfnamefont {N.}~\bibnamefont {Warburton}}, \bibinfo {author}
  {\bibfnamefont {M.}~\bibnamefont {van~de Meent}}, \bibinfo {author}
  {\bibfnamefont {A.~J.~K.}\ \bibnamefont {Chua}}, \bibinfo {author}
  {\bibfnamefont {O.}~\bibnamefont {Burke}},\ and\ \bibinfo {author}
  {\bibfnamefont {J.}~\bibnamefont {Gair}},\ }\href
  {https://doi.org/10.1103/cnhz-6zlk} {\bibfield  {journal} {\bibinfo
  {journal} {Phys. Rev. D}\ }\textbf {\bibinfo {volume} {113}},\ \bibinfo
  {pages} {023036} (\bibinfo {year} {2026}{\natexlab{b}})},\ \Eprint
  {https://arxiv.org/abs/2406.07607} {arXiv:2406.07607 [gr-qc]} \BibitemShut
  {NoStop}%
\bibitem [{\citenamefont {Gliorio}\ \emph
  {et~al.}(2026{\natexlab{a}})\citenamefont {Gliorio}, \citenamefont
  {Barsanti}, \citenamefont {Maselli}, \citenamefont {Sotiriou}, \citenamefont
  {Speri},\ and\ \citenamefont {Tissino}}]{Gliorio:2026hou}%
  \BibitemOpen
  \bibfield  {author} {\bibinfo {author} {\bibfnamefont {S.}~\bibnamefont
  {Gliorio}}, \bibinfo {author} {\bibfnamefont {S.}~\bibnamefont {Barsanti}},
  \bibinfo {author} {\bibfnamefont {A.}~\bibnamefont {Maselli}}, \bibinfo
  {author} {\bibfnamefont {T.~P.}\ \bibnamefont {Sotiriou}}, \bibinfo {author}
  {\bibfnamefont {L.}~\bibnamefont {Speri}},\ and\ \bibinfo {author}
  {\bibfnamefont {J.}~\bibnamefont {Tissino}},\ }\href@noop {} {\  (\bibinfo
  {year} {2026}{\natexlab{a}})},\ \Eprint {https://arxiv.org/abs/2612.02597}
  {arXiv:2612.02597 [gr-qc]} \BibitemShut {NoStop}%
\bibitem [{\citenamefont {Gliorio}\ \emph
  {et~al.}(2026{\natexlab{b}})\citenamefont {Gliorio}, \citenamefont
  {Della~Rocca}, \citenamefont {Barsanti}, \citenamefont {Gualtieri},
  \citenamefont {Maselli},\ and\ \citenamefont {Sotiriou}}]{Gliorio:2026yvh}%
  \BibitemOpen
  \bibfield  {author} {\bibinfo {author} {\bibfnamefont {S.}~\bibnamefont
  {Gliorio}}, \bibinfo {author} {\bibfnamefont {M.}~\bibnamefont
  {Della~Rocca}}, \bibinfo {author} {\bibfnamefont {S.}~\bibnamefont
  {Barsanti}}, \bibinfo {author} {\bibfnamefont {L.}~\bibnamefont {Gualtieri}},
  \bibinfo {author} {\bibfnamefont {A.}~\bibnamefont {Maselli}},\ and\ \bibinfo
  {author} {\bibfnamefont {T.~P.}\ \bibnamefont {Sotiriou}},\ }\href
  {https://doi.org/10.1103/b3lv-8r4p} {\bibfield  {journal} {\bibinfo
  {journal} {Phys. Rev. D}\ }\textbf {\bibinfo {volume} {114}},\ \bibinfo
  {pages} {064003} (\bibinfo {year} {2026}{\natexlab{b}})},\ \Eprint
  {https://arxiv.org/abs/2603.10116} {arXiv:2603.10116 [gr-qc]} \BibitemShut
  {NoStop}%
\bibitem [{\citenamefont {Khalvati}\ \emph {et~al.}(2025)\citenamefont
  {Khalvati}, \citenamefont {Santini}, \citenamefont {Duque}, \citenamefont
  {Speri}, \citenamefont {Gair}, \citenamefont {Yang},\ and\ \citenamefont
  {Brito}}]{Khalvati:2024tzz}%
  \BibitemOpen
  \bibfield  {author} {\bibinfo {author} {\bibfnamefont {H.}~\bibnamefont
  {Khalvati}}, \bibinfo {author} {\bibfnamefont {A.}~\bibnamefont {Santini}},
  \bibinfo {author} {\bibfnamefont {F.}~\bibnamefont {Duque}}, \bibinfo
  {author} {\bibfnamefont {L.}~\bibnamefont {Speri}}, \bibinfo {author}
  {\bibfnamefont {J.}~\bibnamefont {Gair}}, \bibinfo {author} {\bibfnamefont
  {H.}~\bibnamefont {Yang}},\ and\ \bibinfo {author} {\bibfnamefont
  {R.}~\bibnamefont {Brito}},\ }\href
  {https://doi.org/10.1103/PhysRevD.111.082010} {\bibfield  {journal} {\bibinfo
   {journal} {Phys. Rev. D}\ }\textbf {\bibinfo {volume} {111}},\ \bibinfo
  {pages} {082010} (\bibinfo {year} {2025})},\ \Eprint
  {https://arxiv.org/abs/2410.17310} {arXiv:2410.17310 [gr-qc]} \BibitemShut
  {NoStop}%
\bibitem [{\citenamefont {Barsanti}\ \emph {et~al.}(2026)\citenamefont
  {Barsanti}, \citenamefont {Burke}, \citenamefont {Maselli}, \citenamefont
  {Sotiriou}, \citenamefont {Spiers},\ and\ \citenamefont
  {Warburton}}]{Barsanti:2026ulr}%
  \BibitemOpen
  \bibfield  {author} {\bibinfo {author} {\bibfnamefont {S.}~\bibnamefont
  {Barsanti}}, \bibinfo {author} {\bibfnamefont {O.}~\bibnamefont {Burke}},
  \bibinfo {author} {\bibfnamefont {A.}~\bibnamefont {Maselli}}, \bibinfo
  {author} {\bibfnamefont {T.~P.}\ \bibnamefont {Sotiriou}}, \bibinfo {author}
  {\bibfnamefont {A.}~\bibnamefont {Spiers}},\ and\ \bibinfo {author}
  {\bibfnamefont {N.}~\bibnamefont {Warburton}},\ }\href@noop {} {\  (\bibinfo
  {year} {2026})},\ \Eprint {https://arxiv.org/abs/2607.09310}
  {arXiv:2607.09310 [gr-qc]} \BibitemShut {NoStop}%
\bibitem [{\citenamefont {Kejriwal}\ \emph {et~al.}(2024)\citenamefont
  {Kejriwal}, \citenamefont {Speri},\ and\ \citenamefont
  {Chua}}]{Kejriwal:2023djc}%
  \BibitemOpen
  \bibfield  {author} {\bibinfo {author} {\bibfnamefont {S.}~\bibnamefont
  {Kejriwal}}, \bibinfo {author} {\bibfnamefont {L.}~\bibnamefont {Speri}},\
  and\ \bibinfo {author} {\bibfnamefont {A.~J.~K.}\ \bibnamefont {Chua}},\
  }\href {https://doi.org/10.1103/PhysRevD.110.084060} {\bibfield  {journal}
  {\bibinfo  {journal} {Phys. Rev. D}\ }\textbf {\bibinfo {volume} {110}},\
  \bibinfo {pages} {084060} (\bibinfo {year} {2024})},\ \Eprint
  {https://arxiv.org/abs/2312.13028} {arXiv:2312.13028 [gr-qc]} \BibitemShut
  {NoStop}%
\bibitem [{\citenamefont {Kejriwal}\ \emph
  {et~al.}(2026{\natexlab{a}})\citenamefont {Kejriwal}, \citenamefont
  {Barausse},\ and\ \citenamefont {Chua}}]{Kejriwal:2025jao}%
  \BibitemOpen
  \bibfield  {author} {\bibinfo {author} {\bibfnamefont {S.}~\bibnamefont
  {Kejriwal}}, \bibinfo {author} {\bibfnamefont {E.}~\bibnamefont {Barausse}},\
  and\ \bibinfo {author} {\bibfnamefont {A.~J.~K.}\ \bibnamefont {Chua}},\
  }\href {https://doi.org/10.1103/rnvp-jbj4} {\bibfield  {journal} {\bibinfo
  {journal} {Phys. Rev. D}\ }\textbf {\bibinfo {volume} {113}},\ \bibinfo
  {pages} {064001} (\bibinfo {year} {2026}{\natexlab{a}})},\ \Eprint
  {https://arxiv.org/abs/2510.17398} {arXiv:2510.17398 [gr-qc]} \BibitemShut
  {NoStop}%
\bibitem [{\citenamefont {Saravani}\ and\ \citenamefont
  {Sotiriou}(2019)}]{Saravani:2019xwx}%
  \BibitemOpen
  \bibfield  {author} {\bibinfo {author} {\bibfnamefont {M.}~\bibnamefont
  {Saravani}}\ and\ \bibinfo {author} {\bibfnamefont {T.~P.}\ \bibnamefont
  {Sotiriou}},\ }\href {https://doi.org/10.1103/PhysRevD.99.124004} {\bibfield
  {journal} {\bibinfo  {journal} {Phys. Rev. D}\ }\textbf {\bibinfo {volume}
  {99}},\ \bibinfo {pages} {124004} (\bibinfo {year} {2019})},\ \Eprint
  {https://arxiv.org/abs/1903.02055} {arXiv:1903.02055 [gr-qc]} \BibitemShut
  {NoStop}%
\bibitem [{\citenamefont {Eardley}(1975)}]{Eardley:1975fgi}%
  \BibitemOpen
  \bibfield  {author} {\bibinfo {author} {\bibfnamefont {D.~M.}\ \bibnamefont
  {Eardley}},\ }\bibfield  {journal} {\bibinfo  {journal} {Astrophys. J.}\
  }\textbf {\bibinfo {volume} {196}},\ \href {https://doi.org/10.1086/181744}
  {10.1086/181744} (\bibinfo {year} {1975})\BibitemShut {NoStop}%
\bibitem [{\citenamefont {Damour}\ and\ \citenamefont
  {Esposito-Farese}(1992)}]{Damour:1992we}%
  \BibitemOpen
  \bibfield  {author} {\bibinfo {author} {\bibfnamefont {T.}~\bibnamefont
  {Damour}}\ and\ \bibinfo {author} {\bibfnamefont {G.}~\bibnamefont
  {Esposito-Farese}},\ }\href {https://doi.org/10.1088/0264-9381/9/9/015}
  {\bibfield  {journal} {\bibinfo  {journal} {Class. Quant. Grav.}\ }\textbf
  {\bibinfo {volume} {9}},\ \bibinfo {pages} {2093} (\bibinfo {year}
  {1992})}\BibitemShut {NoStop}%
\bibitem [{\citenamefont {Juli{\'e}}(2018)}]{Julie:2017ucp}%
  \BibitemOpen
  \bibfield  {author} {\bibinfo {author} {\bibfnamefont {F.-L.}\ \bibnamefont
  {Juli{\'e}}},\ }\href {https://doi.org/10.1103/PhysRevD.97.024047} {\bibfield
   {journal} {\bibinfo  {journal} {Phys. Rev. D}\ }\textbf {\bibinfo {volume}
  {97}},\ \bibinfo {pages} {024047} (\bibinfo {year} {2018})},\ \Eprint
  {https://arxiv.org/abs/1709.09742} {arXiv:1709.09742 [gr-qc]} \BibitemShut
  {NoStop}%
\bibitem [{\citenamefont {Nair}\ \emph {et~al.}(2019)\citenamefont {Nair},
  \citenamefont {Perkins}, \citenamefont {Silva},\ and\ \citenamefont
  {Yunes}}]{Nair:2019iur}%
  \BibitemOpen
  \bibfield  {author} {\bibinfo {author} {\bibfnamefont {R.}~\bibnamefont
  {Nair}}, \bibinfo {author} {\bibfnamefont {S.}~\bibnamefont {Perkins}},
  \bibinfo {author} {\bibfnamefont {H.~O.}\ \bibnamefont {Silva}},\ and\
  \bibinfo {author} {\bibfnamefont {N.}~\bibnamefont {Yunes}},\ }\href
  {https://doi.org/10.1103/PhysRevLett.123.191101} {\bibfield  {journal}
  {\bibinfo  {journal} {Phys. Rev. Lett.}\ }\textbf {\bibinfo {volume} {123}},\
  \bibinfo {pages} {191101} (\bibinfo {year} {2019})},\ \Eprint
  {https://arxiv.org/abs/1905.00870} {arXiv:1905.00870 [gr-qc]} \BibitemShut
  {NoStop}%
\bibitem [{\citenamefont {Silva}\ \emph {et~al.}(2021)\citenamefont {Silva},
  \citenamefont {Holgado}, \citenamefont {C{\'a}rdenas-Avenda{\~n}o},\ and\
  \citenamefont {Yunes}}]{Silva:2020acr}%
  \BibitemOpen
  \bibfield  {author} {\bibinfo {author} {\bibfnamefont {H.~O.}\ \bibnamefont
  {Silva}}, \bibinfo {author} {\bibfnamefont {A.~M.}\ \bibnamefont {Holgado}},
  \bibinfo {author} {\bibfnamefont {A.}~\bibnamefont
  {C{\'a}rdenas-Avenda{\~n}o}},\ and\ \bibinfo {author} {\bibfnamefont
  {N.}~\bibnamefont {Yunes}},\ }\href
  {https://doi.org/10.1103/PhysRevLett.126.181101} {\bibfield  {journal}
  {\bibinfo  {journal} {Phys. Rev. Lett.}\ }\textbf {\bibinfo {volume} {126}},\
  \bibinfo {pages} {181101} (\bibinfo {year} {2021})},\ \Eprint
  {https://arxiv.org/abs/2004.01253} {arXiv:2004.01253 [gr-qc]} \BibitemShut
  {NoStop}%
\bibitem [{\citenamefont {Saffer}\ and\ \citenamefont
  {Yagi}(2021)}]{Saffer:2021gak}%
  \BibitemOpen
  \bibfield  {author} {\bibinfo {author} {\bibfnamefont {A.}~\bibnamefont
  {Saffer}}\ and\ \bibinfo {author} {\bibfnamefont {K.}~\bibnamefont {Yagi}},\
  }\href {https://doi.org/10.1103/PhysRevD.104.124052} {\bibfield  {journal}
  {\bibinfo  {journal} {Phys. Rev. D}\ }\textbf {\bibinfo {volume} {104}},\
  \bibinfo {pages} {124052} (\bibinfo {year} {2021})},\ \Eprint
  {https://arxiv.org/abs/2110.02997} {arXiv:2110.02997 [gr-qc]} \BibitemShut
  {NoStop}%
\bibitem [{\citenamefont {Lyu}\ \emph {et~al.}(2022)\citenamefont {Lyu},
  \citenamefont {Jiang},\ and\ \citenamefont {Yagi}}]{Lyu:2022gdr}%
  \BibitemOpen
  \bibfield  {author} {\bibinfo {author} {\bibfnamefont {Z.}~\bibnamefont
  {Lyu}}, \bibinfo {author} {\bibfnamefont {N.}~\bibnamefont {Jiang}},\ and\
  \bibinfo {author} {\bibfnamefont {K.}~\bibnamefont {Yagi}},\ }\href
  {https://doi.org/10.1103/PhysRevD.105.064001} {\bibfield  {journal} {\bibinfo
   {journal} {Phys. Rev. D}\ }\textbf {\bibinfo {volume} {105}},\ \bibinfo
  {pages} {064001} (\bibinfo {year} {2022})},\ \bibinfo {note} {[Erratum:
  Phys.Rev.D 106, 069901 (2022), Erratum: Phys.Rev.D 106, 069901 (2022)]},\
  \Eprint {https://arxiv.org/abs/2201.02543} {arXiv:2201.02543 [gr-qc]}
  \BibitemShut {NoStop}%
\bibitem [{\citenamefont {Gao}\ \emph {et~al.}(2024)\citenamefont {Gao},
  \citenamefont {Tang}, \citenamefont {Wang}, \citenamefont {Yan},\ and\
  \citenamefont {Fan}}]{Gao:2024rel}%
  \BibitemOpen
  \bibfield  {author} {\bibinfo {author} {\bibfnamefont {B.}~\bibnamefont
  {Gao}}, \bibinfo {author} {\bibfnamefont {S.-P.}\ \bibnamefont {Tang}},
  \bibinfo {author} {\bibfnamefont {H.-T.}\ \bibnamefont {Wang}}, \bibinfo
  {author} {\bibfnamefont {J.}~\bibnamefont {Yan}},\ and\ \bibinfo {author}
  {\bibfnamefont {Y.-Z.}\ \bibnamefont {Fan}},\ }\href
  {https://doi.org/10.1103/PhysRevD.110.044022} {\bibfield  {journal} {\bibinfo
   {journal} {Phys. Rev. D}\ }\textbf {\bibinfo {volume} {110}},\ \bibinfo
  {pages} {044022} (\bibinfo {year} {2024})},\ \Eprint
  {https://arxiv.org/abs/2405.13279} {arXiv:2405.13279 [gr-qc]} \BibitemShut
  {NoStop}%
\bibitem [{\citenamefont {S{\"a}nger}\ \emph {et~al.}(2026)\citenamefont
  {S{\"a}nger} \emph {et~al.}}]{Sanger:2024axs}%
  \BibitemOpen
  \bibfield  {author} {\bibinfo {author} {\bibfnamefont {E.~M.}\ \bibnamefont
  {S{\"a}nger}} \emph {et~al.},\ }\href {https://doi.org/10.1103/r43k-51yq}
  {\bibfield  {journal} {\bibinfo  {journal} {Phys. Rev. D}\ }\textbf {\bibinfo
  {volume} {113}},\ \bibinfo {pages} {084070} (\bibinfo {year} {2026})},\
  \Eprint {https://arxiv.org/abs/2406.03568} {arXiv:2406.03568 [gr-qc]}
  \BibitemShut {NoStop}%
\bibitem [{\citenamefont {Chase}(1970)}]{Chase:1970omy}%
  \BibitemOpen
  \bibfield  {author} {\bibinfo {author} {\bibfnamefont {J.~E.}\ \bibnamefont
  {Chase}},\ }\href {https://doi.org/10.1007/BF01646635} {\bibfield  {journal}
  {\bibinfo  {journal} {Commun. Math. Phys.}\ }\textbf {\bibinfo {volume}
  {19}},\ \bibinfo {pages} {276} (\bibinfo {year} {1970})}\BibitemShut
  {NoStop}%
\bibitem [{\citenamefont {Hawking}(1972)}]{Hawking:1972qk}%
  \BibitemOpen
  \bibfield  {author} {\bibinfo {author} {\bibfnamefont {S.~W.}\ \bibnamefont
  {Hawking}},\ }\href {https://doi.org/10.1007/BF01877518} {\bibfield
  {journal} {\bibinfo  {journal} {Commun. Math. Phys.}\ }\textbf {\bibinfo
  {volume} {25}},\ \bibinfo {pages} {167} (\bibinfo {year} {1972})}\BibitemShut
  {NoStop}%
\bibitem [{\citenamefont {Bekenstein}(1995)}]{Bekenstein:1995un}%
  \BibitemOpen
  \bibfield  {author} {\bibinfo {author} {\bibfnamefont {J.~D.}\ \bibnamefont
  {Bekenstein}},\ }\href {https://doi.org/10.1103/PhysRevD.51.R6608} {\bibfield
   {journal} {\bibinfo  {journal} {Phys. Rev. D}\ }\textbf {\bibinfo {volume}
  {51}},\ \bibinfo {pages} {R6608} (\bibinfo {year} {1995})}\BibitemShut
  {NoStop}%
\bibitem [{\citenamefont {Sotiriou}\ and\ \citenamefont
  {Faraoni}(2012)}]{Sotiriou:2011dz}%
  \BibitemOpen
  \bibfield  {author} {\bibinfo {author} {\bibfnamefont {T.~P.}\ \bibnamefont
  {Sotiriou}}\ and\ \bibinfo {author} {\bibfnamefont {V.}~\bibnamefont
  {Faraoni}},\ }\href {https://doi.org/10.1103/PhysRevLett.108.081103}
  {\bibfield  {journal} {\bibinfo  {journal} {Phys. Rev. Lett.}\ }\textbf
  {\bibinfo {volume} {108}},\ \bibinfo {pages} {081103} (\bibinfo {year}
  {2012})},\ \Eprint {https://arxiv.org/abs/1109.6324} {arXiv:1109.6324
  [gr-qc]} \BibitemShut {NoStop}%
\bibitem [{\citenamefont {Arvanitaki}\ and\ \citenamefont
  {Dubovsky}(2011)}]{Arvanitaki:2010sy}%
  \BibitemOpen
  \bibfield  {author} {\bibinfo {author} {\bibfnamefont {A.}~\bibnamefont
  {Arvanitaki}}\ and\ \bibinfo {author} {\bibfnamefont {S.}~\bibnamefont
  {Dubovsky}},\ }\href {https://doi.org/10.1103/PhysRevD.83.044026} {\bibfield
  {journal} {\bibinfo  {journal} {Phys. Rev. D}\ }\textbf {\bibinfo {volume}
  {83}},\ \bibinfo {pages} {044026} (\bibinfo {year} {2011})},\ \Eprint
  {https://arxiv.org/abs/1004.3558} {arXiv:1004.3558 [hep-th]} \BibitemShut
  {NoStop}%
\bibitem [{\citenamefont {Brito}\ \emph
  {et~al.}(2015{\natexlab{a}})\citenamefont {Brito}, \citenamefont {Cardoso},\
  and\ \citenamefont {Pani}}]{Brito:2015oca}%
  \BibitemOpen
  \bibfield  {author} {\bibinfo {author} {\bibfnamefont {R.}~\bibnamefont
  {Brito}}, \bibinfo {author} {\bibfnamefont {V.}~\bibnamefont {Cardoso}},\
  and\ \bibinfo {author} {\bibfnamefont {P.}~\bibnamefont {Pani}},\ }\href
  {https://doi.org/10.1007/978-3-319-19000-6} {\bibfield  {journal} {\bibinfo
  {journal} {Lect. Notes Phys.}\ }\textbf {\bibinfo {volume} {906}},\ \bibinfo
  {pages} {pp.1} (\bibinfo {year} {2015}{\natexlab{a}})},\ \Eprint
  {https://arxiv.org/abs/1501.06570} {arXiv:1501.06570 [gr-qc]} \BibitemShut
  {NoStop}%
\bibitem [{\citenamefont {Brito}\ \emph
  {et~al.}(2015{\natexlab{b}})\citenamefont {Brito}, \citenamefont {Cardoso},\
  and\ \citenamefont {Pani}}]{Brito:2014wla}%
  \BibitemOpen
  \bibfield  {author} {\bibinfo {author} {\bibfnamefont {R.}~\bibnamefont
  {Brito}}, \bibinfo {author} {\bibfnamefont {V.}~\bibnamefont {Cardoso}},\
  and\ \bibinfo {author} {\bibfnamefont {P.}~\bibnamefont {Pani}},\ }\href
  {https://doi.org/10.1088/0264-9381/32/13/134001} {\bibfield  {journal}
  {\bibinfo  {journal} {Class. Quant. Grav.}\ }\textbf {\bibinfo {volume}
  {32}},\ \bibinfo {pages} {134001} (\bibinfo {year} {2015}{\natexlab{b}})},\
  \Eprint {https://arxiv.org/abs/1411.0686} {arXiv:1411.0686 [gr-qc]}
  \BibitemShut {NoStop}%
\bibitem [{\citenamefont {Baryakhtar}\ \emph {et~al.}(2021)\citenamefont
  {Baryakhtar}, \citenamefont {Galanis}, \citenamefont {Lasenby},\ and\
  \citenamefont {Simon}}]{Baryakhtar:2020gao}%
  \BibitemOpen
  \bibfield  {author} {\bibinfo {author} {\bibfnamefont {M.}~\bibnamefont
  {Baryakhtar}}, \bibinfo {author} {\bibfnamefont {M.}~\bibnamefont {Galanis}},
  \bibinfo {author} {\bibfnamefont {R.}~\bibnamefont {Lasenby}},\ and\ \bibinfo
  {author} {\bibfnamefont {O.}~\bibnamefont {Simon}},\ }\href
  {https://doi.org/10.1103/PhysRevD.103.095019} {\bibfield  {journal} {\bibinfo
   {journal} {Phys. Rev. D}\ }\textbf {\bibinfo {volume} {103}},\ \bibinfo
  {pages} {095019} (\bibinfo {year} {2021})},\ \Eprint
  {https://arxiv.org/abs/2011.11646} {arXiv:2011.11646 [hep-ph]} \BibitemShut
  {NoStop}%
\bibitem [{\citenamefont {Wong}\ \emph {et~al.}(2019)\citenamefont {Wong},
  \citenamefont {Davis},\ and\ \citenamefont {Gregory}}]{Wong:2019yoc}%
  \BibitemOpen
  \bibfield  {author} {\bibinfo {author} {\bibfnamefont {L.~K.}\ \bibnamefont
  {Wong}}, \bibinfo {author} {\bibfnamefont {A.-C.}\ \bibnamefont {Davis}},\
  and\ \bibinfo {author} {\bibfnamefont {R.}~\bibnamefont {Gregory}},\ }\href
  {https://doi.org/10.1103/PhysRevD.100.024010} {\bibfield  {journal} {\bibinfo
   {journal} {Phys. Rev. D}\ }\textbf {\bibinfo {volume} {100}},\ \bibinfo
  {pages} {024010} (\bibinfo {year} {2019})},\ \Eprint
  {https://arxiv.org/abs/1903.07080} {arXiv:1903.07080 [hep-th]} \BibitemShut
  {NoStop}%
\bibitem [{\citenamefont {Dolan}(2007)}]{Dolan:2007mj}%
  \BibitemOpen
  \bibfield  {author} {\bibinfo {author} {\bibfnamefont {S.~R.}\ \bibnamefont
  {Dolan}},\ }\href {https://doi.org/10.1103/PhysRevD.76.084001} {\bibfield
  {journal} {\bibinfo  {journal} {Phys. Rev. D}\ }\textbf {\bibinfo {volume}
  {76}},\ \bibinfo {pages} {084001} (\bibinfo {year} {2007})},\ \Eprint
  {https://arxiv.org/abs/0705.2880} {arXiv:0705.2880 [gr-qc]} \BibitemShut
  {NoStop}%
\bibitem [{\citenamefont {Regge}\ and\ \citenamefont
  {Wheeler}(1957)}]{Regge:1957td}%
  \BibitemOpen
  \bibfield  {author} {\bibinfo {author} {\bibfnamefont {T.}~\bibnamefont
  {Regge}}\ and\ \bibinfo {author} {\bibfnamefont {J.~A.}\ \bibnamefont
  {Wheeler}},\ }\href {https://doi.org/10.1103/PhysRev.108.1063} {\bibfield
  {journal} {\bibinfo  {journal} {Phys. Rev.}\ }\textbf {\bibinfo {volume}
  {108}},\ \bibinfo {pages} {1063} (\bibinfo {year} {1957})}\BibitemShut
  {NoStop}%
\bibitem [{\citenamefont {Zerilli}(1970{\natexlab{a}})}]{Zerilli:1970wzz}%
  \BibitemOpen
  \bibfield  {author} {\bibinfo {author} {\bibfnamefont {F.~J.}\ \bibnamefont
  {Zerilli}},\ }\href {https://doi.org/10.1103/PhysRevD.2.2141} {\bibfield
  {journal} {\bibinfo  {journal} {Phys. Rev. D}\ }\textbf {\bibinfo {volume}
  {2}},\ \bibinfo {pages} {2141} (\bibinfo {year}
  {1970}{\natexlab{a}})}\BibitemShut {NoStop}%
\bibitem [{\citenamefont {Zerilli}(1970{\natexlab{b}})}]{Zerilli:1970se}%
  \BibitemOpen
  \bibfield  {author} {\bibinfo {author} {\bibfnamefont {F.~J.}\ \bibnamefont
  {Zerilli}},\ }\href {https://doi.org/10.1103/PhysRevLett.24.737} {\bibfield
  {journal} {\bibinfo  {journal} {Phys. Rev. Lett.}\ }\textbf {\bibinfo
  {volume} {24}},\ \bibinfo {pages} {737} (\bibinfo {year}
  {1970}{\natexlab{b}})}\BibitemShut {NoStop}%
\bibitem [{\citenamefont {Detweiler}\ and\ \citenamefont
  {Poisson}(2004)}]{Detweiler:2003ci}%
  \BibitemOpen
  \bibfield  {author} {\bibinfo {author} {\bibfnamefont {S.~L.}\ \bibnamefont
  {Detweiler}}\ and\ \bibinfo {author} {\bibfnamefont {E.}~\bibnamefont
  {Poisson}},\ }\href {https://doi.org/10.1103/PhysRevD.69.084019} {\bibfield
  {journal} {\bibinfo  {journal} {Phys. Rev. D}\ }\textbf {\bibinfo {volume}
  {69}},\ \bibinfo {pages} {084019} (\bibinfo {year} {2004})},\ \Eprint
  {https://arxiv.org/abs/gr-qc/0312010} {arXiv:gr-qc/0312010} \BibitemShut
  {NoStop}%
\bibitem [{\citenamefont {Martel}\ and\ \citenamefont
  {Poisson}(2005)}]{Martel:2005ir}%
  \BibitemOpen
  \bibfield  {author} {\bibinfo {author} {\bibfnamefont {K.}~\bibnamefont
  {Martel}}\ and\ \bibinfo {author} {\bibfnamefont {E.}~\bibnamefont
  {Poisson}},\ }\href {https://doi.org/10.1103/PhysRevD.71.104003} {\bibfield
  {journal} {\bibinfo  {journal} {Phys. Rev. D}\ }\textbf {\bibinfo {volume}
  {71}},\ \bibinfo {pages} {104003} (\bibinfo {year} {2005})},\ \Eprint
  {https://arxiv.org/abs/gr-qc/0502028} {arXiv:gr-qc/0502028} \BibitemShut
  {NoStop}%
\bibitem [{\citenamefont {Chua}\ \emph {et~al.}(2021)\citenamefont {Chua},
  \citenamefont {Katz}, \citenamefont {Warburton},\ and\ \citenamefont
  {Hughes}}]{Chua:2020stf}%
  \BibitemOpen
  \bibfield  {author} {\bibinfo {author} {\bibfnamefont {A.~J.~K.}\
  \bibnamefont {Chua}}, \bibinfo {author} {\bibfnamefont {M.~L.}\ \bibnamefont
  {Katz}}, \bibinfo {author} {\bibfnamefont {N.}~\bibnamefont {Warburton}},\
  and\ \bibinfo {author} {\bibfnamefont {S.~A.}\ \bibnamefont {Hughes}},\
  }\href {https://doi.org/10.1103/PhysRevLett.126.051102} {\bibfield  {journal}
  {\bibinfo  {journal} {Phys. Rev. Lett.}\ }\textbf {\bibinfo {volume} {126}},\
  \bibinfo {pages} {051102} (\bibinfo {year} {2021})},\ \Eprint
  {https://arxiv.org/abs/2008.06071} {arXiv:2008.06071 [gr-qc]} \BibitemShut
  {NoStop}%
\bibitem [{\citenamefont {Katz}\ \emph {et~al.}(2021)\citenamefont {Katz},
  \citenamefont {Chua}, \citenamefont {Speri}, \citenamefont {Warburton},\ and\
  \citenamefont {Hughes}}]{Katz:2021yft}%
  \BibitemOpen
  \bibfield  {author} {\bibinfo {author} {\bibfnamefont {M.~L.}\ \bibnamefont
  {Katz}}, \bibinfo {author} {\bibfnamefont {A.~J.~K.}\ \bibnamefont {Chua}},
  \bibinfo {author} {\bibfnamefont {L.}~\bibnamefont {Speri}}, \bibinfo
  {author} {\bibfnamefont {N.}~\bibnamefont {Warburton}},\ and\ \bibinfo
  {author} {\bibfnamefont {S.~A.}\ \bibnamefont {Hughes}},\ }\href
  {https://doi.org/10.1103/PhysRevD.104.064047} {\bibfield  {journal} {\bibinfo
   {journal} {Phys. Rev. D}\ }\textbf {\bibinfo {volume} {104}},\ \bibinfo
  {pages} {064047} (\bibinfo {year} {2021})},\ \Eprint
  {https://arxiv.org/abs/2104.04582} {arXiv:2104.04582 [gr-qc]} \BibitemShut
  {NoStop}%
\bibitem [{\citenamefont {Cutler}\ and\ \citenamefont
  {Flanagan}(1994)}]{Cutler:1994ys}%
  \BibitemOpen
  \bibfield  {author} {\bibinfo {author} {\bibfnamefont {C.}~\bibnamefont
  {Cutler}}\ and\ \bibinfo {author} {\bibfnamefont {{\'E}.~E.}\ \bibnamefont
  {Flanagan}},\ }\href@noop {} {\bibfield  {journal} {\bibinfo  {journal}
  {Phys. Rev. D}\ }\textbf {\bibinfo {volume} {49}},\ \bibinfo {pages} {2658}
  (\bibinfo {year} {1994})},\ \Eprint {https://arxiv.org/abs/gr-qc/9402014}
  {arXiv:gr-qc/9402014} \BibitemShut {NoStop}%
\bibitem [{\citenamefont {Barack}\ and\ \citenamefont
  {Cutler}(2004)}]{Barack:2003fp}%
  \BibitemOpen
  \bibfield  {author} {\bibinfo {author} {\bibfnamefont {L.}~\bibnamefont
  {Barack}}\ and\ \bibinfo {author} {\bibfnamefont {C.}~\bibnamefont
  {Cutler}},\ }\href {https://doi.org/10.1103/PhysRevD.69.082005} {\bibfield
  {journal} {\bibinfo  {journal} {Phys. Rev. D}\ }\textbf {\bibinfo {volume}
  {69}},\ \bibinfo {pages} {082005} (\bibinfo {year} {2004})},\ \Eprint
  {https://arxiv.org/abs/gr-qc/0310125} {arXiv:gr-qc/0310125} \BibitemShut
  {NoStop}%
\bibitem [{\citenamefont {Kejriwal}\ \emph
  {et~al.}(2026{\natexlab{b}})\citenamefont {Kejriwal}, \citenamefont {Burke},
  \citenamefont {Chapman-Bird},\ and\ \citenamefont
  {J.~K.~Chua}}]{Kejriwal_StableEMRIFisher_2026}%
  \BibitemOpen
  \bibfield  {author} {\bibinfo {author} {\bibfnamefont {S.}~\bibnamefont
  {Kejriwal}}, \bibinfo {author} {\bibfnamefont {O.}~\bibnamefont {Burke}},
  \bibinfo {author} {\bibfnamefont {C.}~\bibnamefont {Chapman-Bird}},\ and\
  \bibinfo {author} {\bibfnamefont {A.}~\bibnamefont {J.~K.~Chua}},\ }\href
  {https://doi.org/10.5281/zenodo.18778938} {\bibinfo {title}
  {Stableemrifisher}} (\bibinfo {year} {2026}{\natexlab{b}}),\ \bibinfo {note}
  {gitHub repository:
  \url{https://github.com/perturber/StableEMRIFisher}}\BibitemShut {NoStop}%
\bibitem [{\citenamefont {Cutler}\ and\ \citenamefont
  {Vallisneri}(2007)}]{Cutler:2007mi}%
  \BibitemOpen
  \bibfield  {author} {\bibinfo {author} {\bibfnamefont {C.}~\bibnamefont
  {Cutler}}\ and\ \bibinfo {author} {\bibfnamefont {M.}~\bibnamefont
  {Vallisneri}},\ }\href {https://doi.org/10.1103/PhysRevD.76.104018}
  {\bibfield  {journal} {\bibinfo  {journal} {Phys. Rev. D}\ }\textbf {\bibinfo
  {volume} {76}},\ \bibinfo {pages} {104018} (\bibinfo {year} {2007})},\
  \Eprint {https://arxiv.org/abs/0707.2982} {arXiv:0707.2982 [gr-qc]}
  \BibitemShut {NoStop}%
\bibitem [{\citenamefont {Gliorio}\ \emph {et~al.}(2025)\citenamefont
  {Gliorio}, \citenamefont {Berti}, \citenamefont {Maselli},\ and\
  \citenamefont {Speeney}}]{Gliorio:2025cbh}%
  \BibitemOpen
  \bibfield  {author} {\bibinfo {author} {\bibfnamefont {S.}~\bibnamefont
  {Gliorio}}, \bibinfo {author} {\bibfnamefont {E.}~\bibnamefont {Berti}},
  \bibinfo {author} {\bibfnamefont {A.}~\bibnamefont {Maselli}},\ and\ \bibinfo
  {author} {\bibfnamefont {N.}~\bibnamefont {Speeney}},\ }\href
  {https://doi.org/10.1103/dw6c-14pt} {\bibfield  {journal} {\bibinfo
  {journal} {Phys. Rev. D}\ }\textbf {\bibinfo {volume} {112}},\ \bibinfo
  {pages} {124050} (\bibinfo {year} {2025})},\ \Eprint
  {https://arxiv.org/abs/2503.16649} {arXiv:2503.16649 [gr-qc]} \BibitemShut
  {NoStop}%
\bibitem [{\citenamefont {Baumann}\ \emph {et~al.}(2020)\citenamefont
  {Baumann}, \citenamefont {Chia}, \citenamefont {Porto},\ and\ \citenamefont
  {Stout}}]{Baumann:2019ztm}%
  \BibitemOpen
  \bibfield  {author} {\bibinfo {author} {\bibfnamefont {D.}~\bibnamefont
  {Baumann}}, \bibinfo {author} {\bibfnamefont {H.~S.}\ \bibnamefont {Chia}},
  \bibinfo {author} {\bibfnamefont {R.~A.}\ \bibnamefont {Porto}},\ and\
  \bibinfo {author} {\bibfnamefont {J.}~\bibnamefont {Stout}},\ }\href
  {https://doi.org/10.1103/PhysRevD.101.083019} {\bibfield  {journal} {\bibinfo
   {journal} {Phys. Rev. D}\ }\textbf {\bibinfo {volume} {101}},\ \bibinfo
  {pages} {083019} (\bibinfo {year} {2020})},\ \Eprint
  {https://arxiv.org/abs/1912.04932} {arXiv:1912.04932 [gr-qc]} \BibitemShut
  {NoStop}%
\bibitem [{\citenamefont {Colpi}\ \emph {et~al.}(2024)\citenamefont {Colpi}
  \emph {et~al.}}]{LISA:2024hlh}%
  \BibitemOpen
  \bibfield  {author} {\bibinfo {author} {\bibfnamefont {M.}~\bibnamefont
  {Colpi}} \emph {et~al.} (\bibinfo {collaboration} {LISA}),\ }\href@noop {} {\
   (\bibinfo {year} {2024})},\ \Eprint {https://arxiv.org/abs/2402.07571}
  {arXiv:2402.07571 [astro-ph.CO]} \BibitemShut {NoStop}%
\bibitem [{\citenamefont {Abac}\ \emph {et~al.}(2026)\citenamefont {Abac} \emph
  {et~al.}}]{ET:2025xjr}%
  \BibitemOpen
  \bibfield  {author} {\bibinfo {author} {\bibfnamefont {A.}~\bibnamefont
  {Abac}} \emph {et~al.} (\bibinfo {collaboration} {ET}),\ }\href
  {https://doi.org/10.1088/1475-7516/2026/03/081} {\bibfield  {journal}
  {\bibinfo  {journal} {JCAP}\ }\textbf {\bibinfo {volume} {03}},\ \bibinfo
  {pages} {081}},\ \Eprint {https://arxiv.org/abs/2503.12263} {arXiv:2503.12263
  [gr-qc]} \BibitemShut {NoStop}%
\bibitem [{\citenamefont {Sago}\ \emph {et~al.}(2003)\citenamefont {Sago},
  \citenamefont {Nakano},\ and\ \citenamefont {Sasaki}}]{Sago:2002fe}%
  \BibitemOpen
  \bibfield  {author} {\bibinfo {author} {\bibfnamefont {N.}~\bibnamefont
  {Sago}}, \bibinfo {author} {\bibfnamefont {H.}~\bibnamefont {Nakano}},\ and\
  \bibinfo {author} {\bibfnamefont {M.}~\bibnamefont {Sasaki}},\ }\href
  {https://doi.org/10.1103/PhysRevD.67.104017} {\bibfield  {journal} {\bibinfo
  {journal} {Phys. Rev. D}\ }\textbf {\bibinfo {volume} {67}},\ \bibinfo
  {pages} {104017} (\bibinfo {year} {2003})},\ \Eprint
  {https://arxiv.org/abs/gr-qc/0208060} {arXiv:gr-qc/0208060} \BibitemShut
  {NoStop}%
\bibitem [{\citenamefont {Poisson}\ and\ \citenamefont
  {Will}(1995)}]{Poisson:1995ef}%
  \BibitemOpen
  \bibfield  {author} {\bibinfo {author} {\bibfnamefont {E.}~\bibnamefont
  {Poisson}}\ and\ \bibinfo {author} {\bibfnamefont {C.~M.}\ \bibnamefont
  {Will}},\ }\href@noop {} {\bibfield  {journal} {\bibinfo  {journal} {Phys.
  Rev. D}\ }\textbf {\bibinfo {volume} {52}},\ \bibinfo {pages} {848} (\bibinfo
  {year} {1995})},\ \Eprint {https://arxiv.org/abs/gr-qc/9502040}
  {arXiv:gr-qc/9502040} \BibitemShut {NoStop}%
\bibitem [{\citenamefont {Bardeen}\ \emph {et~al.}(1972)\citenamefont
  {Bardeen}, \citenamefont {Press},\ and\ \citenamefont
  {Teukolsky}}]{Bardeen:1972fi}%
  \BibitemOpen
  \bibfield  {author} {\bibinfo {author} {\bibfnamefont {J.~M.}\ \bibnamefont
  {Bardeen}}, \bibinfo {author} {\bibfnamefont {W.~H.}\ \bibnamefont {Press}},\
  and\ \bibinfo {author} {\bibfnamefont {S.~A.}\ \bibnamefont {Teukolsky}},\
  }\href@noop {} {\bibfield  {journal} {\bibinfo  {journal} {Astrophys. J.}\
  }\textbf {\bibinfo {volume} {178}},\ \bibinfo {pages} {347} (\bibinfo {year}
  {1972})}\BibitemShut {NoStop}%
\end{thebibliography}%
\end{document}